\documentclass[a4paper,11pt]{article}
\pdfoutput=1 
\usepackage{jheppub2} 
\usepackage{bm,graphicx,mathtools,color,hyperref,slashed}
\usepackage{amssymb,amsmath}
\usepackage[T1]{fontenc}
\usepackage{xcolor}
\usepackage{lmodern,tikz}
\usetikzlibrary{arrows.meta,positioning,calc,decorations.markings}
\graphicspath{{./Figures/}}

\newcommand{\diff}{\mathrm{d}}
\newcommand{\im}{\mathrm{i}}

\newcommand{\Diff}{{\mathcal{D}}}

\newcommand{\rme}{\mathrm{e}}

\preprint{YITP-26-182}

\title{Monopole-Higgs phase in a $2$d semi-Abelian Cardy--Rabinovici model on the modified Villain lattice}

\author[a]{Nagare Katayama,}
\author[a, b]{Yui Hayashi,}
\author[a]{and Yuya Tanizaki}

\affiliation[a]{
  Yukawa Institute for Theoretical Physics, Kyoto University,
  Kyoto 606-8502, Japan
}
\affiliation[b]{
  Department of Physics, The University of Tokyo,
  7-3-1 Hongo, Bunkyo-ku, Tokyo 113-0033, Japan
}

\emailAdd{nagare.katayama@yukawa.kyoto-u.ac.jp}
\emailAdd{yui.hayashi@yukawa.kyoto-u.ac.jp}
\emailAdd{yuya.tanizaki@yukawa.kyoto-u.ac.jp}

\abstract{
The Wilson--'t~Hooft classification characterizes the $(3+1)$d gapped phases based on the $1$-form symmetry. 
According to it, some $SU(4)$ gauge theories with adjoint matters should admit the gapped phase with independent deconfined electromagnetic charges, $W^2$ and $H^2$, which we call the monopole-Higgs phase in this paper. 
This screening pattern is outside of the standard dual-superconductivity picture, where the gauge dynamics is assumed to be fully Abelianized and the electric and magnetic charges cannot condense simultaneously. 
To tackle this problem, we extend the 2d Cardy--Rabinovici model to the ``semi-Abelian'' one with the $S_{N=4}$-permutation gauge symmetry. 
With adding a suitable center-symmetric interaction, we realize the $2$d counterpart of the monopole-Higgs phase and study the order and disorder operators, where the twist-vortex dressing plays the pivotal role. 
We give a modified Villain lattice construction of the corresponding 't~Hooft operator dressed by twist vortices and extend the classical vacuum construction to $N=m^2$ for prime $m$.
}
\begin{document}

\maketitle

\section{Introduction and Summary}
\label{sec:introduction}

Understanding the quark confinement mechanism is one of the central challenges in  non-perturbative gauge dynamics. 
In the dual superconductor picture, the gauge dynamics is assumed to be Abelianized with the well-defined color magnetic monopoles, and then the confinement is explained by the dual Meissner effect due to the monopole condensation~\cite{Nambu:1974zg, Mandelstam:1974pi, Polyakov:1975rs, tHooft:1977nqb}. 
The monopole condensate squeezes the electric flux sourced by a test quark, which gives the area law for the fundamental Wilson loop. 
Furthermore, the dual superconductivity picture can explain not only the standard confinement vacuum but also various oblique confinement phases within the Abelianized assumption~\cite{tHooft:1981bkw, Cardy:1981qy, Cardy:1981fd}.
How far can one go by varying the charge of a single species of condensing particle in the Abelianized gauge dynamics?

$4$d $SU(N)$ Yang-Mills theories with adjoint matter have the $\mathbb{Z}_N$ $1$-form symmetry, which we write as $\mathbb{Z}_N^{[1]}$, and the possible patterns for the $\mathbb{Z}_N^{[1]}$ realization with a mass gap are characterized by the Wilson-'t~Hooft classification~\cite{Wilson:1974sk, tHooft:1977nqb, tHooft:1979rtg, tHooft:1981bkw} (see also \cite{Nguyen:2023fun, Maeda:2025ycr} for its modern view).
Let \(W(C)\) be the fundamental Wilson loop along the loop $C$ and \(H(C,\Sigma)\) be the 't~Hooft loop along the loop $C=\partial \Sigma$, which describe the worldlines of the unit electric and magnetic probes, respectively. 
The magnetic probe is not a genuine particle and one must also specify the worldsheet $\Sigma$ of the Dirac string, which gives an attached center-symmetry surface~\cite{Aharony:2013hda,Kapustin:2014gua,Gaiotto:2014kfa}. 
A probe \(W^eH^h\) then carries a pair of electric and magnetic charges \((e,h)\in\mathbb Z_N\times\mathbb Z_N\), and the Wilson-'t~Hooft classification specifies the gapped phase by specifying its Lagrangian subgroup \(L\subset \mathbb{Z}_N\times \mathbb{Z}_N\) in terms of the mod-$N$ symplectic pairing, $\big\langle (e_1,h_1), (e_2,h_2)\big\rangle = e_1 h_2-e_2 h_1$ mod $N$~\cite{tHooft:1979rtg}: $W^e H^h$ obeys the perimeter law if and only if $(e,h)\in L$.

With the Abelianization assumption, the electromagnetic charges are well defined in $\mathbb{Z}$ instead of $\mathbb{Z}_N$, and simultaneous condensates are dynamically forbidden if their electromagnetic charges are non-parallel in $\mathbb{Z}\times \mathbb{Z}$: The mutually non-local charges cannot condense at the same time. 
An illustrating example to study such Abelian dynamics is the Cardy--Rabinovici model, which is the $U(1)$ lattice gauge theory with a $\theta$ term carrying the charge-$N$ electric and charge-$1$ magnetic dynamical matters~\cite{Cardy:1981qy, Cardy:1981fd}. 
Comparing the self-energy and the entropy of a closed worldline of each dyon, Cardy and Rabinovici argued that the model exhibits a rich phase diagram including the Higgs, confinement, and various oblique confinement phases.
This phase structure has recently been revisited in the framework of generalized global symmetries and topological order~\cite{Ye:2016ase, Honda:2020txe, Hayashi:2022fkw, Moy:2022ztf, Pace:2022cnh, Moy:2024cgm, Katayama:2025pmz}.
In the Cardy-Rabinovici model, a single species of the dyons can condense in the vacuum, but all such phases can be related to the Higgs phase via the $SL(2,\mathbb{Z})$ electromagnetic duality~\cite{Cardy:1981fd}. 
Only when $N$ is a square-free integer, this exhausts all the possibilities of the Wilson-'t~Hooft classification: Let us take the prime decomposition $N=p_1\cdots p_k$ with $p_i\not=p_j$, then the center-symmetry group is factorized as $\mathbb{Z}_N\simeq \mathbb{Z}_{p_1}\times \cdots \times \mathbb{Z}_{p_k}$, and the possible symmetry realization is much simplified. 

\begin{figure}[t]
    \centering
    \includegraphics[width=.94\linewidth]{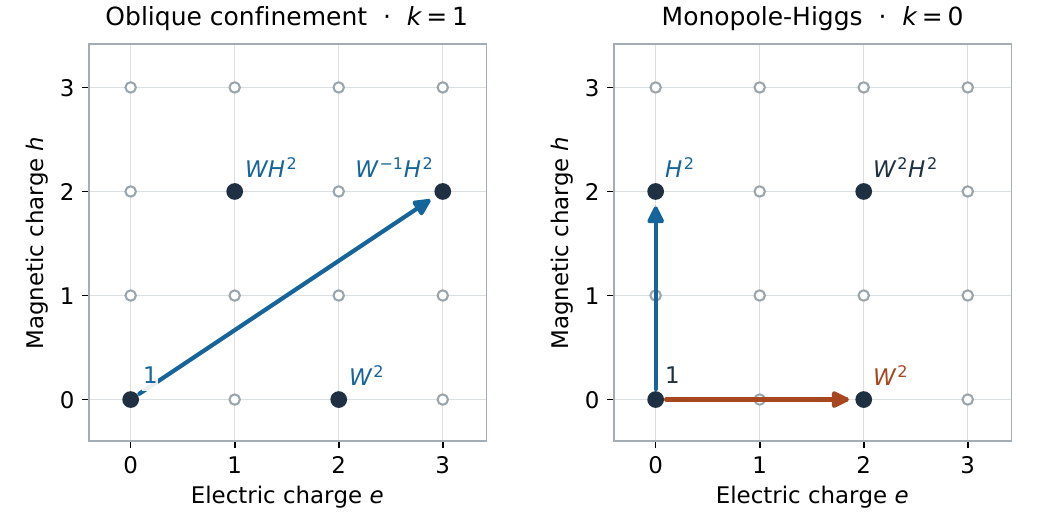}
    \caption{Wilson--'t~Hooft probe charges $(e,h)$ for the two $SU(4)$ phases with the partially symmetry breaking from $\mathbb{Z}_{4}^{[1]}$ to $\mathbb{Z}_{2}^{[1]}$. Filled points form the perimeter-law subgroup, and open points denote area-law charges. Charges add modulo four along each axis. On the left, successive powers of $W^{-1}H^2$ give $1$, $W^{-1}H^2$, $W^2$ and $WH^2$ in charge space. Right: the horizontal and vertical arrows generate independent order-two subgroups. Their sum gives the fourth point, $W^2H^2$.}
    \label{fig:wh-charge-lattice}
\end{figure}

When $N$ contains $p^k$ as its prime-decomposition factor for some prime $p>1$ with $k>1$, $\mathbb{Z}_{p^k}\subset \mathbb{Z}_N$ can no longer be decomposed to smaller subgroups, which makes the symmetry-realization patterns more fruitful. 
In particular, there exists a gapped phase that cannot be described by fully Abelian models. 
The first such case occurs at $N=4\,(=2^2)$, where the electric 1-form symmetry can be partially broken,
\begin{equation}
    \mathbb{Z}_4^{[1]}\xrightarrow{\text{SSB}} \mathbb{Z}_2^{[1]}.
\end{equation}
This pattern fixes the behavior of purely electric probes: the fundamental Wilson loop $W$ obeys the area law while $W^2$ obeys the perimeter law, i.e., $(2,0)\in L$ and $(1,0)\notin L$.
It does not, however, fix the perimeter-law subgroup $L$ itself.
Mutual locality with $(2,0)$ in mod $4$ requires every element of $L$ to carry an even magnetic charge, and the Lagrangian condition then leaves exactly two possibilities,
\begin{equation}
    L_{\mathrm{MH}}:=\langle(2,0),(0,2)\rangle\simeq\mathbb{Z}_2\times\mathbb{Z}_2,\qquad
    L_{(-1,2)}:=\langle(-1,2)\rangle\simeq\mathbb{Z}_4.
\end{equation}
$H^2$ obeys the perimeter law for the case of $L_{\mathrm{MH}}$, and $W^{-1}H^2$ does for the case of $L_{-1,2}$ (see Fig.~\ref{fig:wh-charge-lattice}).
In the modern language of generalized global symmetries, the two phases share the same SSB pattern and differ in the SPT response of the unbroken $\mathbb{Z}_2^{[1]}$, with stacking level $k=0$ and $k=1$, respectively~\cite{Chen:2011pg, Gaiotto:2014kfa, Nguyen:2023fun}.
This difference is directly reflected in the group structure of $L$.
For $k=1$ the square of the dyonic generator $W^{-1}H^2$ already carries the charge of $W^2$, so that $L_{(-1,2)}$ is generated by a single charge vector. 
The $k=1$ phase fits the Abelian condensation picture obtained by the condensation of a dyon carrying the charge parallel to the one of $W^{-1}H^2$, so it is related to the Higgs phase by $SL(2,\mathbb{Z})$ duality.
On the other hand, $L_{\mathrm{MH}}$ requires independent electric and magnetic generators, and the generators $(2,0)$ and $(0,2)$ of $L_{\mathrm{MH}}$ are mutually local modulo $4$ but not in $\mathbb{Z}$, so $L_{\mathrm{MH}}$ cannot arise from any single-species condensation.
We call this phase the monopole-Higgs phase.

We should note that the non-Abelian dynamics actually realizes the monopole-Higgs phase. 
For the $\mathcal{N}=1^*$ supersymmetric Yang-Mills theory, which is obtained by the soft supersymmetry breaking from the maximal $\mathcal{N}=4$ to $\mathcal{N}=1$, it is known that all the patterns of the Wilson-'t~Hooft classifications are realized in one of its gapped vacua~\cite{Donagi:1995cf}. 
In this paper, we would like to extend the Abelian Cardy-Rabinovici model with taking into account the minimal non-Abelian ingredient inside $SU(N)$ and define the ``semi-Abelian'' version of it~\cite{Nguyen:2021yld}. 
For simplicity of technical aspects, we shall work on the $2$d semi-Abelian Cardy-Rabinovici model instead of four dimensions. 

In this work, we first derive a two-dimensional semi-Abelian holonomy model motivated by \(SU(N)\) Yang–Mills theory on \(M_{2d}\times T^2\) in Sec.~\ref{sec:holonomies},\footnote{
A related two-dimensional description arises in adjoint QCD on
$\mathbb R^2\times S^1_L\times S^1_\beta$, where thermally excited
$W$ bosons and magnetic bions form an electric-magnetic Coulomb gas
near the deconfinement transition~\cite{Anber:2011gn}.
In the dual-photon description, the $W$ bosons appear as vortices
of a two-dimensional spin model.
} and then investigate its symmetry and dynamics with suitable perturbations. 
The model contains the two commuting holonomies \(U_C\) and \(U_D\) around the torus cycles, and naively, $(U_C,U_D)$ may look to be an element of $U(1)^{N-1}\times U(1)^{N-1}$. 
However, parametrizing them by their simultaneous eigenvalues leaves a Weyl permutation redundancy, so the actual target space is $(U(1)^{N-1} \times U(1)^{N-1})/S_N$.
This redundancy is implemented by gauging the $S_N$ permutation symmetry of the multicomponent compact bosons.
Motivated by the observation from the dimensional reduction, we introduce the $2$d $S_N$-gauged multicomponent compact boson theory, which we call $2$d semi-abelian Cardy-Rabinovici model.

After clarifying the global symmetry and its order / disorder operators, we then study its dynamics for $N=4$ with center-symmetric perturbations in Sec.~\ref{sec:four}. 
For a suitably chosen perturbation, we obtain the symmetry-breaking pattern $\mathbb{Z}_4\times \mathbb{Z}_4\xrightarrow{\mathrm{SSB}}\mathbb{Z}_2\times \mathbb{Z}_2$ that corresponds to the one of the monopole-Higgs phase. 
By dressing the charge-$2$ 't~Hooft disorder operators with twist-vortex operators, we show its perimeter law and confirm the realization of the monopole-Higgs phase. 
In Sec.~\ref{sec:lattice}, we give the lattice regularized description using the modified Villain formulation. 
Naive definition of twist vortices violate the gauge invariance, and we resolve such a subtlety by giving the explicit definition with the modified Villain lattice. 
Lastly, we extend the monopole-Higgs phase for $N=4=2^2$ to the one for $N=m^2$ with prime numbers $m\ge 3$ in Sec.~\ref{sec:square}. 

\section{The monopole-Higgs phase and the Abelian Cardy--Rabinovici model}
\label{sec:abelian}

Various gapped phases with $\mathbb{Z}_N^{[1]}$ symmetry can be understood within the Abelianized framework.
This is nicely demonstrated by the simple illustrating model, the Cardy--Rabinovici (CR) model, which is a $4$d $U(1)$ gauge theory with electric and magnetic matter~\cite{Cardy:1981qy,Cardy:1981fd}.
Using the energy--entropy argument in the CR model, we can see how a variety of gapped phases emerges from the condensation of different dynamical charges. 
We then determine which external Wilson-'t~Hooft line operators obey a perimeter law in a condensate of a given charge. 
Finally, we point out that the monopole-Higgs phase is indeed absent in this model, which motivates us to go beyond the Abelianized picture.

\subsection{Dynamical charges and the worldline estimate}
\label{subsec:review of Cardy-Rabinovici model}

The CR model is a $4$d compact $U(1)$ gauge theory with dynamical charge-$N$ electric matter and unit-charge magnetic monopoles.
Let $\bar a$ be the $U(1)$ gauge field with curvature $F$, normalized so that the unit Wilson probe is $W(C)=\exp(i\oint_C \bar a)$ and a unit 't~Hooft line $W_{\mathrm{mag}}(C')$ prescribes flux $\int_{S^2} F = 2\pi$ through a linking sphere. 
Here, we discriminate $W_{\mathrm{mag}}(C)$ from the 't~Hooft non-genuine loop operator $H(C,\Sigma)$ by using the different notation. 
The CR model is originally formulated as a Villain-type lattice gauge theory~\cite{Cardy:1981qy,Cardy:1981fd}, but we here give its formal continuum description~\cite{Honda:2020txe,Hayashi:2022fkw}: The dynamical matter contributions can be viewed schematically as a sum over closed worldlines inserted as $W^N(C)$ and $W_{\mathrm{mag}}(C')$ (with appropriate worldline weights), and the partition function of the CR model is formally given by 
\begin{equation}
    Z_{\mathrm{CR}}=\int \Diff \bar{a} \exp\left[-\frac{1}{2g^2}\int F\wedge\star F
       -\frac{iN\bar\theta}{8\pi^2}\int F\wedge F\right]\, \sum_{C,C'} W^N(C) W_{\mathrm{mag}}(C') .
\end{equation}
The dynamical charge-$N$ electric matter screens $W^N$, leaving an electric $\mathbb{Z}_N^{[1]}$ symmetry, while unit-charge monopoles completely break the magnetic one-form symmetry.
We denote a dynamical dyon by $(p,q)\in\mathbb Z^2$, where $p$ counts units of charge-$N$ matter and $q$ counts units of monopole flux. 
Its electric and magnetic charges at $\bar\theta=0$ are therefore $(Np,q)$.

The Witten effect shifts the electric charge of the $(p,q)$ particle from $Np$ to $N(p+q\bar\theta/2\pi)$ at finite $\bar{\theta}$ angle~\cite{Witten:1979ey}. 
With $\tau=\bar\theta/(2\pi)+2\pi i/(Ng^2)$, the Coulomb self-energy coefficient of a worldline is
\begin{equation}
 \varepsilon_{p,q}
 =N^2g^2\left(p+\frac{\bar\theta}{2\pi}q\right)^2
   +\frac{4\pi^2}{g^2}q^2
 =\frac{2\pi N}{\operatorname{Im}\tau}|p+q\tau|^2 .
 \label{eq:cr-worldline-energy}
\end{equation}
Since the CR model is formulated on the hypercubic lattice, the entropy density of each worldline can be estimated as an $O(1)$ constant, $\ln(2\cdot 4-1)$. 
If the unscreened short-range part of the Coulomb self-energy $\propto \varepsilon_{p,q}$ is overcome by the entropy factor, then the worldlines of the $(p,q)$ dyon are proliferated in the vacuum configurations, which is identified as its condensation. 
The species most likely to condense is therefore the one whose nonzero charge pair \((p,q)\) minimizes the Coulomb energy per unit length in~\eqref{eq:cr-worldline-energy}. 
Since $\varepsilon_{dp,dq}=d^2\varepsilon_{p,q}$, a multiple with $|d|>1$ always costs more than the primitive charge on the same ray. 
This argument identifies candidate condensates.
Interactions among long loops and competition between degenerate species require additional dynamical input.

\begin{figure}[tbp]
 \centering
 \includegraphics[width=0.93\linewidth]{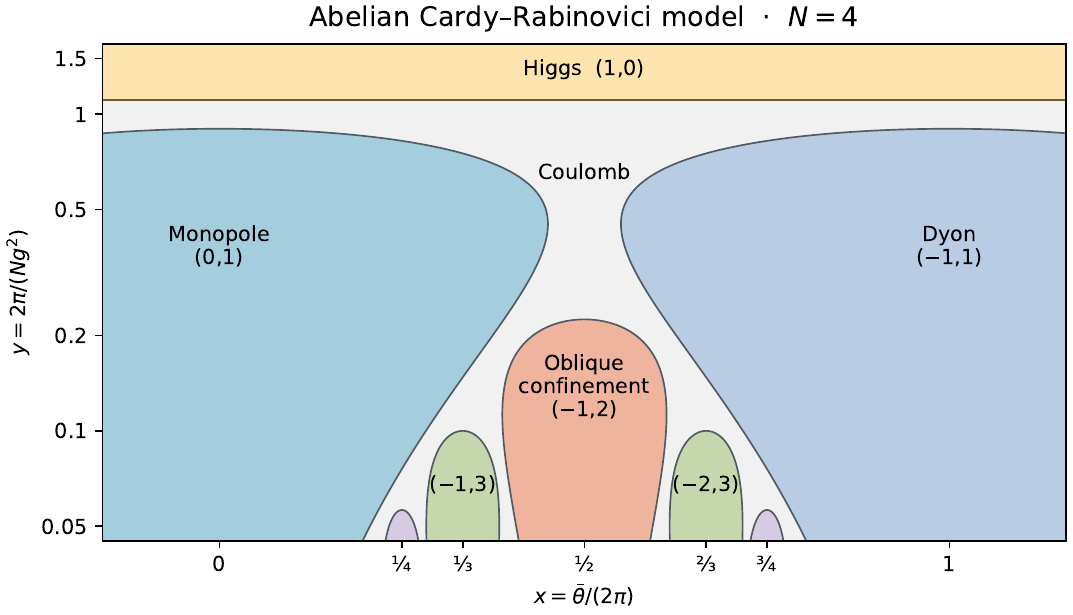}
 \caption{Estimated phase diagram of the four-dimensional Abelian CR model at $N=4$, and we choose $\kappa=0.9$ for the $O(1)$ entropy factor divided by the short-range Coulomb propagator. 
 For this choice, the gapped phases are separated by the Coulomb phase, where no charged particles condense in the vacuum. 
 The gapped phase at the top band is the electric Higgs phase, and all other gapped vacua are obtained by its $SL(2,\mathbb{Z})$ electromagnetic duality, which lead to not only $(p,1)$ dyon condensed phases but also various oblique confinement phases with larger magnetic charges. 
 }
 \label{fig:cr-phase-diagram}
\end{figure}

Figure~\ref{fig:cr-phase-diagram} shows the expected phase diagram for $N=4$: Introducing the dimensionless ratio $\kappa$ for the common entropy and short-range self-energy factors, the $(p,q)$ condensation occurs if $|p+q\tau|^2/\mathrm{Im}(\tau)<\kappa$~\cite{Cardy:1981qy,Cardy:1981fd}. 
To understand the structure of the phase diagram, we should note that the quadratic form is invariant under the simultaneous transformations
\begin{align}
 \mathcal S:&\quad (\tau,p,q)\longmapsto(-1/\tau,-q,p),&
 \mathcal T:&\quad (\tau,p,q)\longmapsto(\tau+1,p-q,q).
\end{align}
In particular, a $2\pi$ shift of $\bar\theta$ can be compensated by the relabeling of dyon charges by $p\mapsto p-q$. 
At the level of the quantum theory, the strong--weak operation also involves gauging the electric one-form symmetry, since exchanging electric and magnetic charges changes the spectrum of genuine lines~\cite{Hayashi:2022fkw}. 
While this $SL(2,\mathbb{Z})$ self-duality is not manifest in the original Villain formulation, the modified Villain lattice can achieve it~\cite{Anosova:2022cjm, Aoki:2026pvq} (see also \cite{Chen:2018vmz, Chen:2019mjw, Xu:2024hyo, Sulejmanpasic:2019ytl, Sulejmanpasic:2020lyq, Jacobson:2023cmr} for recent applications of the modified Villain formulation). 
The related two-dimensional Abelian model also admits a modified Villain lattice formulation in which the $SL(2,\mathbb{Z})$ duality can be performed exactly at finite lattice spacing~\cite{Katayama:2025pmz}.

\subsection{Perimeter-law probes and the \texorpdfstring{$SL(2,\mathbb{Z})$}{SL(2,Z)} Higgs orbit}
\label{subsec:phase structure of Cardy-Rabinovici model}

To compare with the Wilson-'t~Hooft classification, 
let us introduce the probe particle described by $W^e H^h$, where $H$ is the boundary of an electric center-symmetry surface. 
The probe $W^e H^h$ carries the charge $(e,h/N)$ in the units, where $W$ carries $(1,0)$ and $W_{\mathrm{mag}}$ carries $(0,1)$. 
Attaching dynamical worldlines $W^{Na} W_{\mathrm{mag}}^b$ shifts $(e,h/N)$ by $(Na,b)$ with $a,b\in\mathbb Z$. 
The resulting probe classes form $\Gamma_N=\mathbb Z_N\times\mathbb Z_N$. 

\begin{figure}[tbp]
    \centering
    \resizebox{0.98\linewidth}{!}{
 \begin{tikzpicture}[
        theory/.style={
            font=\small,
            align=center,
            inner sep=4pt,
            minimum width=1.65cm,
            minimum height=0.95cm
        },
        exotic/.style={
            theory,
            draw=black!65,
            rounded corners=3pt,
            fill=black!3,
            inner sep=7pt
        },
        s/.style={
            <->,
            >={Stealth[length=2mm]},
            draw=blue!65!black,
            line width=0.8pt
        },
        t/.style={
            ->,
            >={Stealth[length=2mm]},
            draw=red!70!black,
            line width=0.8pt
        },
        sl/.style={
            font=\small,
            text=blue!65!black,
            inner sep=2pt
        },
        tl/.style={
            font=\small,
            text=red!70!black,
            inner sep=2pt
        }
    ]


    \node[theory] (a) at (0,0)
        {$L_{(1,0)}$\\[2pt]
         $\langle W\rangle$};

    \node[theory] (b) at (2.6,0)
        {$L_{(0,1)}$\\[2pt]
         $\langle H\rangle$};

    \node[theory] (c) at (4.8,1.75)
        {$L_{(-1,1)}$\\[2pt]
         $\langle W^{-1}H\rangle$};

    \node[theory] (d) at (7.0,0)
        {$L_{(-2,1)}$\\[2pt]
         $\langle W^{-2}H\rangle$};

    \node[theory] (e) at (4.8,-1.75)
        {$L_{(1,1)}$\\[2pt]
         $\langle WH\rangle$};

    \node[theory] (f) at (9.6,0)
        {$L_{(-1,2)}$\\[2pt]
         $\langle W^{-1}H^2\rangle$};


    \draw[s] (a) -- node[sl,above] {$\mathcal S$} (b);
    \draw[s] (c) -- node[sl,right] {$\mathcal S$} (e);
    \draw[s] (d) -- node[sl,above] {$\mathcal S$} (f);


    \draw[t] (b) -- node[tl,above left]  {$\mathcal T$} (c);
    \draw[t] (c) -- node[tl,above right] {$\mathcal T$} (d);
    \draw[t] (d) -- node[tl,below right] {$\mathcal T$} (e);
    \draw[t] (e) -- node[tl,below left]  {$\mathcal T$} (b);

    \path[t] (a) edge[
        loop below,
        looseness=5,
        min distance=8mm
    ] node[tl,below] {$\mathcal T$} (a);

    \path[t] (f) edge[
        loop below,
        looseness=5,
        min distance=8mm
    ] node[tl,below] {$\mathcal T$} (f);


    \draw[black!30,densely dashed]
        (10.95,-2.15) -- (10.95,2.15);

    \node[exotic] (z) at (12.75,0)
        {$L_{\mathrm{MH}}$\\[3pt]
         $\langle W^2,H^2\rangle$};

    \path[t] (z) edge[
        loop below,
        looseness=5,
        min distance=8mm
    ] node[tl,below] {$\mathcal T$} (z);

    \path[
        ->,
        >={Stealth[length=2mm]},
        draw=blue!65!black,
        line width=0.8pt
    ] (z) edge[
        loop above,
        looseness=5,
        min distance=8mm
    ] node[sl,above] {$\mathcal S$} (z);

    \end{tikzpicture}

}
    \caption{ The action of $\mathcal S$ and $\mathcal T$ operation on the $7$ perimeter-law subgroups in the Wilson-- 't~Hooft classification for $N=4$.
    The $6$ cyclic subgroups on the left form a single $SL(2,\mathbb{Z})$ orbit including the Higgs phase.
    The monopole-Higgs phase on the right is characterized by
    the non-cyclic subgroup
    $L_{\mathrm{MH}}=\langle W^2,H^2\rangle
    \simeq\mathbb{Z}_2\times\mathbb{Z}_2$,
    which is invariant under both $\mathcal S$ and $\mathcal T$ operations.
    }
    
    \label{fig:N=4-STorbit}
\end{figure}
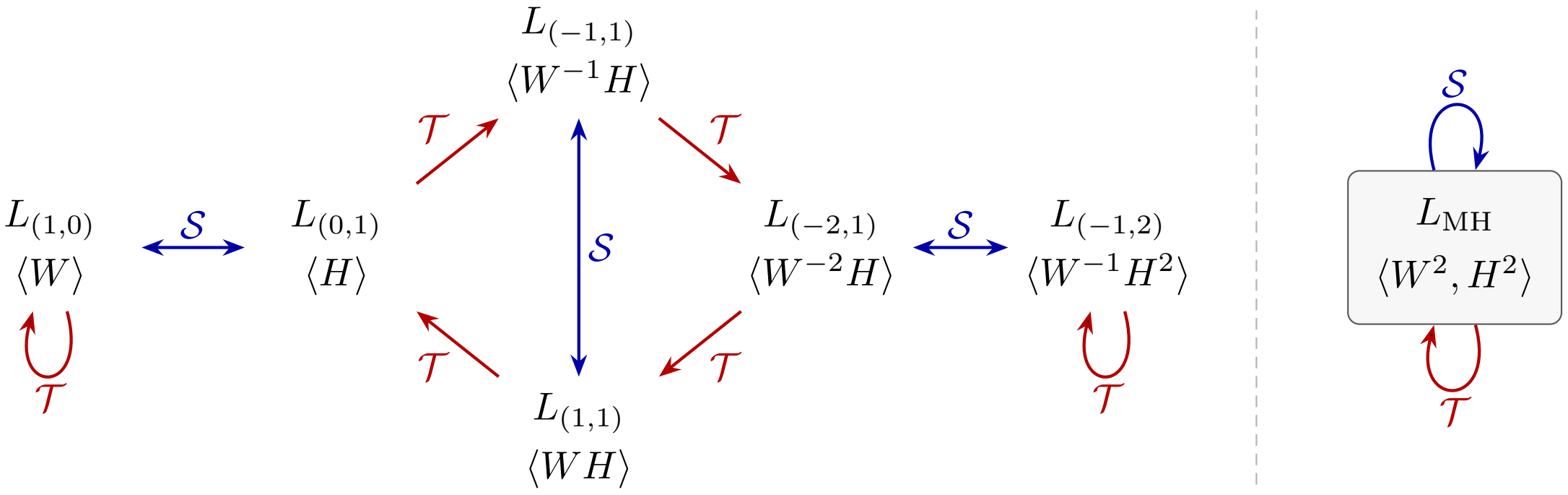

Suppose a single primitive dyon $(p,q)$ condenses. 
For the screening of the probe charge $(e+Na,h/N+b)$, the mutual locality condition is
\begin{equation}
  \Bigl\langle (e+Na,h/N+b), (Np,q) \Bigr\rangle = 
  q(e+Na)-Np(h/N+b)=0 .
\end{equation}
Since $\gcd(p,q)=1$, the integer $qa-pb$ ranges over all of $\mathbb Z$.
Hence screening is possible precisely when $qe-ph=0\pmod N$.
Now, let us take a solution $(e,h/N)$ satisfying this condition.
Using B\'ezout's identity, there exist $u,v$ with $up+vq=1$ from $\gcd(p,q)=1$. 
Then, $t=ue+vh$ obeys $tp=e$ and $tq=h$ modulo $N$. 
This shows that any solution $(e,h)$ for the perimeter-law probes takes the form $(e,h)=t(p,q)$ modulo $N$ for some $t$, i.e., $(e,h) \in \mathbb{Z}_N(p,q)$.
The perimeter-law subgroup is therefore
\begin{align}
 L_{(p,q)} &:=\{ t(p,q)\bmod N: t\in\mathbb Z_N\}
 \simeq \mathbb Z_N .
 \label{eq:cr-perimeter}
\end{align}
Indeed, $t(p,q)=0\pmod N$ implies $t=t(up+vq)=0\pmod N$. 
The electric condensate $(1,0)$ gives $L_{(1,0)}$ generated by the perimeter-law Wilson loop $\langle W\rangle$, and the monopole condensate $(0,1)$ gives $L_{(0,1)}$ generated by the perimeter-law 't~Hooft loop $\langle H\rangle$.
Every primitive integer pair is the first column of an $SL(2,\mathbb Z)$ matrix, so these single-species subgroups all belong to the $SL(2,\mathbb{Z})$ orbit of the Higgs phase as shown in Fig.~\ref{fig:N=4-STorbit} for $N=4$.
We note that Fig.~\ref{fig:N=4-STorbit} has the identical relation with the global choice for the $4$d $\mathfrak{su}(N)$ Yang-Mills theory~\cite{Aharony:2013hda}, since both follow from the gauging operation of the $\mathbb{Z}_N^{[1]}$ symmetry with adding its local counterterm~\cite{Nguyen:2023fun}.

When $N$ is not square free, the Wilson-'t~Hooft classification allows the gapped phase that is outside of the $SL(2,\mathbb{Z})$ Higgs orbit, which we call the monopole-Higgs phase. 
For $N=4$, the monopole-Higgs phase has the unbroken electric $\mathbb Z_2^{[1]}$ symmetry with the following set of perimeter-law line operators, 
\begin{equation}
 L_{\mathrm{MH}}:=\{(0,0),(2,0),(0,2),(2,2)\} \simeq \mathbb{Z}_2\times \mathbb{Z}_2, 
\end{equation}
generated by $W^2$ and $H^2$. 
No single generator in~\eqref{eq:cr-perimeter} can produce this subgroup. 
Moreover, $L_{\mathrm{MH}}=2\Gamma_4$ is invariant under every charge-lattice automorphism, so it cannot be reached from any $ L_{(p,q)}$ by duality.

The obstruction follows from selecting one primitive condensate in the CR estimate. 
As mentioned in the Introduction, this is the fundamental limitation of the Abelianized picture: particles with non-parallel charge vectors cannot condense simultaneously.
Realizing the monopole--Higgs phase therefore requires going beyond the Abelianized picture used in the Cardy-Rabinovici model, and we shall ask how the Weyl-permutation gauge redundancy inherited from $SU(N)$ can realize this screening pattern in two dimensions.

\section{2d semi-Abelian Cardy-Rabinovici model}
\label{sec:holonomies}

We consider the $2$d counterpart of the monopole-Higgs phase in a theory with compact bosons, where the electric excitations are described by vertex operators and the magnetic excitations are by dual vertex operators (= vortex operators). 
Such a $2$d Abelian model is considered already in the same work by Cardy and Rabinovici~\cite{Cardy:1981qy}, whose lattice realization with exact symmetries and dualities is considered in Ref.~\cite{Katayama:2025pmz}. 
Again, for each gapped phase, there exists an electromagnetic duality frame such that the gapped phase is identified as the Higgs phase~\cite{Cardy:1981fd, Katayama:2025pmz}. Thus, the $2$d Abelian Cardy-Rabinovici model does not have the monopole-Higgs phase either, and we need an extension. 

To look for a suitable extension to realize the monopole-Higgs phase, we shall start with the $4$d Yang-Mills theory on small $T^2$.
At the classical level, the two holonomies along the compactified directions naturally become the low-energy variables and give $2$d compact bosons \cite{Yamazaki:2017ulc}.
Importantly, even after the Abelianization, there remains Weyl-permutation (i.e. $S_N$) gauge redundancy, which permutes each eigenvalue of holonomies simultaneously.
As is clarified in later sections, this Weyl-permutation group structure give a minimal extension of the $2$d Cardy-Rabinovici model, which we call $2$d semi-Abelian Cardy-Rabinovici model, to capture an essential ingredient of the non-Abelian dynamics for realizing the monopole-Higgs phase. 

\subsection{Semi-Abelian compact bosons via the classical Yang-Mills Lagrangian}
\label{subsec:{The classical derivation from \texorpdfstring{$SU(N)$}{SU(N)} Yang-Mills theory}}

To motivate the framework of the $2$d semi-Abelian Cardy--Rabinovici model, let us recall the periodic $T^2$ compactification of $4$d $SU(N)$ Yang--Mills theory \cite{Yamazaki:2017ulc}.
We consider four-dimensional $SU(N)$ Yang--Mills theory on $M_{4d}=M_{2d}\times T^2_{CD}$, where $T^2_{CD}=S^1_C\times S^1_D$ is a rectangular torus with circumferences $L_C$ and $L_D$. 
The Euclidean action is
\begin{align}
    S_{\mathrm{YM}}
    =
    \frac{1}{g_{\mathrm{YM}}^2}
    \int_{M_{4d}} \mathrm{tr}\!\left(F(a)\wedge\star F(a)\right)
    -
    \frac{\im\theta_{\mathrm{YM}}}{8\pi^2}
    \int_{M_{4d}} \mathrm{tr}\!\left(F(a)\wedge F(a)\right),
\end{align}
where $a$ is the gauge field with the field strength $F(a)=\diff a+\im a\wedge a$, and the trace is taken in the defining representation. 
On a closed oriented four-manifold, the instanton number
\begin{align}
    Q=\frac{1}{8\pi^2}\int_{M_{4d}}
    \mathrm{tr}\!\left(F(a)\wedge F(a)\right)
\end{align} 
is integer quantized, giving $\theta_{\mathrm{YM}}$
its $2\pi$ periodicity.

Assuming $L_{C,D}$ are much smaller than the size of $M_{2d}$, we derive the $2$d effective Lagrangian at the classical level, and the classical vacuum should satisfy $F_{CD}=0$. 
A flat connection on $T^2_{CD}$ is characterized, up to gauge equivalence, by its holonomies around the two cycles.
Choosing a common base point on the torus, we obtain the $2$d $SU(N)$-valued scalar fields on $M_{2d}$, 
\begin{align}
    U_I(x)=\mathcal{P}\exp\!\left(
        \im\oint_{S^1_I}a
    \right),\qquad I=C,D,
\end{align}
where $\mathcal{P}$ denotes path ordering.
Since the two cycles commute in $\pi_1(T^2_{CD})\simeq \mathbb{Z}\times \mathbb{Z}$, the flatness of the field strength implies $U_C U_D=U_D U_C$, and they can be simultaneously diagonalized by a gauge transformation: 
\begin{align}
    U_I=\mathrm{diag}\!\left(
        \rme^{\im\phi_I^{(1)}},\ldots,\rme^{\im\phi_I^{(N)}}
    \right),\qquad I=C,D .
\end{align}
The condition $\det U_I=1$ gives $\sum_i\phi_I^{(i)}=0 \,\, (\bmod\, 2\pi)$.
We choose traceless representatives $\vec{\phi}_I$ with $\sum_i\phi_I^{(i)}=0$. 
Each holonomy has the root vector periodicity as
\begin{align}
    \vec{\phi}_I\sim\vec{\phi}_I+2\pi\vec{\alpha}_i,
\end{align}
where $\vec{\alpha}_{i}\quad (i=1,\cdots, N-1)$ is the positive simple root \footnote{ 
We explain the convention for the $SU(N)$ root vectors and weight vectors. Let $\vec{e}_{i}\quad (i=1,\cdots,N)$ the canonical orthonormal basis of $\mathbb{R}^{N}$, and we define $ \vec{\nu}_i = \vec{e}_i -\frac{1}{N} \sum_{k=1}^{N}\vec{e}_{k}$, which gives the weight vectors of the defining representation. The positive simple roots are given by  $\vec{\alpha}_i = \vec{\nu}_i - \vec{\nu}_{i+1}  = \vec{e}_i - \vec{e}_{i+1}$ for $i =1,\cdots,N -1$,  and the fundamental weights are  $\vec{\mu}_i = \vec{\nu}_{1} + \cdots + \vec{\nu}_{i}$  also for $i = 1, \cdots ,N-1$.
}.

Gauge transformations at the common base point act on $U_C$ and
$U_D$ simultaneously. 
After diagonalization, the residual gauge transformation thus acts on the eigenvalue pairs by a common
permutation by $\sigma \in S_N$, called the Weyl permutation,
\begin{align}
    (U_C,U_D)\sim P_{\sigma}(U_C,U_D)P_{\sigma}^{-1} 
    \,\,\Leftrightarrow \,\,
    \bigl(\phi_C^{(i)},\phi_D^{(i)}\bigr)
    \sim
    \bigl(\phi_C^{(\sigma(i))},\phi_D^{(\sigma(i))}\bigr),
    \label{eq:WeylPermutation}
\end{align}
where $P_\sigma$ is the $SU(N)$-valued representation matrix of $\sigma$. 
The classical moduli space of flat connections is given by
\begin{align}
    \mathcal{M}_{\mathrm{holonomy}}
    =\frac{U(1)^{N-1}\times U(1)^{N-1}}{S_N},
    \label{eq:moduli-sp}
\end{align}
and this is the target space of the $2$d effective scalar theory at the classical level. 
The common Weyl action leaves physical information in the relative pairing of the two spectra. 
For example, even with both spectra fixed, different pairings can give different values of $\mathrm{tr}(U_C^\dagger U_D)$.

We now derive the tree-level action for slowly varying holonomies at energies $E\ll\min(2\pi/L_C,2\pi/L_D)$.
In a local diagonal gauge, the Cartan zero modes along the torus satisfy $a_I=\mathrm{diag}(\vec{\phi}_I)/L_I$.
Substituting these modes into $S_{\mathrm{YM}}$ and integrating over $T^2_{CD}$ gives the holonomy contribution
\begin{align}
    S_{\mathrm{free}}
    ={}&
    \frac{R_C^2}{4\pi}\int_{M_{2d}}
       \diff\vec{\phi}_C \wedge\star_2\diff\vec{\phi}_C
    +
    \frac{R_D^2}{4\pi}\int_{M_{2d}}
       \diff\vec{\phi}_D \wedge\star_2\diff\vec{\phi}_D
    + 
    \frac{\im\theta}{4\pi^2}\int_{M_{2d}}
       \diff\vec{\phi}_C \wedge\diff\vec{\phi}_D ,
       \label{eq:kinetic_term}
\end{align}
where $\star_2$ is the Hodge star on $M_{2d}$ and $\vec{\alpha}\wedge \vec{\beta}=\sum_i\alpha^{(i)}\wedge\beta^{(i)}$.
With the product orientation $\mathrm{vol}_{M_{2d}}\wedge\diff x^C\wedge\diff x^D$, the parameters are
\begin{align}
    R_C^2=\frac{4\pi L_D}{g_{\mathrm{YM}}^2L_C},\qquad
    R_D^2=\frac{4\pi L_C}{g_{\mathrm{YM}}^2L_D},\qquad
    \theta=\theta_{\mathrm{YM}} .
\end{align}
We should note that there also exist the $S_N$-permutation gauge field to represent the target space~\eqref{eq:moduli-sp} correctly, even though the presence of the discrete gauge field is implicit in the continuum description of the classical Lagrangian.

Let us also comment about the $2$d $SU(N)$ gauge field on $M_{2d}$, which is neglected in the above discussion.
At a generic commuting pair, its zero modes take values in the Cartan subalgebra and decouple locally from the holonomy fields in the tree-level action. 
When two joint eigenvalue pairs coincide, the unbroken gauge group is enhanced and additional off-diagonal modes become massless. 
Due to the presence of extra massless modes, the one-loop effective holonomy potential prefers the center-broken vacua $U_{C,D}\propto \bm{1}_N$ for bosonic Yang-Mills theory on small periodic $T^2$~\cite{Gross:1980br,Luscher:1982ma,vanBaal:1986ag,Tanizaki:2022ngt}. 
For supersymmetric theories~\cite{Dorey:1999sj, Davies:1999uw, Davies:2000nw} or QCD with adjoint fermions~\cite{Unsal:2007vu, Unsal:2008ch, Shifman:2009tp}, one can circumvent this limitation, which opens a way to study the confinement dynamics in the weak-coupling description via spacetime compactifications. 
While we do not try to derive our potential terms that are added to \eqref{eq:kinetic_term} in the following sections starting from the $4$d gauge theories, we design those terms in a compatible way with the global symmetry (i.e. the $\mathbb{Z}_N^{[1]}$ center symmetry) of $4$d $SU(N)$ gauge theories with various adjoint matters.

This dimensional reduction strongly motivates extending the $2$d Cardy-Rabinovici model to the semi-Abelian one.
We define the $2$d semi-Abelian Cardy-Rabinovici model as such semi-Abelian free compact boson with the center $\mathbb{Z}_N \times \mathbb{Z}_N$ symmetric interaction:
\begin{align}
    S_{\mathrm{sCR}}
    = S_{\mathrm{free}} + \int_{M_{2d}}\diff^2 x\left[ V(\vec{\phi}_I, \vec{\tilde{\phi}}_I,\text{twist vortices})\right],
       \label{eq:contiCR}
\end{align}
where $S_{\mathrm{free}}$ describes the kinetic and $\theta$ terms given by (\ref{eq:kinetic_term}) and the second term describes the possible potential terms that is compatible with the global symmetry and the gauge redundancies. 
Since our main interest lies in what this model is able to describe as a $2$d effective field theory, we shall not go into the details of the microscopic origin for the potential term $V$ starting from the $4$d gauge theories.



\subsection{Symmetry, Anomaly, and Order Parameter}
\label{sec:continuum-symmetry}

To constrain the possible potential terms $V$ for the semi-Abelian Cardy-Rabinovici model, we need to understand the symmetry structure of the semi-Abelian free holonomy model and its connection with the $\mathbb{Z}_N^{[1]}$ symmetry of $4$d Yang-Mills theory. 
In this subsection, we describe the global symmetry and its mixed anomaly with the $\theta$ periodicity, and then the order / disorder operators are discussed to make connection with the Wilson-'t~Hooft classification. 

\subsubsection{Symmetry}

$4$d $SU(N)$ Yang--Mills theory with adjoint matter has the $\mathbb{Z}_N^{[1]}$ global symmetry, which acts as the $\mathbb{Z}_N$ phase rotations on Wilson loop operators. 
Upon compactification on $T^2_{CD}$, a Wilson loop lying in $M_{2d}$ remains a line operator, whereas a Wilson loop wrapping $S^1_C$ or $S^1_D$ becomes a local operator on $M_{2d}$. 
The corresponding symmetries in two dimensions are
\begin{align}
    (\mathbb{Z}_N^{[1]})_{2\mathrm{d}}
    \times(\mathbb{Z}_N^{[0]})_C
    \times(\mathbb{Z}_N^{[0]})_D .
\end{align}
The two zero-form factors act independently on the compact holonomies, $U_C$ and $U_D$. 

We first describe the symmetries of the free two-dimensional multi-component compact boson theory, which has the larger symmetry than the above one, and identify the center symmetry inherited from four-dimensional $SU(N)$ Yang--Mills theory.
Before gauging the common Weyl-permutation group $S_N$, each field
$\vec{\phi}_I$ ($I=C,D$) has an electric shift symmetry and a
magnetic winding symmetry, whose Noether currents are given by 
\begin{equation}
    \vec{j}^{\mathrm{ele},I}_{\mu}=\frac{R_I^2}{2\pi}\partial_\mu \vec{\phi}_I,\quad 
    \vec{j}^{\mathrm{mag},I}_\mu = \frac{1}{2\pi}\varepsilon_{\mu\nu}\partial_\nu \vec{\phi}_I, 
\end{equation}
respectively. 
Together they give
\begin{align}
    \prod_{I=C,D}
    \left[
        U(1)_{\mathrm{ele},I}^{N-1}
        \times U(1)_{\mathrm{mag},I}^{N-1}
    \right].
    \label{eq:sym-freemulticompact}
\end{align}
The electric symmetry shifts $\vec{\phi}_I$ on its target torus,
while the magnetic symmetry measures its winding number. 
The center symmetry is a subgroup of the electric shift symmetry, 
\begin{equation}
    (\mathbb{Z}_N^{[0]})_I\subset U(1)_{\mathrm{ele},I}^{N-1}. 
\end{equation}
Now, let us move on to the semi-Abelian holonomy model, $S_{\mathrm{free}}$, in \eqref{eq:kinetic_term}. 
Gauging the $S_N$ permutation changes which symmetry generators are gauge invariant, and non-gauge-invariant Noether currents are replaced by noninvertible symmetries~\cite{Nguyen:2021yld, Heidenreich:2021xpr, Antinucci:2022eat,Hayashi:2026ijm}.
For example, a Weyl transformation $\sigma$ maps the electric shift line with parameter $\vec{\lambda}$ to the line with parameter $\sigma\vec{\lambda}$. 
For a generic $\vec{\lambda}$, summing over its Weyl orbit gives a gauge-invariant, non-invertible symmetry line.
The same construction applies to the magnetic symmetry lines.
The gauged theory also has topological Wilson lines of the flat $S_N$ gauge field. 
These lines are labeled by representations of $S_N$ and fuse according to their tensor products, giving the $\mathrm{Rep}(S_N)$ symmetry~\cite{Bhardwaj:2017xup}.
The magnetic non-invertible lines and the $\mathrm{Rep}(S_N)$ lines are additional symmetries of the free semi-Abelian model, and we assume that some perturbation explicitly violates these non-invertible symmetries as it does not exist in the $4$d $SU(N)$ Yang-Mills theory with generic adjoint matters. 

The electric sector, in turn, contains invertible lines inherited directly from the four-dimensional center symmetry, which is nothing but $(\mathbb{Z}_N^{[0]})_C\times (\mathbb{Z}_N^{[0]})_D$.
Writing $\omega=\exp(2\pi\im/N)$, the generator of $(\mathbb{Z}_N^{[0]})_I$ acts by $U_I\mapsto\omega U_I$ and leaves the other holonomy fixed. 
In terms of the traceless eigenvalue coordinates, this action of each compact boson field is
\begin{align}
    \vec{\phi}_I\longmapsto\vec{\phi}_I-2\pi\vec{\mu}_1,
    \qquad
    \vec{\mu}_1=\vec{e}_1-\frac{1}{N}\sum_{j=1}^N\vec{e}_j .
\end{align}
The shift multiplies every eigenvalue of $U_I$ by $\omega$ while preserving $\sum_j\phi_I^{(j)}=0$.
Moreover, for every $\sigma\in S_N$,
\begin{align}
    \sigma\vec{\mu}_1-\vec{\mu}_1
    =\vec{e}_{\sigma(1)}-\vec{e}_1
    \in\Lambda_{\mathrm{roots}} .
\end{align}
Since $\vec{\phi}_I$ is periodic under $2\pi\Lambda_{\mathrm{roots}}$, all Weyl images of this shift define the same transformation.
In terms of the holonomy, this simply means that the center shift $U_I\mapsto\omega U_I$ commutes with every Weyl permutation.
The shift has order $N$ and survives Weyl gauging as an invertible center symmetry.

Locally, one may choose representatives of the holonomy pair $(U_C,U_D)$ modulo the common Weyl action. 
Globally, gauging $S_N$ also requires summing over flat $S_N$ bundles, including sectors in which the fields return to themselves up to a Weyl permutation around a non-contractible cycle. 
Section~\ref{sec:lattice} implements this gauging on the modified Villain lattice, following the lattice approach to gauging a charge conjugation symmetry in Ref.~\cite{Jacobson:2024muj}.

\subsubsection{Anomaly}

We next examine the mixed anomaly between the two zero-form center symmetries and the $2\pi$ periodicity of $\theta$.
It descends from the dependence of four-dimensional $SU(N)$ Yang--Mills theory on the electric one-form symmetry background under $\theta_{\mathrm{YM}}\mapsto\theta_{\mathrm{YM}}+2\pi$ \cite{Gaiotto:2017yup}. 
We turn on backgrounds only for $(\mathbb{Z}_N^{[0]})_C\times(\mathbb{Z}_N^{[0]})_D$ and first compute the phase in the sector with trivial Weyl holonomy, where the compact bosons have ordinary root-lattice windings.

Let $M_{2d}$ be a closed oriented surface for the $2$d spacetime, and we turn on the background gauge fields $A_C$ and $A_D$ for the global symmetry $(\mathbb{Z}_N^{[0]})_{C,D}$. 
Without loss of the generality, the $\mathbb{Z}_N$ gauge field on $M_{2d}$ can be realized as an integer-valued $1$-cochain that satisfies
\begin{align}
    \diff A_I=0.
\end{align}
We need to clarify how $A_{I}$ couples to $\vec{\phi}_I$. To express the background in the Cartan variables, we use the quotient map $\pi$ in the short exact sequence
\begin{align}
    0\longrightarrow\Lambda_{\mathrm{roots}}
    \longrightarrow\Lambda_{\mathrm{weights}}
    \xrightarrow{\ \pi\ }\mathbb{Z}_N
    \longrightarrow 0,
    \qquad \pi(\vec{\mu}_1)=1\pmod N .
\end{align}
Then, $A_I\vec{\mu}_1$ is a weight-vector-valued
lift of $A_I$.
Writing $\vec{A}_I=A_I\vec{\mu}_1$, we couple the background to the compact boson through
\begin{align}
    D\vec{\phi}_I
    =\diff\vec{\phi}_I+2\pi\vec{A}_I ,
\end{align}
with the sign fixed by our convention for the center shift.

Let us compute the change in the action under the shift $\theta \longrightarrow \theta + 2\pi$! 
With the orientation and sign of the theta term fixed in the preceding section, we obtain
\begin{align}
    \frac{S_{\theta+2\pi}[ A]-S_\theta[ A]}{2\pi\im}
    &=
    \int_{M_{2d}}
    \bigg(\frac{\diff \vec{\phi}_{C}}{2\pi}+\vec{A}_C\bigg)\wedge\bigg(\frac{\diff \vec{\phi}_{D}}{2\pi}+\vec{A}_D\bigg)
    \notag\\
    &\equiv
    (\vec{\mu}_1\cdot\vec{\mu}_1)
    \int_{M_{2d}} A_C\wedge A_D
    \pmod{\mathbb{Z}} .
\end{align}
The periods of $\diff\vec{\phi}_I/(2\pi)$ lie in the root lattice, while those of $\vec{A}_I$ lie in the weight lattice.
Since the root--root and root--weight pairings are integral, the winding term and both cross terms contribute integer multiples of $2\pi\im$ to the change in the action.
Only the background--background term contributes due to 
\begin{align}
    \vec{\mu}_1\cdot\vec{\mu}_1
    =\frac{N-1}{N}\equiv-\frac{1}{N}\pmod{\mathbb{Z}} .
\end{align}
Using the Euclidean weight $\exp(-S)$ and writing the background pairing as a cup product, we therefore find the anomalous phase
\begin{align}
    Z_{\theta+2\pi}[ A_C, A_D]
    =
    Z_{\theta}[ A_C, A_D]\,
    \exp\!\left(
        \frac{2\pi\im}{N}
        \int_{M_{2d}} A_C\cup A_D
    \right).
\end{align}
The integral in the exponent is evaluated in $\mathbb{Z}_N$, so the phase is independent of the choice of integer lifts.
For example, on $M_{2d}=T^2$, unit background holonomies along two
cycles with oriented intersection number $+1$ give the phase
$\exp(2\pi\im/N)$. 
Section~\ref{sec:lattice} derives the relation directly in the Weyl-gauged lattice theory.

\subsubsection{Order Parameter}

We introduce the gauge-invariant order / disorder operators in this $2$d semi-abelian system, which correspond to the Wilson loop and 't~Hooft loop operators that wrap around $T^2_{C,D}$ in the $4$-dimensional Yang-Mills theory. 
When we discuss whether the electric and magnetic responses are consistent with the Wilson--'t~Hooft prediction later, we will need their continuum definitions.
The Weyl-permutation-gauged lattice system also gives appropriate definitions of disorder operators as we will explicitly see in Sec.~\ref{sec:lattice}.

First, in the electric part, the center symmetry $(\mathbb{Z}_{N})_{C} \times (\mathbb{Z}_{N})_{D}$ acts on the corresponding holonomy,
\begin{align}
    (\mathbb{Z}_{N})_{I} : U_{I}(x) \rightarrow \omega U_{I}(x), \quad \omega = \exp{(2\pi \im /N)}\quad (I=C,D).
\end{align}
The holonomy receive the Weyl-permutation gauge transformation $U_{I}(x) \rightarrow P_{x} U_{I}(x) P_{x}^{-1}$ for $P_{x}\in S_{N}\subset SU(N)$, so the gauge-invariant order parameters $W_{I}(x)$ are given by
\begin{align}
    W_{I}(x) = \frac{1}{N}{\rm tr} (U_{I}(x)),\quad (I=C,D)
\end{align}
which is divided by $N$ just for the normalization.
In general, we define the electrically charge-$q$ order operators as
\begin{align}
    W_{I}^{q}(x) = \frac{1}{N}\mathrm{tr}(U_{I}^{q}(x)), \quad (I=C,D).
\end{align}

Next, we consider the $2$d version of the magnetic disorder operators via the dimensional reduction.
In the $4$d Yang-Mills theory on $M_{4d}=M_{2d}\times S^{1}_{C}\times S^{1}_{D}$, we can define the gauge invariant 't~Hooft loop operator wrapping around the compactified direction.
For example, we choose a $2$-dimensional surface $\Sigma_{2} = \gamma \times \{ \mathrm{pt} \} \times S^{1}_{D}\subset M_{2d}\times S^1_{C}\times S^{1}_D$, where $\gamma$ is an open line with endpoints $x,y$ in $M_{2d}$.
Its boundaries are given by the closed loops $L_{x}=\{x\}\times \{ \mathrm{pt} \} \times S^{1}_{D}$ and $L_{y}=\{y\}\times \{ \mathrm{pt} \} \times S^{1}_{D}$, which satisfy $\partial \gamma  = \{ x\} - \{y \}$.
Representing the center background $2$-form gauge field as
\begin{align}
    B_{4d}= q\: \delta^{(2)}_{M_{2d}\times S^1_C\times S^1_D} [\Sigma_{2}]
        :=
        q \: \delta^{(1)}_{M_{2d}}(\gamma)\wedge \delta^{(1)}_{S^1_C}(\rm {pt}),
\end{align}
where $\delta^{(d-n)}_{M_{\mathrm{tot}}}(M_{n})$ is the delta-function $(d-n)$-form for the $n$-dimensional submanifold $M_n$ in a $d$-dimensional total space $M_{\mathrm{tot}}$. 
Here, we already take a specific integer-lift, and the non-flatness appears only at the boundary $\partial \Sigma_{2}=L_{x}-L_{y}$ , following as
\begin{align}
    \diff B_{4d} 
    =
    q \: (\delta^{(2)}_{M_{2d}}(x)-\delta^{(2)}_{M_{2d}}(y)) \wedge \delta^{(1)}_{S^1_C}(\mathrm pt).
\end{align}
By integrating along $S^{1}_{C}$, we gain the $1$-form center background $A_{C}$ as
\begin{align}
    &A_{C}
    =
    \int_{S^{1}_{C}} B_{4d}
    =
    q \: \delta^{(1)}_{M_{2d}}(\gamma),\\
    &\diff A_{C}
    =
    q \: (\delta^{(2)}_{M_{2d}}(x)-\delta^{(2)}_{M_{2d}}(y)).
\end{align}
Then via the dimensional reduction of the charge $q$ 't~Hooft loop wrapping the $S_{D}^{1}$ direction, we gain the charge $q$ $C$-disorder operator $H^{q}_{C}(\{x;y\},\gamma)$ as
\begin{align}
    H^{q}_{C} (\{x;y\},\gamma)
    &:=
    \text{A defect operator that introduces $A_{C} $}\notag\\
    &\quad\,\,\,\, \text{with  $\diff A_{C} = \delta(x)-\delta(y)$.}
\end{align}
Similarly, via the dimensional reduction of the charge $q$ 't~Hooft loop wrapping the $S_{D}^{1}$ direction, we obtain the charge $q$ $D$-disorder operator $H^{q}_{D}(\{x;y\},\gamma)$ as
\begin{align}
     H^{q}_{D} (\{x;y\},\gamma)
    &:=
    \text{A defect operator that introduces $A_{D} $} \notag\\
    &\quad\,\,\,\, \text{with  $\diff A_{D} = \delta(x)-\delta(y)$.}
\end{align}

Strictly speaking, we need to specify the ultraviolet (UV) regularization scheme to uniquely fix the symmetry class of disorder operators. 
Even when we specify the UV regularization without the background gauge field (or the situations without symmetry-defect insertions), the UV regulator has the discrete ambiguity by the local counterterm $\frac{k}{2\pi}\int_{M_{2d}}A_C\cup A_D$ when the background gauge field is activated. 
Although quantum field theories with UV regulators between levels $0$ and $k$ are unitary equivalent, the defect operators get the nontrivial action under the unitary-equivalence operation as 
\begin{equation}
    H_D(\{x,y\},\gamma) \mapsto W_C^k(x) H_{D}(\{x,y\},\gamma) W_C^{-k}(y). 
\end{equation}
Thus, the boundary electric charge of the defect operator is UV-regulator sensitive. 
Throughout the paper, we implicitly take the UV regulator so that the $\mathbb{Z}_N\times \mathbb{Z}_N$-symmetric vacuum at $\theta=0$ has the screening behavior for $H_{C,D}$, i.e. the level-$0$ symmetry-protected topological (SPT) state. 
In Sec.~\ref{sec:lattice}, all these subtleties are treated in an explicit manner.

\section{
Monopole-Higgs phase in the semi-Abelian model at \texorpdfstring{$N=4$}{N=4}
}
\label{sec:four}

In the previous section, we have introduced the framework of the semi-Abelian Cardy-Rabinovici model. 
In this section, we show that this semi-Abelian CR model accommodates the monopole--Higgs phase in the electrically weakly coupled region $(R_C^2 \gg 1, R_D^2 \gg 1)$. 
We then consider the behavior of the magnetic disorder operator (the 2d counterpart of the 't~Hooft loop), and we see that dressing with twist vortices is needed to account for the behavior consistent with the Wilson-'t Hooft classification.

In this section, we focus on the simplest case $N=4$ with the monopole-Higgs phase.
It is straightforward to generalize this observation the case $N=m^2$ for any prime $m$, which will be discussed in Section \ref{sec:square}.

\subsection{Vacuum selection by a mixed holonomy potential}

We consider the $N=4$ case of the semi-Abelian CR model and try to realize its monopole-Higgs phase, i.e. the spontaneous symmetry breaking
\begin{align}
    (\mathbb{Z}_4)_C\times(\mathbb{Z}_4)_D
    \xrightarrow{\mathrm{SSB}}
    (\mathbb{Z}_2)_C\times(\mathbb{Z}_2)_D,
\end{align}
without the stacking of unbroken SPT states. 
Let us work on the electrically weakly coupled regime ($R_{C,D}^2\gg 1$), where it is valid to treat the multicomponent compact bosons (the holonomy fields $(U_C,U_D)\leftrightarrow (\vec{\phi}_C , \vec{\phi}_D)$) as taking a classical vacuum expectation value. 
In the following discussion, the gauge identification via the Weyl permutation~\eqref{eq:WeylPermutation} plays the essential role. 

Let us construct an electric potential that realizes the monopole-Higgs point\footnote{
Generically, the semi-Abelian Cardy-Rabinovici model should have a potential that explicitly breaks all symmetries down to the $\mathbb{Z}_N \times \mathbb{Z}_N$ center symmetry. 
Still, it is practically sufficient to consider only the electric potential provided that the other extra symmetries act trivially on the vacua, because of the following reasons. 
The magnetic symmetry plays no role since classical vacua are used.
For the $\mathrm{Rep}\,(S_N)$ symmetry, it is not spontaneously broken, because the $S_N$ permutation is completely higgsed in the classical vacua.
Note that, if the $S_N$ gauge is not higgsed, e.g., in the Higgs phase $U_I \propto \mathbf{1}_{N\times N}$, the semi-Abelian theory would have accidental degeneracy due to $\mathrm{Rep}\,(S_N)$ spontaneous breaking.
In such cases, the explicit breaking perturbation that makes twist vortices dynamical cannot be neglected.
}.
Under the generator of $(\mathbb{Z}_4)_I$, the holonomy transforms as $U_I\mapsto\rme^{\frac{\pi}{2}\im} U_I=\im \,U_I$.
Thus $\mathrm{tr}(U_I)$ and $\mathrm{tr}(U_I^2)$ carry center charges one and two, respectively.
To favor a vanishing charge-one order parameter and a nonzero charge-two order parameter in each direction, we first consider
\begin{align}
    V_{N=4,\mathrm{naive}}[U_C,U_D]
    =
    \sum_{I=C,D}
    \left[
        g_{I,1}\left|\mathrm{tr}(U_I)\right|^2
        -g_{I,2}\left|\mathrm{tr}(U_I^2)\right|^2
    \right],
    \qquad g_{I,1},g_{I,2}>0 .
\end{align}
The bound $|\mathrm{tr}(U_I^2)|\leq 4$ can be saturated simultaneously with $\mathrm{tr}(U_I)=0$:
\begin{align}
    \mathrm{tr}(U_I)&=0,
    \label{eq:N=4-trU=0}\\
    \left|\mathrm{tr}(U_I^2)\right|&=4 .
\end{align}
Saturation requires all four eigenvalues of $U_I^2$ to coincide.
The eigenvalues of $U_I$ are therefore $\lambda_I$ and $-\lambda_I$, each with multiplicity two by \eqref{eq:N=4-trU=0}. 
The determinant condition gives $\lambda_I^4=1$.
Thus each holonomy has spectrum
\begin{align}
    \mathrm{spec}(U_I)
    =\im^{k_I}\{1,1,-1,-1\},\qquad k_I\in\{0,1\}.
\end{align}
The values $k_I$ and $k_I+2$ describe the same unordered spectrum.

These spectra alone do not determine the unbroken symmetry of the pair $(U_C,U_D)$.
For example, the potential also admits minima with $U_D\propto U_C$. 
In such a minimum, any Weyl permutation that sends $U_C$ to $-U_C$ also sends $U_D$ to $-U_D$. 
It can therefore compensate a simultaneous sign flip, but it cannot
compensate a sign flip of $U_C$ alone. 
Indeed, the order parameter $\operatorname{tr} (U_C^\dagger U_D) \neq 0$ indicates that the mixed spontaneous breaking pattern $(\mathbb{Z}_4)_C\times(\mathbb{Z}_4)_D \rightarrow (\mathbb{Z}_2)_{\operatorname{diag}}$.
To preserve $(\mathbb{Z}_2)_C$ and $(\mathbb{Z}_2)_D$ independently, we must also select the relative pairing of the two spectra.

We select this pairing by adding the center- and Weyl-invariant interaction
\begin{align}
    \Delta V_{N=4}
    =g_3\left|\mathrm{tr}(U_C^\dagger U_D)\right|^2,
    \qquad g_3>0 .
\end{align}
To see which minima it selects, write the diagonal entries as $(U_I)_{jj}=\im^{k_I}s_{I,j}$, where $s_{I,j}=\pm1$ and each sign occurs twice.
Let $r$ be the number of indices $j$ for which $(s_{C,j},s_{D,j})= (+,+)$. 
There are then also $r$ pairs of type $(-,-)$ and $2-r$ pairs of each of the two remaining types. 
Hence
\begin{align}
    \mathrm{tr}(U_C^\dagger U_D)
    =\im^{k_D-k_C}(4r-4).
\end{align}
The mixed term attains its minimum at $r=1$, where each of the
four sign pairs occurs exactly once.
This condition is compatible with the minima of $V_{N=4,\mathrm{naive}}$. 
Up to a common Weyl permutation, the full potential therefore has four classical vacua\footnote{
Although the microscopic mechanism to these minima is beyond the scope of this paper, it is interesting to note that $SU(4)$ QCD(adj) on small skewed $T^2$ realizes these vacua. Consider $n_f\ge 2$ massless adjoint Weyl fermions on $\mathbb R^2\times T^2$ with periodic boundary conditions, where the two periods of $T^2$ have equal length $L$ and form an angle of $\pi/3$. 
For commuting holonomies $(U_C,U_D)$ along the two cycles, the GPY-type potential \cite{Gross:1980br, Weiss:1980rj, Luscher:1982ma, vanBaal:1986ag, Unsal:2010qh} is
\begin{align}
    V(U_C,U_D) &= \frac{n_f-1}{\pi^2L^4}\sum_{(n_1,n_2)\neq(0,0)}\frac{\left|\mathrm{tr}\,U_C^{n_1}U_D^{n_2}\right|^2}{(n_1^2+n_2^2+n_1n_2)^2} \notag \\
    &= \frac{2(n_f-1)}{\pi^2L^4}\Bigl[\,|\mathrm{tr}\,U_C|^2+|\mathrm{tr}\,U_D|^2+|\mathrm{tr}\,U_CU_D^\dagger|^2\notag\\
    &\quad +\frac{1}{9}\Bigl(|\mathrm{tr}\,U_CU_D|^2+|\mathrm{tr}\,U_C^2U_D^\dagger|^2+|\mathrm{tr}\,U_CU_D^{\dagger 2}|^2\Bigr)+\cdots\Bigr]. 
\end{align}
The only configurations vanishing the all first six terms are the monopole-Higgs points (\ref{eq:MH-vacua}). 
One may numerically check that the configuration (\ref{eq:MH-vacua}) are indeed the minima of this potential. 
Note that the minima are unchanged if the adjoint fermion mass is introduced as long as $mL \ll 1$.
},
\begin{align}
    U_C&=\im^{k_C}\,\mathrm{diag}(1,1,-1,-1),\notag\\
    U_D&=\im^{k_D}\,\mathrm{diag}(1,-1,1,-1),
    \qquad (k_C,k_D)\in\{0,1\}^2 .  \label{eq:MH-vacua}
\end{align}

In each vacuum, the permutation $\sigma_C=(13)(24)$ reverses the sign of $U_C$ while leaving $U_D$ fixed.
Similarly, $\sigma_D=(12)(34)$ reverses the sign of $U_D$ while leaving $U_C$ fixed.
Thus each sign flip preserves the joint Weyl orbit.
Multiplication of either holonomy by $\im$, on the other hand, changes the sign of the gauge-invariant order parameter $\mathrm{tr}(U_I^2)=4(-1)^{k_I}$ and takes the system to a distinct vacuum. 
The four vacua are therefore related by the center symmetry, and each preserves precisely $(\mathbb{Z}_2)_C\times(\mathbb{Z}_2)_D$. 
The same compensating Weyl permutations will determine the response of these vacua to magnetic twists.

The chosen potential pins all Cartan fluctuations about each minimum.
Indeed, writing the eigenangle fluctuations as $\delta_i$ with $\sum_i\delta_i=0$ gives $|\operatorname{tr}U_I^2|^2=16-16\sum_i\delta_i^2+O(\delta^4)$.
Thus the term with coefficient $-g_{I,2}$ supplies positive curvature for $g_{I,2}>0$. 
This expansion establishes the local stability of the classical
vacua. 
In Appendix~\ref{app:scaling}, we estimate the scaling dimensions of the perturbations that favor these vacua and identify the parameter regime in which they are relevant near the Gaussian fixed point, as expected for a flow toward the monopole-Higgs phase. 

\subsection{Electric and magnetic order parameters in the monopole-Higgs phase}
\label{subsec:monopoleHiggs_meanfield}

We now test the Wilson--'t Hooft classification against the mean-field behavior of the electric and magnetic order parameters.
For the monopole-Higgs phase, the classification assigns a perimeter law to the subgroup generated by $W^2$ and $H^2$, and an area law to the unit-charge probes $W$ and $H$. 
We examine how this distinction appears in the corresponding observables of the two-dimensional holonomy model.

Consider first the electric probes. 
A Wilson loop wrapping $S^1_I$ gives a local holonomy operator on $M_{2d}$, where $I=C,D$. 
In each of the four classical vacua (\ref{eq:MH-vacua}) selected by the full potential $V_{N=4,\mathrm{naive}}+\Delta V_{N=4}$, we find
\begin{align}
    \left\langle \frac{1}{4}\mathrm{tr}(U_I)
    \right\rangle_{\mathrm{MF}} &= 0, &
    \left\langle \frac{1}{4}\mathrm{tr}(U_I^2)
    \right\rangle_{\mathrm{MF}} &= (-1)^{k_I}\neq 0.
\end{align}
The charge-two operator is invariant under this sign flip and has a nonzero expectation value in each chosen vacuum.
These are the compactified electric signatures expected for $W$ and $W^2$.
Together with the mixed order parameter, e.g. $\operatorname{tr} (U_I^\dagger U_J)$, we can confirm that the desired breaking pattern is realized: $(\mathbb{Z}_4)_C\times(\mathbb{Z}_4)_D
    \rightarrow
    (\mathbb{Z}_2)_C\times(\mathbb{Z}_2)_D$.

For the magnetic probes, we introduce a center-symmetry defect along an oriented open segment $\gamma$ joining two points $p,p'\in M_{2d}$.
We denote the resulting pair of disorder insertions of charges $q$ and $-q$ by $H_I^q(p,p';\gamma)$. 
In terms of the $\mathbb{Z}$-valued background gauge field $\ A_I$, the endpoint condition is
\begin{align}
    \diff  A_I
    =q\bigl(\delta_p-\delta_{p'}\bigr) ,
\end{align}
where $\delta_p$ is the delta function $2$-form for a point $p$. 
Crossing the cut multiplies $U_I$ by $\im^q$ and leaves the other holonomy fixed.
The large-distance cost of the insertion depends on whether this twist can be accommodated within the chosen physical vacuum.

For $q=1$, the twist $U_I\mapsto\im U_I$ changes the sign of $\mathrm{tr}(U_I^2)$.
Since this trace is Weyl-permutation invariant, no Weyl permutation can compensate the twist. 
The two sides of the cut therefore correspond to distinct vacua, and a domain wall must connect the endpoints. 
At the mean-field level, a wall of tension $\tau_I>0$ gives the leading large-distance behavior
\begin{align}
    -\log\left|\left\langle
        H_I(p,p';\gamma)
    \right\rangle_{\mathrm{MF}}\right|
    =\tau_I R+O(1),
    \qquad R=|p-p'|\longrightarrow\infty ,
\end{align}
where $R$ is the endpoint separation on the plane.
This suppression is the two-dimensional signature of the area law for the $4$d 't~Hooft operator
with the unit magnetic probe.

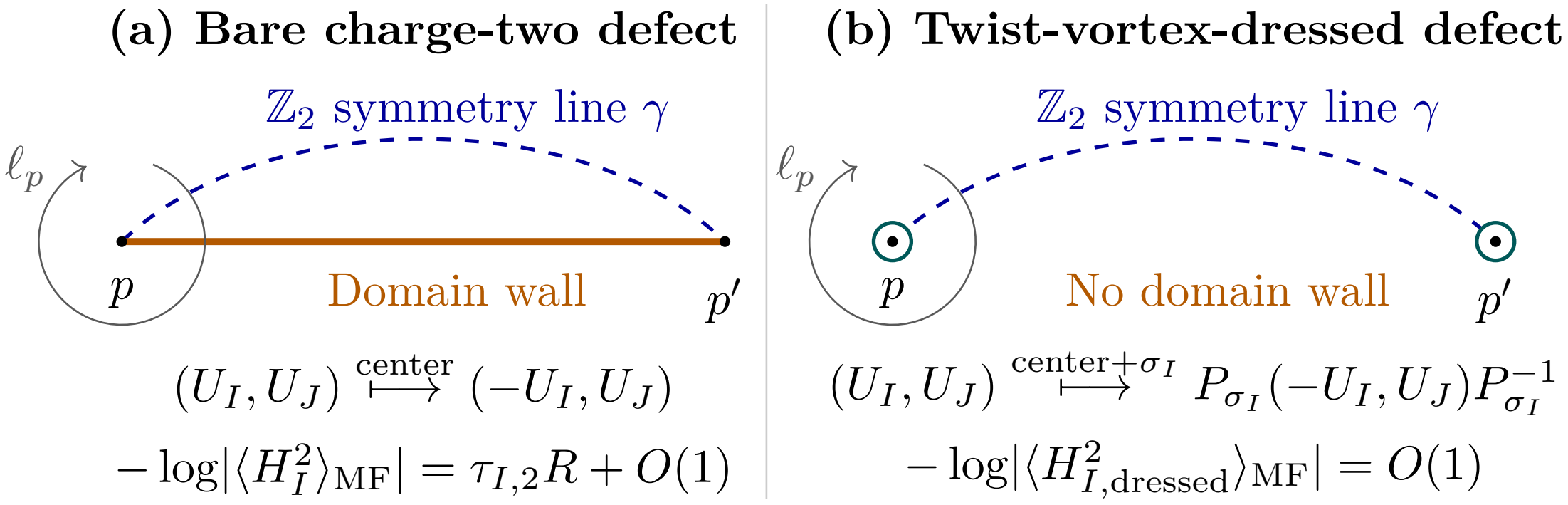
\begin{figure}[tbp]
    \centering
    \resizebox{0.98\linewidth}{!}{%
    \begin{tikzpicture}[
        font=\small,
        symmetry line/.style={blue!60!black, thick, dashed},
        domain wall/.style={orange!70!black, line width=1.5pt},
        circuit/.style={black!65, thin, ->},
        vortex/.style={draw=teal!70!black, fill=white, thick,
                       circle, inner sep=0pt, minimum size=8pt}
    ]
        \foreach \panel/\shift/\heading in {
            0/0/{(a) Bare charge-two defect},
            1/5.75/{(b) Twist-vortex-dressed defect}
        } {
            \begin{scope}[xshift=\shift cm]
                \coordinate (left endpoint) at (0.25,0);
                \coordinate (right endpoint) at (4.75,0);
                \node[font=\small\bfseries] at (2.5,1.56) {\heading};

                \draw[symmetry line] (left endpoint)
                    .. controls (1.30,1.02) and (3.70,1.02)
                    .. (right endpoint);
                \node[blue!60!black] at (2.83,0.98)
                    {$\mathbb Z_2$ symmetry line $\gamma$};

                \ifnum\panel=0\relax
                    \draw[domain wall] (left endpoint) -- (right endpoint);
                    \node[orange!70!black, below] at (2.75,-0.10)
                        {Domain wall};
                    \node at (2.5,-1.04)
                        {$ (U_I,U_J)
                           \overset{\mathrm{center}}{\longmapsto}
                           (-U_I,U_J) $};
                    \node at (2.5,-1.70)
                        {$-\log\lvert\langle H_I^2\rangle_{\mathrm{MF}}\rvert
                           = \tau_{I,2}R + O(1)$};
                \else
                    \node[vortex] at (left endpoint) {};
                    \node[vortex] at (right endpoint) {};
                    \node[orange!70!black, below] at (2.75,-0.10)
                        {No domain wall};
                    \node at (2.5,-1.04)
                        {$ (U_I,U_J)
                           \overset{\mathrm{center}+\sigma_I}{\longmapsto}
                           P_{\sigma_I}(-U_I,U_J)P_{\sigma_I}^{-1} $};
                    \node at (2.5,-1.70)
                        {$-\log\lvert
                           \langle H_{I,\mathrm{dressed}}^2\rangle_{\mathrm{MF}}
                           \rvert = O(1)$};
                \fi

                \draw[circuit] (left endpoint) ++(68:0.62)
                    arc[start angle=68, end angle=-245, radius=0.62];
                \node[black!65] at (-0.47,0.54) {$\ell_p$};
                \fill (left endpoint) circle[radius=1.15pt]
                      (right endpoint) circle[radius=1.15pt];
                \node[below] at (0.25,-0.14) {$p$};
                \node[below] at (4.75,-0.14) {$p'$};
            \end{scope}
        }
        \draw[black!20] (5.06,-1.92) -- (5.06,1.77);
    \end{tikzpicture}%
    }
    \caption{A charge-two center defect and its twist-vortex dressing
    in the $N=4$ monopole-Higgs vacuum. 
    The curved blue dashed line in
    both panels is the $\mathbb Z_2$ symmetry line along $\gamma$, which
    implements the unbroken center transformation $\mathrm{tr}(U_I)\mapsto -\mathrm{tr}(U_I)$. In this Figure, $(I,J)=(C,D)$ or $(D,C)$, depending on the center symmetry of interest..\\
    (a) For the bare insertion, the center twist takes $(U_I,U_J)$
    to $(-U_I,U_J)$ along the loop $\ell_p$ around the point $p$, which brings a configuration into a different representative of the same Weyl orbit. 
    The physical domain wall (straight orange solid line) connects
    the endpoints and contributes a cost $\tau_{I,2}R$ at large
    separation $R=|p-p'|$. \\
    (b) The green rings indicate the Weyl twist vortices with monodromies
    $\sigma_I$ at $p$ and $\sigma_I^{-1}$ at $p'$, where
    $\sigma_C=(13)(24)$ and $\sigma_D=(12)(34)$. 
    The combined center and Weyl transformations leave the pair $(U_I,U_J)$ fixed as $-\sigma_{I}U_I \sigma_{I}^{-1}=U_I$ and $\sigma_{I} U_J\sigma_{I}^{-1}=U_J$ for the mean-field vacua.
    The holonomies can therefore stay in the vacuum outside the cores,
    with an $O(1)$ cost at mean field. This is the perimeter-law
    behavior of the corresponding wrapped magnetic line.}
    \label{fig:twist-vortex-wall}
\end{figure}

For $q=2$, the center-symmetry defect sends $U_I$ to $-U_I$. 
As the Weyl-permutation redundancy is realized by the $S_N$ flat gauging, a constant diagonal representative cannot saturate this defect $U_I \to -U_I$. 
This bare disorder insertion therefore appears to require a wall even for charge two as one can see in Fig.~\ref{fig:twist-vortex-wall}~(a).
The semi-Abelian model admits another possibility for the choice of the charge-$2$ disorder operator by dressing the endpoints of disorder operators with a twist vortex operator, which imposes the specific conjugacy class of the Weyl permutation around the vortex (see Fig.~\ref{fig:twist-vortex-wall}~(b)) \cite{Hayashi:2026ijm}. 
Denoting it by $T_{[\sigma]}$ for $\sigma\in S_N$, we write the dressed disorder operator schematically as
\begin{align}
    H_{I,\mathrm{dressed}}^2(p,p';\gamma)
    =
    T_{[\sigma_I]}(p)\,
    H_I^2(p,p';\gamma)\,
    T_{[\sigma_I^{-1}]}(p') .
\end{align}
Here the two endpoint monodromies are paired with opposite orientations. 
Section~\ref{sec:lattice} gives the precise gauge-invariant definition of this dressing on the modified Villain lattice.

The dressing by the twist vortex can be justified as follows.\footnote{
There is an alternative justification from the perspective of dynamics.
We suppose that the $\operatorname{Rep}(S_N)$ symmetry is merely an emergent symmetry, which does not exists in the original ultraviolet(UV) theory.
For example, if we regard the semi-Abelian theory as the $T^2$ compactification of the $4$d Yang-Mills theory, such a symmetry is indeed absent.
Consequently, when matched onto the infrared effective theory, a UV magnetic order parameter is generically expressed as a linear combination of IR operators carrying all possible endpoint dressings consistent with the exact UV symmetries (without miraculous fine-tuning).
At long distances, its expectation value is naturally dominated by the non-vanishing sector.
Therefore, it is natural to consider the magnetic order parameter dressed by the twist vortex to find non-vanishing order parameter.
}
As a kinematical statement, the Wilson-'t~Hooft classification only implies that there exists some string order parameter with a charge-2 center defect such that it does not vanish in the monopole-Higgs phase. 
The dressing at the endpoints is always allowed as long as it is neutral under the center symmetry\footnote{The $\mathbb{Z}_N \times \mathbb{Z}_N$ charge at the endpoint of the string-order parameter corresponds to the SPT level.
Strictly speaking, the absolute SPT level is not physical because the ``endpoint charge of the string-order parameter'' depends on the UV regularization, and we will specify it in Sec.~\ref{sec:lattice}. 
In the present case, however, this identification remains valid regardless of the UV regularization: any changes of the UV regularization scheme can only shift the endpoint electric charge of $H$ by an integer, such as $H\mapsto HW^k$, which in turn shifts that of $H^2$ by a multiple of $2$.
Consequently, the condensation pattern $\langle H_I^2 \rangle \neq 0$ and $\operatorname{tr}(U_I^2) \neq 0$ is unaffected by the choice of UV regularization.
}.
Therefore, finding one string-order parameter under any suitable endpoint dressing (of other symmetry) is sufficient for consistency with the Wilson-'t Hooft classification.

To see this explicitly, consider the vacuum representative given above and let $P_\sigma$ denote the permutation matrix for $\sigma\in S_4$. 
Specifically, the following Weyl permutations
\begin{align}
    &\sigma_C=(13)(24),\qquad \sigma_D=(12)(34) \notag\\
    &\Leftrightarrow P_{\sigma_C}=\begin{pmatrix}
        0&0&1&0\\
        0&0&0&1\\
        1&0&0&0\\
        0&1&0&0
    \end{pmatrix},\quad 
    P_{\sigma_D}=\begin{pmatrix}
        0&1&0&0\\
        1&0&0&0\\
        0&0&0&1\\
        0&0&1&0
    \end{pmatrix}
\end{align}
satisfy
\begin{align}
    P_{\sigma_I}U_I P_{\sigma_I}^{-1}=-U_I,\qquad
    P_{\sigma_I}U_J P_{\sigma_I}^{-1}=U_J
    \qquad (J\ne I)
\end{align}
for the mean-field monopole-Higgs vacua~\eqref{eq:MH-vacua} and compensate the $(\mathbb{Z}_2)_I$ symmetry action. 
Thus, the insertion of the twist-vortex-dressed disorder operator admits a classical saddle in which the holonomies remain in the same vacuum away from the endpoint cores. 
As a consequence, its classical action has no domain-wall contribution proportional to $R$, which gives
\begin{align}
    \left|\left\langle
        H_{I,\mathrm{dressed}}^2(p,p';\gamma)
    \right\rangle_{\mathrm{MF}}\right|
    \longrightarrow O(1)>0
    \qquad (R\longrightarrow\infty).
\end{align}
While the unit magnetic probe $H_I$ necessarily sources a domain wall and shows the area-law behavior in the $4$d perspective, the charge-two probe $H^2_{I,\mathrm{dressed}}$ does not have the exponential suppression as no domain wall is necessary. 
This behavior of the disorder parameters confirms that the classical vacua (\ref{eq:MH-vacua}) correspond to the spontaneous symmetry breaking $\mathbb{Z}_4\times \mathbb{Z}_4\xrightarrow{\mathrm{SSB}}\mathbb{Z}_2\times \mathbb{Z}_2$ without any SPT stacking, i.e. the $2$d counterpart of the monopole-Higgs phase, and the twist-vortex dressing is essential to realize the screening behavior expected from the Wilson-'t~Hooft classification.
This is the main conclusion of this section.


\paragraph{Definition of twist vortices and its subtlety:}

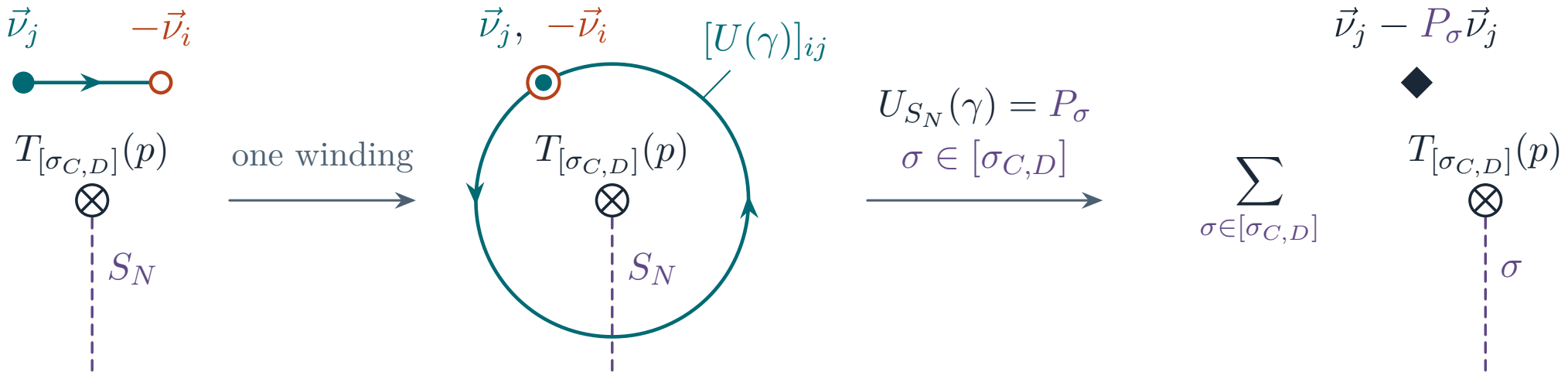
\begin{figure}[t]
  \centering
  \resizebox{0.95\linewidth}{!}{\begingroup
\definecolor{wInk}{HTML}{192736}
\definecolor{wLine}{HTML}{006A74}
\definecolor{wAnti}{HTML}{B64119}
\definecolor{wGrey}{HTML}{4C6072}
\definecolor{wCut}{HTML}{5F4784}

\def\qp{\textcolor{wLine}{\vec\nu_j}}
\def\qn{\textcolor{wAnti}{-\vec\nu_i}}
\def\core#1{%
  \draw[wCut,dash pattern=on 2.9pt off 2.25pt,line width=.77pt]
    (0,0)--(0,-18);
  \draw[wInk,fill=white,line width=.8pt] (0,0) circle (1.6);
  \draw[wInk,line width=.8pt]
    (-1.11,1.11)--(1.11,-1.11)
    (-1.11,-1.11)--(1.11,1.11);
  \node[text=wCut,anchor=west] at (1.3,-7) {$#1$};
  \node at (0,4.65) {$T_{[\sigma_{C,D}]}(p)$};
}

\resizebox{\linewidth}{!}{%
\begin{tikzpicture}[
  x=1mm,y=1mm,text=wInk,line cap=round,line join=round,
  every node/.style={inner sep=.45pt,font=\normalsize},
  wire/.style={draw=wLine,line width=1.03pt},
  tip/.style={postaction={decorate},decoration={markings,
    mark=at position #1 with
    {\arrow{Stealth[length=2.3mm,width=1.85mm]}}}},
  nextpanel/.style={draw=wGrey,line width=.68pt,
    -{Stealth[length=2.15mm,width=1.7mm]}}
]

\core{S_N}
\draw[wire,tip=.58] (-7,12)--(7,12);
\fill[wLine] (-7,12) circle (1.12);
\draw[wAnti,fill=white,line width=1pt] (7,12) circle (1.04);
\node[font=\large] at (-7,17.6) {$\qp$};
\node[font=\large] at (7,17.6) {$\qn$};

\draw[nextpanel] (14,0)--(33,0);
\node[font=\small,text=wGrey] at (23.5,4.4) {one winding};

\begin{scope}[xshift=53mm]
  \core{S_N}
  \draw[wire,postaction={decorate},decoration={markings,
    mark=at position .172 with
      {\arrow{Stealth[length=2.35mm,width=1.85mm]}},
    mark=at position .672 with
      {\arrow{Stealth[length=2.35mm,width=1.85mm]}}}]
    (-7,12) arc[start angle=120.25644,
                delta angle=360,radius=13.89244];
  \node[text=wLine,anchor=west] at (8.95,16.2)
    {$[U(\gamma)]_{ij}$};
  \draw[wLine,line width=.46pt] (12,13.2)--(9.25,10.4);
  \draw[wAnti,fill=white,line width=.94pt]
    (-7,12) circle (1.62);
  \fill[wLine] (-7,12) circle (.86);
  \node[font=\large] at (-7,17.6) {$\qp,\ \qn$};
\end{scope}

\begin{scope}[xshift=91mm]
  \draw[nextpanel] (-12,0)--(12,0);
  \node at (0,9.5)
    {$U_{S_N}(\gamma)=\textcolor{wCut}{P_\sigma}$};
  \node[text=wCut] at (0,4.15)
    {$\sigma\in[\sigma_{C,D}]$};
\end{scope}

\node at (119,0)
  {$\displaystyle\sum_{\textcolor{wCut}{\sigma\in[\sigma_{C,D}]}}$};

\begin{scope}[xshift=142mm]
  \core{\sigma}
  \fill[wInk] (-7,13.63)--(-5.37,12)
    --(-7,10.37)--(-8.63,12)--cycle;
  \node[font=\large] at (-7,17.6)
    {$\vec\nu_j-\textcolor{wCut}{P_\sigma}\vec\nu_j$};
\end{scope}

\end{tikzpicture}%
}
\endgroup}
  \caption{
  Infinitesimal pair creation and annihilation in the presence of a twist vortex $T_{[\sigma_{C,D}]}(p)$ ($\otimes$).
The solid curve denotes the $S_N$ Wilson line, and the dashed ray
represents an $S_N$ transformation line (As $S_N$ is gauged, this line is physically invisible, and the twist vortex is genuine point operator).
The open endpoint winds once around the vortex and rejoins the
fixed endpoint, closing the Wilson line into a loop $\gamma$.
The twist vortex fixes its holonomy up to conjugation.
For each $\sigma\in[\sigma_{C,D}]$, the fusion of the two endpoints
leaves a vertex operator ($\blacklozenge$) of charge
$\vec{\nu}_j-P_\sigma\vec{\nu}_j$.
As we can consider the arbitrary infinitesimal loop, this suggests that a certain electric or magnetic charge must condensate on the twist vortex.
}
  \label{fig:pair-creation-S4-base}
\end{figure}

We have seen that the twist vortex plays an important role in understanding the behavior of the order parameter in semi-Abelian theories. 
However, defining a twist vortex in the presence of additional gauge redundancies (or compact-boson periodicity) contains a subtle issue. 
To see this, consider the following thought experiment: in the presence of a twist vortex, we create a weight-charge pair, wind one of them around the vortex, and then annihilate the pair (see Fig.~\ref{fig:pair-creation-S4-base}).

We consider the twist vortex used above.
Its conjugacy class is the double-transposition class: $[\sigma_C] = [\sigma_D]$.
We call this twist vortex $T_{[\sigma_{C,D}]}(p)$.
Remember that the twist vortex is equivalent to imposing the ``boundary condition'' so that its infinitesimal $S_N$ Wilson loop must be in the conjugacy class $[\sigma_{C,D}]$.

The pair can be denoted by $\sum_{i,j=1}^N\rme^{-\im \vec{\nu}_i\cdot \vec{\phi} } [U_{S_N}(\gamma)]_{ij} \rme^{\im \vec{\nu}_j\cdot \vec{\phi} }$.
Here, $U_{S_N}(\gamma)$ denotes the Wilson line in the permutation representation of $S_N$ connecting the two charges. When we bring the two charges back to the same point, the Wilson line winds around the twist vortex, and its holonomy is given by a representative $\sigma$ of the specified conjugacy class. Thus, with the holonomy $[U_{S_N}(\gamma)]_{ij} = (P_\sigma)_{ij} = \delta_{i,\sigma(j)}$, the pair annihilation leaves, 
\begin{align}
    T_{[\sigma_{C,D}]}(p) \sum_{i,j=1}^N\rme^{-\im \vec{\nu}_i\cdot \vec{\phi} } [U_{S_N}(\gamma)]_{ij} \rme^{\im \vec{\nu}_j\cdot \vec{\phi} } \rightarrow T_{[\sigma_{C,D}]}(p) \sum_{\sigma \in [\sigma_{C,D}]} \sum_{i=1}^N \rme^{\im(\vec{\nu}_i-P_\sigma\vec{\nu}_i)\cdot\vec{\phi}},
\end{align}
where we remember the $S_N$ gauge field around the twist vortex, in order to express this in the gauge-invariant way.
For example, for $\sigma=\sigma_C=(13)(24)$, this gives
$2\cos(\vec{\alpha}_{13}\cdot\vec{\phi})+
2\cos(\vec{\alpha}_{24}\cdot\vec{\phi})$,
where $\vec{\alpha}_{ij}=\vec{\nu}_i-\vec{\nu}_j$.
Hence, by this pair-creation and pair-annihilation procedure, a nontrivial root charge appears on the twist vortex.
We can repeat the same procedure for the vortex operator $\rme^{\im \vec{\alpha}\cdot \vec{\tilde{\phi}}}$.

Since the above process can be performed within an arbitrarily small neighborhood of the twist vortex, we expect it to leave the twist vortex unchanged (up to a local renormalization).
This leads to the requirement that the twist vortex must carry charge-$(1-P_{\sigma_C}) \Lambda_{\mathrm{weights}} = \mathbb{Z} \vec{\alpha}_{1,2} \oplus \mathbb{Z} \vec{\alpha}_{3,4} $ electric condensation (conjugated by $S_N$ gauge) and charge-$(1-P_{\sigma_C})  \Lambda_{\mathrm{roots}} = \{ (m_1-m_2)\vec{\alpha}_{1,2} + (m_1 + m_2)\vec{\alpha}_{3,4} ~;~m_1,m_2 \in \mathbb{Z}\}$ magnetic condensation. \footnote{Equivalently, the same condensation can be also required when we consider the change of the lift (or $2 \pi \Lambda_{\mathrm{roots}}$ and $2 \pi \Lambda_{\mathrm{weights}}$ gauge transformation).
For example, if the lift change $\vec{\phi} \mapsto \vec{\phi} + 2\pi \vec{\alpha}$ ~($\vec{\alpha} \in \Lambda_{\mathrm{roots}}$) passes through the twist vortex, it would leave the disorder operator $\rme^{\im (\vec{\alpha} - P_\sigma \vec{\alpha}) \cdot \vec{\tilde{\phi}}}$, because the disorder operator can be regarded as the endpoint of the periodicity transformation line defect.
This observation is more akin to the issue of gauge invariance in the presence of a twist vortex in the modified Villain formulation.
}

Note that, unlike the cyclic permutation, this requires nontrivial subset of the root lattice: if we take the representative $\sigma = \sigma_C$, the condensed electric charge is $(1-P_{\sigma_C}) \Lambda_{\mathrm{weights}} = \mathbb{Z} \vec{\alpha}_{1,2} \oplus \mathbb{Z} \vec{\alpha}_{3,4} $, and the magnetic charge is $(1-P_{\sigma_C})  \Lambda_{\mathrm{roots}} = \{ (m_1-m_2)\vec{\alpha}_{1,2} + (m_1 + m_2)\vec{\alpha}_{3,4} ~;~m_1,m_2 \in \mathbb{Z}\}$.

The above observation suggests that the definition of a twist vortex requires some care.
At least we have to assign condensation of some charge in order to make it consistent with the gauge invariance.
Moreover, Jacobson~\cite{Jacobson:2024muj} showed that even in $O(2)$ gauge theory, which corresponds to $N=2$ case, twist vortices exhibit a rich structure
in the spectrum of electric and magnetic charges they support.
To define twist vortices consistently and elucidate their structure in our setting, we turn to the modified Villain formulation.

\section{Lattice construction of the twist-vortex-dressed operator}
\label{sec:lattice}

So far, we have shown that the $2$d semi-Abelian Cardy-Rabinovici model, the $S_N$-gauged multicomponent compact boson system, is a natural extension of the $2$d Cardy-Rabinovici model (the simple Abelian picture), minimally incorporating the non-Abelian origin.
In particular, we see that the monopole-Higgs phase can be realized within this framework.

For the correct behavior of the string order parameter $H$, the dressing by the twist vortex played an important role.
As pointed out above, the definition of the twist vortex requires much care.
In addition, generally, the string-order parameter or SPT phase should be defined in a fixed UV regularization scheme.

The modified Villain formulation provides a natural framework for addressing the issues. 
A particularly appealing feature of this formulation is that it incorporates both the compact bosons and their duals as local lattice fields while preserving the relevant symmetries and anomalies of the continuum theory even at finite lattice spacing. 
This allows us to construct twist vortex operators explicitly and gauge-invariantly and investigate their properties directly on the lattice. 
An additional advantage is that the electric-magnetic duality is exact on the lattice, making the electromagnetic structure of twist vortices particularly transparent.

We implement these conditions in a modified Villain formulation with a common $S_N$ gauge field, generalizing the charge-conjugation gauging of Ref.~\cite{Jacobson:2024muj}.
Here, let us approximate $2$d torus spacetime $T^{2}_{AB}$ as the 2d square lattice $\Gamma = \big(\mathbb{Z}/L \mathbb{Z}\big)^{2}$ of size $L=L_{A}=L_{B}$ with the periodic boundary condition. 
We write the lattice sites as $x,y,\ldots \in \Gamma$, the directions as $\mu,\nu,\ldots \in \{1,2\}$, and the unit vector along the $\mu$ direction as $\hat{\mu}$. 
We also use the dual lattice sites defined by $\tilde{x}=x+\frac{1}{2}(\hat{1}+\hat{2})$.

\subsection{Modified Villain lattice for the semi-Abelian Cardy--Rabinovici model}
\label{subsec:{Lattice  multi-component compact boson theory}}

We first construct the compact bosons before gauging $S_N$. 
This step identifies the ordinary winding carried by a magnetic insertion. 
The next subsection introduces the Weyl gauge field that allows the color labels themselves to be permuted around the insertion.

\subsubsection{Multi-component compact bosons on the modified Villain lattice}

For each compact direction $I=C,D$, the eigenangle field $\vec{\phi}_I$ takes values in the Cartan torus $\mathfrak{t}/(2\pi\Lambda_{\mathrm{root}})$, where $\mathfrak{t}=\{\vec{v}\in\mathbb{R}^N\mid\sum_i v^{(i)}=0\}$.
To put this field on the lattice, we choose a real representative $\vec{\phi}_I(x)\in\mathfrak{t}$ at each site. 
Representatives at neighboring sites can differ by a period even when the underlying angles are close. 
The Villain link variable $\vec{n}_{I,l}$ accounts for this ambiguity~\cite{Villain:1974ir}.
The combination that measures the change of the compact field along a link is
\begin{align}
    (D_{n}\vec{\phi}_{I})_{l}
    =(\diff\vec{\phi}_I)_l+2\pi\vec{n}_{I,l},
    \qquad \vec{n}_{I,l}\in\Lambda_{\mathrm{root}} .
\end{align}
Indeed, changing the representative at each site leaves $\vec{X}_{I,l}$ invariant under
\begin{align}
    \vec{\phi}_I\mapsto\vec{\phi}_I-2\pi\vec{k}_I,\qquad
    \vec{n}_I\mapsto\vec{n}_I+\diff\vec{k}_I,
    \qquad \vec{k}_I(x)\in\Lambda_{\mathrm{root}} .
    \label{eq:electric_gauge_trans}
\end{align}
In the simple-root basis $\vec{\alpha}_i=\vec e_i-\vec e_{i+1}$, we have $\vec{\phi}_I=\sum_{i=1}^{N-1}\phi_I^{[i]}\vec{\alpha}_i$ and $\vec{n}_I=\sum_{i=1}^{N-1}n_I^{[i]}\vec{\alpha}_i$, with real site variables $\phi_I^{[i]}$ and integer link variables $n_I^{[i]}$.

The circulation of $\vec X_I$ around a plaquette $p$ measures the winding of the compact field around that plaquette,
\begin{align}
    \frac{1}{2\pi}\sum_{l\in\partial p} (D_{n}\vec{\phi}_{I})_{l}
    =(\diff\vec n_I)_p ,
\end{align}
where the links are oriented along $\partial p$. 
Thus a nonzero $(\diff\vec n_I)_p$ describes a vortex. 
In the modified Villain formulation, a compact field $\tilde{\vec{\phi}}_I$ on the dual lattice imposes zero vorticity in the absence of magnetic insertions~\cite{Gattringer:2018dlw,Sulejmanpasic:2019ytl, Sulejmanpasic:2020lyq,Anosova:2022cjm,Anosova:2022yqx, Jacobson:2023cmr,Katayama:2025pmz}. 
Since the vorticity takes values in the root lattice, its Fourier-conjugate variable is periodic on the dual lattice, which for $SU(N)$ is the weight lattice:
\begin{align}
    \vec{\tilde{\phi}}_I
    =\sum_{i=1}^{N-1}\tilde{\phi}_I^{[i]}\vec{\mu}_i,\qquad
    \vec{\tilde{\phi}}_I
    \sim\vec{\tilde{\phi}}_I-2\pi\vec{\tilde{k}}_I,\qquad
    \vec{\tilde{k}}_I\in\Lambda_{\mathrm{weight}} .
    \label{eq:magnetic_gauge_trans}
\end{align}
Here the fundamental weights obey
$\vec{\alpha}_i\cdot\vec{\mu}_j=\delta_{ij}$.

With these variables, the free lattice action is
\begin{align}
    S_{\mathrm{free},\theta}
    ={}&\sum_{I=C,D}\frac{R_I^2}{4\pi}
         \sum_l | (D_{n}\vec{\phi}_{I})_{l} |^2
       +\im\sum_p\left[
          \diff\vec n_C\cup\vec{\tilde{\phi}}_C
          +\vec{\tilde{\phi}}_D\cup\diff\vec n_D
       \right]_p
       +\im\theta Q_{\mathrm{top}},
       \label{eq:latticeAction_free-multi}\\
    Q_{\mathrm{top}}
    ={}&\frac{1}{4\pi^2}\sum_p
        [ D_{n} \vec{\phi}_{C} \cup D_{n} \vec{\phi}_{D}]_p .
\end{align}
The cup products include the inner product, with the lattice conventions of Appendix~\ref{appendix_lattice-notation}.
The partition function of the free theory is
\begin{align}
    Z_{\mathrm{free},\theta}(R_C,R_D)
    =
    \int
    \prod_{I=C,D}
    \left[\Diff\vec{\phi}_I\,\Diff\vec{\tilde{\phi}}_I\right]
    \sum_{\substack{
        \vec n_{I,l}\in\Lambda_{\mathrm{root}}\\
        I=C,D,\ \mathrm{all}\ l}}
    \exp\!\left[
        -S_{\mathrm{free},\theta}
        [\vec{\phi},\vec{\tilde{\phi}},\vec n]
    \right].
\end{align}
Here the sum runs independently over a root-lattice vector on each link for each of the two fields.
The measures are the normalized Haar measures on the corresponding compact tori.
In the simple-root basis for $\vec{\phi}_I$ and the fundamental-weight basis for $\tilde{\vec{\phi}}_I$, they read
\begin{align}
    \int\Diff\vec{\phi}_I
    &=
    \prod_x\prod_{i=1}^{N-1}
    \int_{-\pi}^{\pi}\frac{\diff\phi_I^{[i]}(x)}{2\pi},
    &
    \int\Diff\vec{\tilde{\phi}}_I
    &=
    \prod_{\tilde x}\prod_{i=1}^{N-1}
    \int_{-\pi}^{\pi}
    \frac{\diff\tilde{\phi}_I^{[i]}(\tilde x)}{2\pi}.
\end{align} 
Integrating out $\vec{\tilde{\phi}}_I$ imposes $\diff\vec n_I=0$ on every plaquette.
On a periodic lattice, this constraint still allows winding around a noncontractible cycle.
In these sectors $D_{n}\vec{\phi}_{I}/(2\pi)$ has root-lattice periods, so the pairing of the $C$ and $D$ windings gives an integer $Q_{\mathrm{top}}$.

The electric and magnetic observables have a simple interpretation in this formulation. 
For each $I=C,D$, the free theory admits constant shifts of both $\vec{\phi}_I$ and $\vec{\tilde{\phi}}_I$.
After their respective periodic identifications, the shift
symmetries become \eqref{eq:sym-freemulticompact}. 
An electric vertex and a magnetic vertex are given, respectively, by
\begin{align}
    V_{\vec w,I}(x)
    &=\exp\!\left(\im\vec w\cdot\vec{\phi}_I(x)\right),
    &\vec w&\in\Lambda_{\mathrm{weight}},\\
    M_{\vec r,I}(\tilde x)
    &=\exp\!\left(\im\vec r\cdot
                         \vec{\tilde{\phi}}_I(\tilde x)\right),
    &\vec r&\in\Lambda_{\mathrm{root}} .
\end{align}
The allowed charges follow the mutual locality condition $\vec w\cdot\vec r\in\mathbb Z$. 
The electric vertex measures an eigenangle through its phase. 
The magnetic vertex changes the winding constraint: at its insertion, the integral over the dual field selects vorticity $\vec r$ in place of zero.
For example, a pair $M_{\vec r,I}(\tilde x)M_{-\vec r,I}(\tilde y)$ creates a vortex and an antivortex at the corresponding plaquettes.

The $\theta$ term couples the windings in the two compact directions.
One consequence is the lattice counterpart of the Witten effect~\cite{Witten:1979ey}.
A shift $\theta\mapsto\theta+2\pi$ can be compensated by the change of variables
\begin{align}
    \vec{\tilde{\phi}}_C(\tilde x)
    &\mapsto\vec{\tilde{\phi}}_C(\tilde x)-\vec{\phi}_D(x),
    &
    \vec{\tilde{\phi}}_D(\tilde x)
    &\mapsto\vec{\tilde{\phi}}_D(\tilde x)+\vec{\phi}_C(x),
\end{align}
with the primal and dual sites paired as in Appendix~\ref{appendix_lattice-notation}.
These shifts respect the compact identifications because $\Lambda_{\mathrm{root}}\subset\Lambda_{\mathrm{weight}}$.
For example, the first substitution gives $M_{\vec r,C}\mapsto M_{\vec r,C}V_{-\vec r,D}$.
Thus the $2\pi$ shift preserves the partition function while mapping a magnetic insertion to a dyonic one.

The partition function also admits an exact dual representation at finite lattice spacing. 
We obtain it by applying Poisson summation to the root-lattice link variables $\vec n_{I,l}$.
The Fourier labels belong to the reciprocal lattice
\begin{align}
    \Lambda_{\mathrm{root}}^\vee
    =
    \left\{
        \vec w\in\mathfrak t
        \ \middle|\
        \vec w\cdot\vec r\in\mathbb Z
        \ \text{for all }\vec r\in\Lambda_{\mathrm{root}}
    \right\}
    =\Lambda_{\mathrm{weight}} .
\end{align}
Thus the resummed partition function is a sum over weight-lattice variables $\tilde{\vec n}_{I,\tilde l}$ on the dual links. 
Performing the Gaussian integrals as described in Appendix~\ref{appendix_duality-lattice}, we obtain
\begin{align}
    Z_{\mathrm{free},\theta}(R_C,R_D)
    =
    \mathcal N
    \int
    \prod_{I=C,D}
    \left[\Diff\vec{\phi}_I\,\Diff\vec{\tilde{\phi}}_I\right]
    \sum_{\substack{
        \tilde{\vec n}_{I,\tilde l}\in\Lambda_{\mathrm{weight}}\\
        I=C,D,\ \mathrm{all}\ \tilde l}}
    \exp\!\left[
        -\tilde S_{\mathrm{free}}
        [\vec{\tilde{\phi}},\vec{\phi},\tilde{\vec n}]
    \right],
\end{align}
where $\mathcal N$ is independent of the fields. 
Defining $ D_{\tilde{n}}\vec{\tilde{\phi}}_{I}=\diff\vec{\tilde{\phi}}_I +2\pi\vec{\tilde n}_I$, we write the dual action as
\begin{align}
    \tilde S_{\mathrm{free}}
    ={}&
    \sum_{I=C,D}\frac{\tilde R_I^2}{4\pi}
    \sum_{\tilde l}|(D_{\tilde{n}}\vec{\tilde{\phi}}_{I})_{\tilde{l}}|^2
    +\im\sum_{\tilde p}
    \left[
        \vec{\phi}_C\cup\diff\vec{\tilde n}_C
        +\diff\vec{\tilde n}_D\cup\vec{\phi}_D
    \right]_{\tilde p}
    \notag\\
    &+\frac{\im\tilde\theta}{4\pi^2}
    \sum_{\tilde p}
    [D_{\tilde{n}}\vec{\tilde{\phi}}_{D} \cup D_{\tilde{n}} \vec{\tilde{\phi}}_{C}]_{\tilde p}.
\end{align}
With $\mathcal R =R_C^2R_D^2+(\theta/2\pi)^2$, the dual couplings are~\cite{Katayama:2025pmz}
\begin{align}
    \tilde R_C^2=\frac{R_D^2}{\mathcal R},\qquad
    \tilde R_D^2=\frac{R_C^2}{\mathcal R},\qquad
    \tilde\theta=-\frac{\theta}{\mathcal R}.
    \label{new-Coupling}
\end{align}
The exchange of roles is explicit in the two actions.
In the original representation, integrating over $\tilde{\vec{\phi}}_I$ imposes $\diff\vec n_I=0$. 
In the dual representation, $\vec{\tilde{\phi}}_I$ has the kinetic term, and integrating over $\vec{\phi}_I$ imposes $\diff\vec{\tilde n}_I=0$. 
At $\theta=0$, the couplings reduce to $\tilde R_I=1/R_I$.

So far, a single global permutation relabels the color components of both holonomies. 
This common $S_N$ action preserves the root and weight lattices and all inner products in the action.
In the holonomy model, however, the ordering of the eigenvalue pairs is a local gauge choice.
To compare fields at neighboring sites, we must specify how their color labels are identified.
In the next subsection, we introduce an $S_N$ gauge field on the links that transports both the $C$ and $D$ labels by the same permutation. 
Its holonomy around a defect can then permute the eigenvalue pairs. 
This is the additional degree of freedom needed to construct the twist-vortex dressing and determine the electric charge of the resulting endpoint.

\subsubsection{\texorpdfstring{$S_{N}$}{S{N}} gauging on the lattice}
\label{subsubsec:{SN gauging on the lattice}}

We now introduce the gauge field for the common Weyl permutation of the two compact bosons by the link variable $S_{\mu}(x)\in S_N$.
Before gauging, the $i$th component  at one site is compared directly with the $i$th component at a neighboring site.
In the holonomy model, the ordering of the eigenvalue pairs $(\phi_C^{(i)},\phi_D^{(i)})$ is a local gauge choice, and 
the same link variable $S_{\mu}(x)$ acts on both $\vec{\phi}_C$ and $\vec{\phi}_D$.

We represent $S_N$ by permutation matrices. 
Under a local change of color labels by $G(x)\in S_N$ at each site, the fields transform as
\begin{align}
    S_\mu(x)&\mapsto G(x)S_\mu(x)G^{-1}(x+\hat\mu),\\
    \vec\phi_I(x)&\mapsto G(x)\vec\phi_I(x),\qquad
    \vec n_{I,\mu}(x)\mapsto G(x)\vec n_{I,\mu}(x),\\
    \vec{\tilde \phi}_I(\tilde x)&\mapsto
    G(x)\vec{\tilde \phi}_I(\tilde x),\qquad I=C,D .
\end{align}
Here a link cochain carries its color index at its initial site, and the dual site $\tilde x$ is associated with the base site $x$ of its plaquette. 
For example, the covariant difference is
\begin{align}
    (\diff_S\vec\phi_I)_\mu(x)
    =S_\mu(x)\vec\phi_I(x+\hat\mu)-\vec\phi_I(x).
\end{align}
Both terms now carry a color index at $x$.
The twisted cup product $\cup_S$ uses the same prescription: it transports the two factors to a common site before taking their inner product.
See Figure \ref{fig:twisted-differentials} for a pictorial representation.
Our lattice conventions are given in Appendix~\ref{appendix_lattice-notation}, following the approach to discrete gauging in Ref.~\cite{Jacobson:2024muj}.

In the absence of twist-vortex insertions, gauging amounts to summing over flat $S_N$ link configurations modulo local Weyl transformations. 
Flatness requires the ordered holonomy $P_p$ around each plaquette to be the identity,
\begin{equation}
    P_{p}:=S_{1}(x)S_{2}(x+\hat{1})S_1^T(x+\hat{2})S_2^T(x) \overset{!}{=} \bm{1}. 
    \label{eq:SN_flatness}
\end{equation}
It still allows nontrivial Weyl holonomies around noncontractible cycles. 
Thus the gauged theory includes sectors in which the eigenvalue pairs return to themselves up to a common permutation around such a cycle.

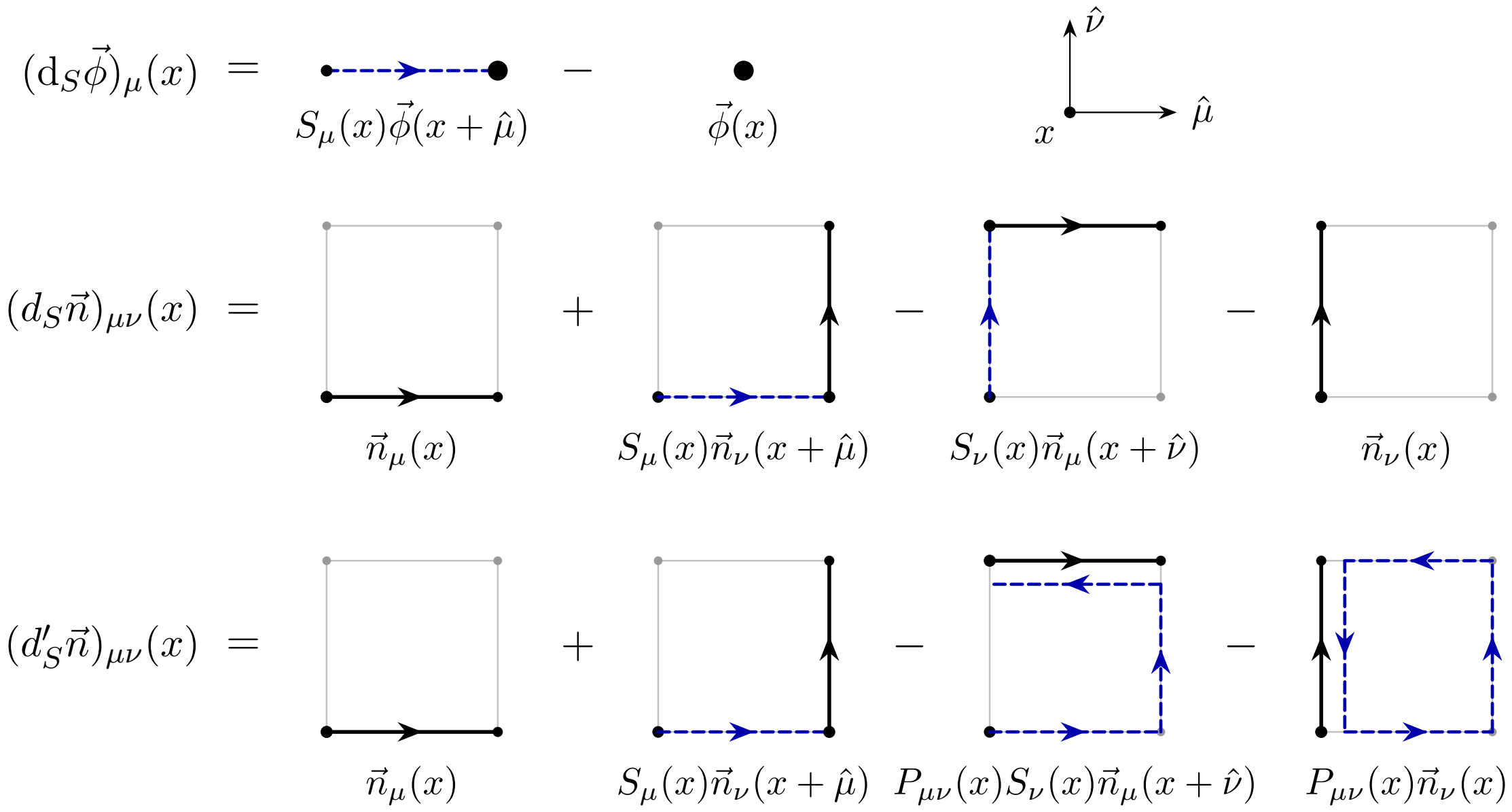
\begin{figure}[tbp]
\centering
\resizebox{0.98\linewidth}{!}{%
\begin{tikzpicture}[
  x=1cm,y=1cm, line cap=round,line join=round,
  midarrow/.style={postaction={decorate},decoration={markings,
    mark=at position .56 with {\arrow{Stealth[length=2.3mm,width=1.8mm]}}}},
  field/.style={black,line width=1pt,midarrow},
  pathS/.style={blue!68!black,line width=.85pt,dash pattern=on 3pt off 1.6pt,
    midarrow},
  lattice/.style={black!24,line width=.45pt},
  term/.style={font=\small,inner sep=1pt},
  op/.style={font=\large,inner sep=0pt}]
\def\cell#1#2{%
  \coordinate (A) at (#1,#2);
  \coordinate (B) at ([xshift=16mm]A);
  \coordinate (C) at ([yshift=16mm]B);
  \coordinate (D) at ([yshift=16mm]A);
  \draw[lattice] (A) rectangle (C);
  \foreach \v in {B,C,D} \fill[black!40] (\v) circle (1.15pt);
  \fill (A) circle (1.55pt);}
\def\edgefield#1#2{%
  \draw[field] (#1)--(#2);
  \fill (#1) circle (1.6pt);
  \fill (#2) circle (1.35pt);}
\def\underterm#1{\node[term] at ([xshift=8mm,yshift=-5mm]A) {$#1$};}
\node[anchor=east] at (2.45,2.15) {$(\diff_S\vec{\phi})_\mu(x)$};
\node[op] at (2.72,2.15) {$=$};
\draw[pathS] (3.5,2.15)--(5.1,2.15);
\fill (3.5,2.15) circle (1.55pt);
\fill (5.1,2.15) circle (2.65pt);
\node[term] at (4.3,1.65) {$S_\mu(x)\vec\phi(x+\hat\mu)$};
\node[op] at (5.85,2.15) {$-$};
\fill (7.4,2.15) circle (2.65pt);
\node[term] at (7.4,1.65) {$\vec\phi(x)$};
\begin{scope}[shift={(10.45,1.76)},font=\small]
  \draw[-{Stealth},thin] (0,0)--(1,0) node[right] {$\hat\mu$};
  \draw[-{Stealth},thin] (0,0)--(0,.87) node[right] {$\hat\nu$};
  \fill (0,0) circle (1.55pt) node[below left] {$x$};
\end{scope}
\foreach \y/\diff in {-.90/d_S,-4.03/d'_S}{
  \node[anchor=east] at (2.45,\y+.8) {$(\diff\vec n)_{\mu\nu}(x)$};
  \foreach \xx/\sign in {2.72/=,5.85/+,8.95/-,12.05/-}
    \node[op] at (\xx,\y+.8) {$\sign$};
  \cell{3.5}{\y}
  \edgefield{A}{B}
  \underterm{\vec n_\mu(x)}
  \cell{6.6}{\y}
  \draw[pathS] (A)--(B);
  \edgefield{B}{C}
  \underterm{S_\mu(x)\vec n_\nu(x+\hat\mu)}
}
\cell{9.7}{-.90}
\draw[pathS] (A)--(D);
\edgefield{D}{C}
\underterm{S_\nu(x)\vec n_\mu(x+\hat\nu)}
\cell{12.8}{-.90}
\edgefield{A}{D}
\underterm{\vec n_\nu(x)}
\def\pathgap{2.2mm}
\cell{9.7}{-4.03}
\coordinate (Ci) at ([yshift=-\pathgap]C);
\coordinate (Di) at ([yshift=-\pathgap]D);
\draw[pathS] (A)--(B);
\draw[pathS] (B)--(Ci);
\draw[pathS] (Ci)--(Di);
\edgefield{D}{C}
\underterm{P_{\mu\nu}(x)S_\nu(x)\vec n_\mu(x+\hat\nu)}
\cell{12.8}{-4.03}
\coordinate (Ai) at ([xshift=\pathgap]A);
\coordinate (Di) at ([xshift=\pathgap]D);
\draw[pathS] (Ai)--(B);
\draw[pathS] (B)--(C);
\draw[pathS] (C)--(Di);
\draw[pathS] (Di)--(Ai);
\edgefield{A}{D}
\underterm{P_{\mu\nu}(x)\vec n_\nu(x)}
\end{tikzpicture}%
}
\caption{Twisted differentials on an $S_N$-gauged square lattice.
Large black dots in the first row denote insertions of the site field $\vec\phi$,
and solid black arrows in the lower rows denote the oriented links carrying
$\vec n$. Dashed blue arrows trace the paths from $x$ to the base points of
the fields. The last two terms of $\diff_{S}^{\prime}$ differ from those of $\diff_S$ by the
plaquette holonomy
$P_{\mu\nu}(x)=S_\mu(x)S_\nu(x+\hat\mu)S_\mu^{T}(x+\hat\nu)S_\nu^{T}(x)$.
For a flat connection, $P_{\mu\nu}(x)=\mathbf{1}$ and the two rows coincide.}
\label{fig:twisted-differentials}
\end{figure}

For a fixed $S_N$ gauge field, define the Villain link variable
\begin{align}
    D_{n}^{S}\vec{\phi}_{I} =\diff_S\vec\phi_I+2\pi\vec n_I .
\end{align}
The semi-Abelian Cardy-Rabinovici lattice action is 
\begin{align}
    S_{\mathrm{sCR},\theta}
    ={}&
    \sum_{I=C,D}\frac{R_I^2}{4\pi}\sum_l|(D_{n}^{S}\vec{\phi}_{I})_{l}|^2
    +\im\sum_p
      \left[
        \diff'_S\vec n_C\cup_S\vec{\tilde \phi}_C
        +\vec{\tilde \phi}_D\cup_S\diff_S\vec n_D
      \right]_p \notag\\
     &+\im\theta Q_{\mathrm{top}}^S + V_{\mathrm{sCR}}[U_{C},U_{D}]
    \\
    Q_{\mathrm{top}}^S
    ={}&\frac{1}{4\pi^2}\sum_p
       [ D_{n}^{S} \vec{\phi}_{C}\cup_S D_{n}^{S} \vec{\phi}_{D}]_p ,
\end{align}
where the added potential $V_{\mathrm{sCR}}$ must be gauge- and center- invariant, and also satisfy the $\theta$-periodicity in the full system.
The two multiplier terms have opposite cup-product orderings.
We use $\diff'_S$ for the $C$ root-vector valued gauge field so that lattice summation by parts respects this ordering even at a plaquette carrying Weyl flux as (see Figure \ref{fig:twisted-differentials})
\begin{align}
    \diff(\vec{n}_{C} \cup_{S} \vec{\tilde{\phi}})
    =
    \diff_{S}^{\prime}\vec{n}_{C} \cup_{S} \vec{\tilde{\phi}}_{C} 
    -
    \vec{n}_{C} \cup_{S}\diff_{S}\vec{\tilde{\phi}}_{C}.
\end{align}
The explicit definition is given in \eqref{odd-twisted-differential-1} and \eqref{odd-twisted-differential-2}. 
On a flat plaquette, $\diff'_S=\diff_S$.

Let us comment on the potential term $V_{\mathrm{sCR}}$.
As explained in the continuum (see Section~\ref{sec:continuum-symmetry}), the free compact boson has extra symmetries, and we would like to explicitly break these symmetries to the $(\mathbb{Z}_N)_C \times (\mathbb{Z}_N)_D$ center symmetry by the generic deformations.
In general, one should include both electric and magnetic potentials, $V_{\mathrm{sCR}}[\vec{\phi}_{I}, \vec{\tilde{\phi}}_I]$, as well as a deformation that makes twist vortices dynamical.
We will return to the latter point later.
In practice, however, we use only the electric potential $V_{\mathrm{sCR}}[U_C,U_D]$ to realize the monopole-Higgs phase in this paper. 
Since the extra magnetic and $\mathrm{Rep}\,(S_N)$ symmetries act trivially in such vacua, the electric potential alone suffices.

Integrating over the dual fields imposes $\diff'_S\vec n_C=0$ and $\diff_S\vec n_D=0$.
On a closed lattice with flat $S$, the terms in $Q_{\mathrm{top}}^S$ containing $\diff_S\vec\phi_I$ then vanish by summation by parts.
The remaining contribution is
\begin{align}
    Q_{\mathrm{top}}^S
    =\sum_p[\vec n_C\cup_S\vec n_D]_p\in\mathbb Z .
\end{align}
Indeed, Weyl transport preserves the root lattice, and the inner product of two roots is integral.
Thus the partition function in the absence of defects retains the $2\pi$ periodicity of $\theta$, including in sectors with nontrivial flat Weyl holonomy.

The strong--weak duality of the ungauged compact bosons extends to the semi-Abelian theory sector by sector.
For each fixed flat Weyl field $S$, Poisson resummation replaces the root-lattice Villain variables by dual link variables valued in the weight lattice.
Since Weyl permutations preserve the root--weight pairing, the dual variables couple to the same Weyl field, and the couplings transform as in \eqref{new-Coupling}.
The relation therefore holds after summing over flat Weyl sectors, including those with nontrivial holonomy.
Appendix~\ref{appendix_duality-lattice} gives the explicit lattice derivation.

The distinction between a flat Weyl field and a twist vortex is particularly clear under the Villain gauge transformations
\begin{align}
    \vec\phi_I&\mapsto\vec\phi_I-2\pi\vec k_I,\qquad
    \vec n_I\mapsto\vec n_I+\diff_S\vec k_I,
    \label{eq:electric_gauge_trans_SN}\\
    \vec{\tilde \phi}_I&\mapsto
    \vec{\tilde \phi}_I-2\pi\vec{\tilde k}_I ,
    \label{eq:magnetic_gauge_trans_SN}
\end{align}
where $\vec k_I$ and $\vec{\tilde k}_I$ take values in the root and weight lattices, respectively.
The combination $D_{n}^{S}\vec{\phi}_{I}$ is invariant for any $S$. 
The Lagrange multiplier terms change by
\begin{align}
    \Delta S_{\mathrm{LM}}
    \equiv \im\sum_p
    \left[
        (\diff'_S\diff_S\vec k_C)\cup_S\vec{\tilde \phi}_C
        +\vec{\tilde \phi}_D\cup_S(\diff_S^2\vec k_D)
    \right]_p
    \pmod{2\pi\im}.
    \label{eq:gaugevariant-SN}
\end{align}
For flat $S$, both terms vanish.
A twist vortex at $p$ prescribes a nontrivial conjugacy class for $W_p$: transporting the eigenvalue pairs once around $p$ permutes their labels. 
The variation in \eqref{eq:gaugevariant-SN} is then localized at the vortex.
A gauge-invariant vortex insertion must account for this local variation. 
This condition guides the construction of the dressed magnetic endpoint below.

\subsubsection{Symmetry and Anomaly on the lattice}
\label{subsubsec:{Symmetry and anomaly}}

We now show how the lattice theory realizes the center symmetries and the anomaly of the continuum compact bosons.
We work on a closed oriented lattice and sum over flat Weyl gauge fields $S$, including those with nontrivial holonomy around noncontractible cycles.
Before Weyl gauging, the electric and magnetic shift symmetries are given in \eqref{eq:sym-freemulticompact}.
After gauging, generic shift lines give non-invertible symmetry lines upon summation over their Weyl orbits.
The Wilson lines of the flat $S_N$ gauge field furnish the $\mathrm{Rep}(S_N)$ symmetry.
We focus on the two invertible electric center symmetries $(\mathbb Z_N)_C\times(\mathbb Z_N)_D$ inherited from four-dimensional Yang--Mills theory.

\paragraph{Center symmetry.}

For each $I=C,D$, the center generator acts on the holonomy as $U_I\mapsto \rme^{2\pi\im/N}U_I$.
Its action on the lattice variables is
\begin{align}
    \vec\phi_I&\mapsto\vec\phi_I-2\pi\vec\mu_1,
    &
    \vec n_I&\mapsto\vec n_I+\diff_S\vec\mu_1 .
\end{align}
Although $\vec\mu_1$ is constant, its covariant difference on a link can be nonzero:
\begin{align}
    (\diff_S\vec\mu_1)_\mu(x)
    =S_\mu(x)\vec\mu_1-\vec\mu_1
    =\vec e_{S_\mu(x)(1)}-\vec e_1
    \in\Lambda_{\mathrm{root}} .
\end{align}
The shift of $\vec n_I$ is therefore an allowed relabeling of the Villain sum, and $\diff_S\vec\phi_I+2\pi\vec n_I$ is unchanged.
Flatness gives $\diff_S^2=\diff'_S\diff_S=0$ on site fields, so the winding constraints are preserved as well. 
This realizes each center symmetry exactly at finite lattice spacing.

\paragraph{Center backgrounds and the $\theta$ shift.}

Let $ A_I \in \mathbb{Z}$ be flat center backgrounds for the two center symmetries, with $I=C,D$, which are already taken by integer lifts.
We set $\vec A_I=A_I\vec\mu_1$ in the weight-vector representation. 
The background coupling replaces $\vec n_I$ throughout the action, including in the multiplier terms, by
\begin{align}
    \vec b_I=\vec n_I+\vec A_I .
\end{align}
The background fixes the class of $\vec b_I$ modulo the root lattice.
The Villain sum runs over all representatives of that class.

There are two gauge transformations to consider.
Under a local Weyl transformation $G(x)$, we keep the chosen lift $\vec A_I$ fixed and
transform
\begin{align}
    S_\mu(x)&\mapsto G(x)S_\mu(x)G^{-1}(x+\hat\mu),\notag\\
    \vec\phi_I(x)&\mapsto G(x)\vec\phi_I(x),\qquad
    \vec{\tilde \phi}_I(\tilde x)\mapsto
        G(x)\vec{\tilde \phi}_I(\tilde x),\notag\\
    \vec n_{I,\mu}(x)&\mapsto
        G(x)\vec n_{I,\mu}(x)+(G(x)-1)\vec A_{I,\mu}(x).
\end{align}
The last term is root-lattice valued because $G\vec\mu_1-\vec\mu_1\in\Lambda_{\mathrm{root}}$.
Consequently, $\vec b_{I,\mu}(x)\mapsto G(x)\vec b_{I,\mu}(x)$.

Under a center background gauge transformation, $S$ and the dual fields are fixed. 
Let $\lambda_I^{[0]}$ be an integer site cochain lifting the $\mathbb Z_N$ gauge parameter, and let $\lambda_{I}^{[1]}$ be an integer link cochain accounting for the choice of lift. 
Writing $\vec\lambda_I^{[0/1]}=\lambda_I^{[0/1]}\vec\mu_1$, the transformation is
\begin{align}
    A_I&\mapsto A_I+\diff\lambda_I^{[0]}+N\lambda_I^{[1]},\notag\\
    \vec\phi_I&\mapsto\vec\phi_I-2\pi\vec\lambda_I^{[0]},\notag\\
    \vec n_I&\mapsto\vec n_I
       +(\diff_S-\diff)\vec\lambda_I^{[0]}-N\lambda_I^{[1]}\vec\mu_1 .
    \label{eq:center-background-gauge-transformation}
\end{align}
Both shifts of $\vec n_I$ are root-lattice valued. 
In particular, $\vec b_I\mapsto\vec b_I+\diff_S\vec\lambda_I^{[0]}$, so the combination $\diff_S\vec\phi_I+2\pi\vec b_I$ is invariant.
For flat $S$, the multiplier terms are invariant as well, since
$\diff'_S\diff_S\vec\lambda_C^{[0]}=\diff_S^2\vec\lambda_D^{[0]}=0$.

We now derive the response to $\theta\mapsto\theta+2\pi$ while keeping the dual fields explicit.
On a closed lattice with flat $S$, summation by parts gives, at fixed fields,
\begin{align}
    S_{\mathrm{sCR},\theta+2\pi}-S_{\mathrm{sCR},\theta}
    ={}&\im\sum_p
    \left[
       (\diff'_S\vec b_C)\cup_S\vec\phi_D
       -\vec\phi_C\cup_S(\diff_S\vec b_D)
    \right]_p
    +2\pi\im\sum_p[\vec b_C\cup_S\vec b_D]_p .
\end{align}
The first two terms are canceled by the following simultaneous
change of variables in the action at $\theta+2\pi$:
\begin{align}
    \vec{\tilde \phi}_C&\mapsto\vec{\tilde \phi}_C-\vec\phi_D,
    &
    \vec{\tilde \phi}_D&\mapsto\vec{\tilde \phi}_D+\vec\phi_C .
    \label{eq:theta-shift-dual-fields}
\end{align}
This change of variables preserves the compact integration measure.
In the remaining term, every pairing involving $\vec n_C$ or $\vec n_D$ is integral.
Moreover, for any Weyl transport $P$ in the twisted cup product,
\begin{align}
    \vec\mu_1\cdot P\vec\mu_1
    =\delta_{1,P(1)}-\frac1N
    \equiv-\frac1N\pmod{\mathbb Z}.
\end{align}
Hence the Euclidean weight acquires the same background phase in every flat Weyl sector. 
Summing over these sectors yields
\begin{align}
    Z_{\mathrm{sCR},\theta+2\pi}[ A_C, A_D]
    =
    Z_{\mathrm{sCR},\theta}[ A_C, A_D]\,
    \exp\!\left(
        \frac{2\pi\im}{N}\sum_p[ A_C\cup  A_D]_p
    \right).
\end{align}

In the free theory, one can equivalently integrate out the dual fields first and impose $\diff'_S\vec b_C=\diff_S\vec b_D=0$.
The change-of-variables derivation also applies in the presence of magnetic vertices, which source these winding constraints.
For example, under \eqref{eq:theta-shift-dual-fields}, a vertex with
root charge $\vec r$ transforms as
\begin{align}
    \exp(\im\vec r\cdot\vec{\tilde \phi}_C)
    \mapsto
    \exp(\im\vec r\cdot\vec{\tilde \phi}_C)\,
    \exp(-\im\vec r\cdot\vec\phi_D).
\end{align}
For a Weyl-invariant vertex, this relation applies term by term in its Weyl-orbit sum. 
The electric factor is the lattice Witten effect.
When such vertices enter the action as dynamical interactions, the $\theta$ shift maps their couplings to those of the corresponding dyonic vertices. 
The background anomaly phase is unchanged under this map.

We next turn to defect endpoints. 
A center twist specifies the magnetic charge of an endpoint, while a twist vortex specifies its Weyl monodromy. 
Combining these data on the lattice allows us to construct the dressed 't~Hooft operator and determine its electric charge.

\subsection{Twist vortices and the dressed 't~Hooft line}
\label{sec:{Twist vortex and its application}}

We now give a precise lattice definition of the
twist-vortex-dressed 't~Hooft operator introduced in
Sec.~\ref{subsec:monopoleHiggs_meanfield}.
The main subtlety is to maintain the Villain gauge
invariance in the presence of a nontrivial Weyl flux,
as indicated by \eqref{eq:gaugevariant-SN}. 
We then use the lattice definition of the charge-$2$ 't~Hooft operator for the rigorous detection of the monopole-Higgs phase. 


\subsubsection{Construction of the twist vortex}
\label{sec:{Construction of the twist vortex}}

A twist vortex in two dimensions is a point defect around which parallel transport permutes the color components.
Let $p$ be the plaquette based at $x$ with dual site $\tilde x$. 
Denote the two parallel transports from $x+\hat 1+\hat 2$ to $x$ by
\begin{align}
    U_{12}(x) &= S_1(x)S_2(x+\hat 1),
    &
    U_{21}(x) &= S_2(x)S_1(x+\hat 2).
\end{align}
The oriented plaquette holonomy is $P_p=U_{12}(x)U_{21}^{T}(x)$. 
To insert a vortex with $g\ne\bm{1}$ for the plaquette $p_*$, we replace the flatness constraint $\delta_{P_{p},\bm{1}}$ in \eqref{eq:SN_flatness} at $p=p_*$ by
\begin{align}
    T_{[g]}(\tilde x)
    =\sum_{h\in[g]}\delta_{P_{p_*},h}.
\end{align}
We should note that the summation over the conjugacy class $h\in [g]$ is mandatory for the gauge invariance: Under a local Weyl transformation, $P_p\mapsto G(x)P_pG^{-1}(x)$, so its conjugacy class $[g]$ specifies the gauge-invariant Weyl flux of the vortex. 
This is the twist-vortex operator in the pure $S_N$ gauge theory. 

The coupling to the compact bosons requires us to specify more details for its well-definedness as we have briefly discussed in Sec.~\ref{subsec:monopoleHiggs_meanfield}, and we follow and extend the construction by Ref.~\cite{Jacobson:2024muj}, which treats the lattice twist vortex for the $O(2)$ gauge theory in the modified Villain formulation.
Let us perform the electric Villain gauge transformation~\eqref{eq:electric_gauge_trans_SN} in the presence of the twist vortex $T_{[g]}(\tilde{x})$, with gauge parameters $\vec k_C,\vec k_D\in\Lambda_{\mathrm{roots}}$ at each site.
The combinations $\diff_S\vec\phi_I+2\pi\vec n_I$ are invariant, so the variation comes entirely from the Lagrange multiplier terms.
Using $U_{12}-U_{21}=(P_p-\bm{1})U_{21}$, we obtain the contribution from $p$,
\begin{align}
    \Delta S_p
    &=
    \im\bigl[(P_p-\bm{1})\vec k_C(x)\bigr]
    \cdot U_{12}(x)
    \vec{\tilde\phi}_C(\tilde x+\hat 1+\hat 2)
    \notag\\
    &\quad+
    \im\vec{\tilde\phi}_D(\tilde x)\cdot
    (P_p-\bm{1})U_{21}(x)\vec k_D(x+\hat 1+\hat 2).
    \label{eq:twist-vortex-villain-variation}
\end{align}
The factor $P_p-\bm{1}$ localizes the variation at the vortex insertions.
The two dual fields appear at different sites because they enter the two Lagrange multiplier terms in opposite cup-product ordering.

As a result, the twist-vortex operator is not gauge invariant under the Villain gauge transformation if we just bring $T_{[g]}(x)$ for the pure $S_N$ gauge theory into the semi-Abelian Cardy-Rabinovici model, and we need to eliminate \eqref{eq:twist-vortex-villain-variation}. 
The simplest option would be to set $\tilde{\phi}_{C,D}=0$ at the twist-vortex insertion: 
Let $\delta_{\Lambda_{\mathrm{weights}}}$
denote the periodic delta function with the periods $2\pi\Lambda_{\mathrm{weights}}$, and we define the twist-vortex operator by
\begin{align}
    \mathcal V_{[g]}(\tilde x)
    =
    T_{[g]}(\tilde x)\,
    \delta_{\Lambda_{\mathrm{weights}}}\!\left(
        \vec{\tilde\phi}_C(\tilde x+\hat 1+\hat 2)
    \right)
    \delta_{\Lambda_{\mathrm{weights}}}\!\left(
        \vec{\tilde\phi}_D(\tilde x)
    \right).
    \label{eq:dressed-weyl-twist-vortex}
\end{align}
On the support of the delta functions, each term in \eqref{eq:twist-vortex-villain-variation} is $2\pi\im$ times the pairing of a root-lattice vector with a weight-lattice vector, which shows  $\exp(-\Delta S_p)=1$. 
It is also straightforward to confirm that the periodic delta functions respect the magnetic Villain shifts and the local Weyl symmetry, so 
this gives one of the definitions of the gauge-invariant vortex insertion. 

We emphasize that the dressing in
\eqref{eq:dressed-weyl-twist-vortex} is not unique.
Indeed, there are two natural choices of dressing related
by electromagnetic duality, analogous to the type-e and
type-m twist vortices in Ref.~\cite{Jacobson:2024muj}.
While \eqref{eq:dressed-weyl-twist-vortex} corresponds to
the magnetic dressing, we can also construct the
electrically dressed twist vortex as
\begin{align}
    \mathcal V^{\mathrm{ele}}_{[g]}(\tilde x)
    &=
    T_{[g]}(\tilde x)\,
    \delta_{\Lambda_{\mathrm{roots}}}\!
    \left(\vec\phi_C(x)\right)
    \delta_{\Lambda_{\mathrm{roots}}}\!
    \left(\vec\phi_D(x+\hat 1+\hat 2)\right)
    \notag\\
    &\quad\times
    \exp\left\{
    -\frac{\im}{2\pi}
    \left[
    (\diff'_S\diff_S\vec\phi_C)
    \cup_S\vec{\tilde\phi}_C
    +\vec{\tilde\phi}_D
    \cup_S(\diff_S^2\vec\phi_D)
    \right]_{p_*}
    \right\}.
    \label{eq:electrically-dressed-weyl-twist-vortex}
\end{align}
The additional phase factor cancels the variation
\eqref{eq:twist-vortex-villain-variation} under the
electric Villain gauge transformation, while the periodic
delta functions ensure the invariance under the magnetic
Villain gauge transformation. 
While this definition violates the electric $\mathbb{Z}_N$ center symmetries, we may respect it by replacing $\delta_{\Lambda_{\mathrm{roots}}}$ by $\delta_{\Lambda_{\mathrm{weights}}}$ in \eqref{eq:electrically-dressed-weyl-twist-vortex}. 
In the following discussion, we adopt the magnetic dressing
\eqref{eq:dressed-weyl-twist-vortex} instead of the electric one.

Let us also briefly discuss how to make the twist vortices
dynamical.
For this purpose, we introduce a fugacity $f_{[g]}$ for
each nontrivial conjugacy class of $S_N$ and replace the
flatness constraint in \eqref{eq:SN_flatness} by
\begin{align}
    \prod_p \delta_{P_p,\bm{1}}
    \quad\longrightarrow\quad
    \prod_p\left[
        \delta_{P_p,\bm{1}}
        +\sum_{[g]\ne[\bm{1}]}
        f_{[g]}\mathcal V_{[g]}(\tilde x_p)
    \right],
    \label{eq:dynamical-twist-vortex}
\end{align}
where $\tilde x_p$ denotes the dual site associated with $p$.
The expansion in the fugacities describes a gas of twist
vortices coupled to the compact bosons.
Since the dressing in \eqref{eq:dressed-weyl-twist-vortex}
preserves both electric center symmetries, this deformation
can be introduced without explicitly breaking
$(\mathbb Z_N)_C\times(\mathbb Z_N)_D$.

The dynamical twist vortices explicitly break the
$\mathrm{Rep}(S_N)$ symmetry of the flatly gauged theory.
Indeed, an $S_N$ Wilson line in a representation $R$
encircling a twist vortex of type $[g]$ evaluates to
$\chi_R(g)$ instead of $\dim R$.
Thus, the Wilson line remains topological only if
$R(g)=\bm{1}$ for every dynamical twist vortex.
In particular, introducing a nonzero fugacity for the
conjugacy class of transpositions completely breaks the
$\mathrm{Rep}(S_N)$ symmetry, since transpositions
generate $S_N$.
This provides a natural way to remove the additional
symmetry arising from the flat Weyl gauging, which is
absent in the original four-dimensional gauge theory.

\subsubsection{Dressed 't~Hooft operator and the monopole-Higgs phase on the lattice}
\label{subsubsec:{Exotic gapped phases}}

We are now ready to construct the dressed 't~Hooft operator
using the twist vortex \eqref{eq:dressed-weyl-twist-vortex}.

Let $\gamma$ be an oriented path on the dual lattice from $p'$ to $p$,
and let $\delta^{(1)}(\gamma)$ be its Poincar\'e dual,
with $\diff \delta^{(1)}(\gamma)=\delta_p-\delta_{p'}$.
Hereafter, we identify each plaquette with its corresponding dual site.
For a magnetic probe of charge $q$ in the $I$ direction, we introduce
the center background
\begin{align}
    \vec A_I=q\,\vec\nu_1\,\delta^{(1)}(\gamma),
    \qquad
    \vec A_J=0\quad(J\ne I),
    \label{eq:magnetic-defect-background}
\end{align}
and replace $\vec n_K$ by $\vec b_K=\vec n_K+\vec A_K$
for $K=C,D$ as before.

For convenience, let us separate the Lagrange multiplier terms
from the lattice action as
\begin{align}
    S_{\mathrm{sCR},\theta}[\vec A]
    &=S_{\mathrm{kin.+top.+pot.},\theta}[\vec A]
    +\sum_r \mathcal{L}_{\mathrm{multiplier},r}[\vec A],
    \\
    \mathcal{L}_{\mathrm{multiplier},r}[\vec A]
    &=\im\left[
        \diff'_S\vec b_C\cup_S\vec{\tilde\phi}_C
        +\vec{\tilde\phi}_D\cup_S\diff_S\vec b_D
    \right]_r,
\end{align}
where $S_{\mathrm{kin.+top.+pot.},\theta}$ consists of the kinetic terms,
the $\theta$ term, and the electric potential.
We define the twist-vortex-dressed 't~Hooft operator by
\begin{align}
    \big\langle H_{I,[g]}^{(q)}(p,p';\gamma)\big\rangle
    &=
    \frac{1}{Z}\int\Diff\Phi\,
    \rme^{-S_{\mathrm{kin.+top.+pot.},\theta}[\vec A]}\,
    \mathcal V_{[g]}(p)\,
    \mathcal V_{[g^{-1}]}(p')
    \notag\\
    &\quad\times
    \prod_{r\ne p,p'}
    \left[
        \delta_{P_r,\bm{1}}\,
        \rme^{-\mathcal{L}_{\mathrm{multiplier},r}[\vec A]}
    \right],
    \label{eq:twist-dressed-magnetic-probe}
\end{align}
where $\Diff\Phi$ includes the integration over the compact fields
and the summation over the Villain variables and the Weyl-permutation link
variables.
Here, we have omitted the Lagrange multiplier terms at the two
endpoints, since the magnetic dressing
\eqref{eq:dressed-weyl-twist-vortex} fixes both dual fields
appearing in these terms to the origins of their respective
compactification tori.\footnote{
Equivalently, we may retain the Lagrange multiplier terms
at the endpoints and insert
\begin{align}
    E_I^{(q)}(p)
    =
    \frac1N\sum_{j=1}^N
    \exp\!\left(
        \im q\,\vec\nu_j\cdot\vec{\tilde\phi}_I(z_I(p))
    \right)
    \label{eq:magnetic-endpoint-factor}
\end{align}
at $p$ and $E_I^{(-q)}(p')$ at $p'$.
For a plaquette $p$ based at $x$, the opposite cup-product
orderings give $z_C(p)=\tilde x+\hat 1+\hat 2$ and
$z_D(p)=\tilde x$.
Since Weyl permutations act trivially on
$\Lambda_{\mathrm{weights}}/\Lambda_{\mathrm{roots}}$,
these vertex operators cancel the variation of the Lagrange
multiplier terms under the magnetic Villain gauge transformation.
The product of the local Boltzmann weight for the Lagrange
multiplier terms and the corresponding vertex operator is
therefore periodic in both dual fields and evaluates to unity
on the support of the delta functions in
\eqref{eq:dressed-weyl-twist-vortex}.
}

Away from the endpoints, $\diff\delta^{(1)}(\gamma)=0$,
so both $\diff'_S\vec b_C$ and $\diff_S\vec b_D$ are
root-lattice valued.
By integrating out the dual fields, we obtain
\begin{align}
    \big\langle H_{I,[g]}^{(q)}(p,p';\gamma)\big\rangle
    &=
    \frac{1}{Z}
    \sum_{S,\vec n_C,\vec n_D}
    \int\Diff\vec\phi_C\,\Diff\vec\phi_D\,
    \rme^{-S_{\mathrm{kin.+top.+pot.},\theta}[\vec A]}
    \notag\\
    &\quad\times
    T_{[g]}(p)\,T_{[g^{-1}]}(p')
    \prod_{r\ne p,p'}
    \delta_{P_r,\bm{1}}\,
    \delta_{(\diff'_S\vec b_C)_r,\vec 0}\,
    \delta_{(\diff_S\vec b_D)_r,\vec 0}.
    \label{eq:bulk-winding-dressed-probe}
\end{align}
We thus see explicitly that the twist vortex replaces the
flatness constraint by the prescribed Weyl-permutation flux and simultaneously
relaxes the winding constraints for both compact bosons at
each endpoint.

The gauge invariance is now manifest in
\eqref{eq:bulk-winding-dressed-probe}.
Both the electric Villain gauge transformation
\eqref{eq:electric_gauge_trans_SN} and the center background
gauge transformation
\eqref{eq:center-background-gauge-transformation}
leave $\diff_S\vec\phi_K+2\pi\vec b_K$ invariant and shift
$\vec b_K$ by a covariant difference.
The winding constraints are also preserved since
$\diff'_S\diff_S=\diff_S^2=0$ on every plaquette where
these constraints are imposed.
In particular, a center background gauge transformation
supported near just one endpoint produces no phase, showing
that each endpoint is neutral under both electric center
symmetries in our regularization.
Taking $\lambda_I^{[0]}=q\chi$ for an integer-valued site
cochain $\chi$ also shows that the correlation function is
invariant under local deformations of the symmetry line,
$\delta^{(1)}(\gamma)\mapsto
\delta^{(1)}(\gamma)+\diff\chi$.

Finally, let us explicitly construct the lattice configuration
corresponding to the mean-field argument of
Sec.~\ref{subsec:monopoleHiggs_meanfield}.
Let $\vec\phi_K^\star$ be constant traceless representatives
of the classical vacuum.
The condition that a Weyl permutation $g$ compensate the
center twist is expressed in terms of the eigenangles as
\begin{align}
    (P_g-\bm{1})\vec\phi_K^\star
    \equiv
    -2\pi q\,\delta_{IK}\vec\nu_1
    \pmod{2\pi\Lambda_{\mathrm{roots}}}.
    \label{eq:lattice-compensating-permutation}
\end{align}
We choose the Weyl and Villain link variables as
\begin{align}
    S_l&=P_g^{\,\delta^{(1)}(\gamma)_l},
    &
    \vec n_{K,l}
    &=-\frac{(S_l-\bm{1})\vec\phi_K^\star}{2\pi}
      -\vec A_{K,l}.
    \label{eq:dressed-probe-lattice-saddle}
\end{align}
Since $P_g\vec\nu_1-\vec\nu_1\in\Lambda_{\mathrm{roots}}$,
the condition \eqref{eq:lattice-compensating-permutation}
ensures that $\vec n_{K,l}\in\Lambda_{\mathrm{roots}}$.
The plaquette holonomy is given by
\begin{align}
    P_r
    =P_g^{[\diff\delta^{(1)}(\gamma)]_r}
    =P_g^{\delta_{r,p}-\delta_{r,p'}},
\end{align}
realizing the prescribed Weyl fluxes at the two endpoints.
Moreover, we have
\begin{align}
    \diff_S\vec\phi_K^\star+2\pi\vec b_K=0
\end{align}
on every link, which also implies the winding constraints in
\eqref{eq:bulk-winding-dressed-probe} by the flatness
of the Weyl gauge field away from the endpoints.
For $N=4$, taking $q=2$ and $g=\sigma_I$ thus gives an
explicit lattice realization of the configuration in
Fig.~\ref{fig:twist-vortex-wall}(b) with no domain-wall
contribution to the classical action.

\section{Extension to \texorpdfstring{$N=m^2$}{N=m squared}
with prime \texorpdfstring{$m$}{m}}
\label{sec:square}

As a generalization, we can consider the case with $N=m^2$ for any prime $m$. 
The $SU(m^2)$ Yang-Mills theory also admits a monopole-Higgs phase whose perimeter-law subgroup is generated by $W^m$ and $H^m$ in the Wilson--'t~Hooft classification. 
Since this pattern lies outside the duality orbit of the usual Higgs phase, it cannot be captured within the naive Abelian picture.

In this section, we show that the $2$d semi-Abelian Cardy-Rabinovici model can describe the corresponding phase also in this case.
We first construct the holonomy potential and then verify that the order parameters obey the prediction of the Wilson--'t~Hooft classification in the electrically weakly coupled setup.




\paragraph{The holonomy potential and its vacua.}

The $2$d semi-Abelian Cardy-Rabinovici model consists of two multicomponent compact bosons $(U_C, U_D) \in U(1)^{N-1} \times U(1)^{N-1}$ with $S_N$ redundancy.
As before, we construct a potential that realizes the desired phase in the electrically weakly coupled regime $R_C,~R_D \gg 1$.

Let $\Omega=\exp(2\pi\im/N)$ and $\omega=\Omega^m=\exp(2\pi\im/m)$.
We take
\begin{align}
    V_{N=m^2}[U_C,U_D]
    &=
    \sum_{I=C,D}
    \left[
        g_{I,1}|\operatorname{tr}U_I|^2
        -g_{I,2}|\operatorname{tr}U_I^m|^2
    \right]
    +\Delta V_{N=m^2},
    \\
    \Delta V_{N=m^2}
    &=
    \sum_{\ell=1}^{m-1}g_{3,\ell}
    \left|
        \operatorname{tr}\!\left[(U_C^\dagger)^\ell U_D\right]
    \right|^2 ,
    \label{eq:square-mixed-potential}
\end{align}
with positive couplings.
We analyze the regime in which these terms pin the holonomies near their classical minima. 
The first two terms select the spectrum of each holonomy, while $\Delta V_{N=m^2}$ selects how the eigenvalues of $U_C$ and $U_D$ are paired.

Let us minimize the potential (\ref{eq:square-mixed-potential}), and show that there are $m^2$ classical minima (\ref{eq:N=m2-classi-confi}), related by broken subgroup.
For each $I=C,D$, the first two terms are minimized simultaneously
when
\begin{align}
    \operatorname{tr}(U_I) &=0,
    \label{eq:N=m2-classi-conf1}\\
    |\operatorname{tr}(U_I^m)| &=N.
    \label{eq:N=m2-classi-conf2}
\end{align}
The second condition requires all eigenvalues of $U_I^m$ to have the same phase. 
The eigenvalues of $U_I$ therefore take the form $\alpha_I\omega^a$, with multiplicities $n_a$ for $a=0,\ldots,m-1$. 
The first condition gives $\sum_{a=0}^{m-1}n_a\omega^a=0$.
Here the primality of $m$ is essential: the minimal polynomial of $\omega$ is $1+x+\cdots+x^{m-1}$, so all $n_a$ are equal.
Since $\sum_a n_a=m^2$, each eigenvalue occurs $m$ times.
The determinant condition, $\det(U_I)=1$, then gives $\alpha_I^N=1$. 
Multiplying $\alpha_I$ by $\omega$ permutes the spectrum, so its inequivalent values are $\alpha_I=\Omega^{k_I}$ with $k_I=0,\ldots,m-1$.

To see which simultaneous eigenvalue pairs minimize the mixed potential, group the eigenvectors into $m$ blocks labeled by the eigenvalue $\Omega^{k_C}\omega^a$ of $U_C$.
Let block $a$ be the $\Omega^{k_C}\omega^a$-eigenspace of $U_C$, which is $m$-dimensional.
Within block $a$, write the eigenvalues of $U_D$ as $\Omega^{k_D}u_{a,j}$, where $u_{a,j}\in\{1,\omega,\ldots,\omega^{m-1}\}$, and define $s_a=\sum_{j=1}^{m}u_{a,j}$. 
The mixed traces are then
\begin{align}
    \operatorname{tr}\!\left[(U_C^\dagger)^\ell U_D\right]
    =
    \Omega^{k_D-\ell k_C}
    \sum_{a=0}^{m-1}\omega^{-\ell a}s_a .
    \label{eq:N=m2-new-cond-holo}
\end{align}
Their vanishing sets the nonzero Fourier modes of $s_a$ to zero.
The zero mode also vanishes because $\operatorname{tr}U_D=0$.
Hence $s_a=0$ in every block.
By the same prime-$m$ argument, the $m$ eigenvalues in each block contain every $m$-th root of unity exactly once.

Thus each pair $(\omega^a,\omega^b)$ occurs once, up to the overall phases of the two holonomies.
Using Weyl permutations within each block, we may choose the representative
\begin{align}
    U_C&=\Omega^{k_C}(C_m\otimes\bm{1}_m),
    &
    U_D&=\Omega^{k_D}(\bm{1}_m\otimes C_m),
    &
    C_m&=\operatorname{diag}(1,\omega,\ldots,\omega^{m-1}).
    \label{eq:N=m2-classi-confi}
\end{align}
This configuration attains the minimum of every term in the potential. 
Label its simultaneous eigenvectors by $(a,b)\in\mathbb Z_m^2$. Multiplying $U_C$ by $\omega$ cyclically shifts the ``row'' label $a$ while preserving $U_D$. 
Multiplying $U_D$ by $\omega$ similarly shifts the ``column'' label $b$ while preserving $U_C$. 
Both shifts are Weyl permutations. 
By contrast, multiplying either holonomy by $\Omega^q$ with $m\nmid q$ changes its spectrum.
The $m^2$ center-related vacua therefore realize
\begin{align}
    (\mathbb Z_N)_C\times(\mathbb Z_N)_D
    \longrightarrow
    (\mathbb Z_m)_C\times(\mathbb Z_m)_D .
\end{align}

\paragraph{Electric and magnetic probes.}

In a fixed vacuum~\eqref{eq:N=m2-classi-confi}, the electric order
parameters are
\begin{align}
    \frac{1}{N}\operatorname{tr}(U_I^q)
    =
    \begin{cases}
        \Omega^{qk_I}, & m\mid q,\\
        0,             & m\nmid q .
    \end{cases}
\end{align}
Thus $W^m$ generates the electric perimeter-law subgroup at mean
field.

For the magnetic probe, a charge-$q$ defect in the $C$ direction imposes the center twist $U_C\mapsto\Omega^q U_C$ across the cut.
For $q=m$, let $\mathcal P_C$ be the Weyl permutation that implements the cyclic ``row'' shift, with orientation chosen so that
\begin{align}
   \mathcal P_C U_C \mathcal P_C^{-1}=\omega U_C,
    \qquad
    \mathcal P_C U_D \mathcal P_C^{-1}=U_D .
\end{align}
In the matrix representation, this can be written as $\mathcal P_C = S_m \otimes \bm{1}_m$, where $S_m$ is the $m\times m$ cyclic permutation matrix.
The ``column'' shift $\mathcal P_D$ satisfies the analogous relations with $C$ and $D$ exchanged.
Both permutations have cycle type $(m^m)$: they are products of $m$ disjoint cycles of length $m$. 
For $m=2$, they reduce to the double transpositions used in the $N=4$ construction.

Inserting the twist vortices $\mathcal V_{[{\mathcal P}_I]}(p)$ and $\mathcal V_{[{\mathcal P}_I^{-1}]}(p')$ at the endpoints of a charge-$m$ defect allows the Weyl transition across the cut to compensate the center twist. 
The holonomies can then remain in the same physical vacuum on both sides, and the dressed defect has no domain-wall tension at mean field. 
More generally, the charge-$jm$ twist is compensated by $({\mathcal P}_I)^j$. 
For $m\nmid q$, the center transformation cannot be compensated by the Weyl transformation, so the domain wall is inevitable.
Hence, we obtain 
\begin{align}
    \left|\left\langle
        H_{I,\mathrm{dressed}}^q(p,p';\gamma)
    \right\rangle_{\mathrm{MF}}\right|
    \longrightarrow 
    \begin{cases}
        O(1)~~~~&(m\mid q) \\
        0&(m\nmid q)
    \end{cases}
    \qquad (R\longrightarrow\infty).
\end{align}


Together, the electric order parameter and the dressed magnetic probe give the mean-field perimeter-law subgroup\footnote{
In general, the electric charge carried by the endpoint of the string order parameter $H$ depends on the UV regularization scheme. 
Nevertheless, the pattern $L_{\mathrm{MH}}$ is independent of this choice. 
Indeed, changing the UV regularization can shift the electric charge at the endpoint of $H$: schematically, $H \to HW$.
Since $W^m$ already obeys the perimeter law, the perimeter-law subgroup $L_{\mathrm{MH}}$ remains unchanged.
}
\begin{align}
    L_{\mathrm{MH}}
    =\langle W^m,H^m\rangle
    =\{(ma,mb)\bmod m^2 \mid a,b\in\mathbb Z_m\}
    \simeq \mathbb Z_m\times\mathbb Z_m .
\end{align}
This is the Wilson--'t~Hooft subgroup of the Monopole-Higgs phase with trivial SPT level. 
Hence, also in $N=m^2$ case, the $2$d semi-Abelian Cardy-Rabinovici model can describe the monopole-Higgs phase.

\section{Discussion and outlook}
\label{sec:outlook}

In this work, we have extended the 2d Cardy--Rabinovici model to a semi-Abelian one by gauging the $S_N$ (or Weyl) permutation of the multicomponent compact bosons, which retains the minimal ingredient of the non-Abelian gauge group.
For $N=4$, a center- and Weyl-invariant holonomy potential realizes the 2d counterpart of the monopole-Higgs phase, where the charge-two Wilson and 't~Hooft operators obey the perimeter law while the unit-charge ones are suppressed by a domain-wall tension.
To obtain this behavior for the disorder operator, it is essential to dress its endpoints with twist vortices, which become genuine local operators as a consequence of the $S_N$ gauging.
Their gauge-invariant definition is subtle to be compatible with the compact bosons' periodicity, and we have given the careful definition on the modified Villain lattice by extending Ref.~\cite{Jacobson:2024muj}.
The resulting endpoint is electrically neutral, which fixes the SPT level to $k=0$, and the same mechanism works for $N=m^2$ with prime $m$.
These results are obtained at the classical level, and establishing them beyond the mean-field analysis would be an interesting task.

Our construction of the monopole-Higgs phase relies on the electrically weakly coupled regime, where both holonomies $U_{C,D}$ take classical expectation values, and it is natural to ask which gapped phases can be realized in this way.
Consider the phase with $\mathbb{Z}_N^{[1]}\to\mathbb{Z}_d^{[1]}$ and $k=0$ (i.e. without SPT stacking), whose perimeter-law subgroup is generated by $\langle W^d, H^{N/d}\rangle$. 
In a classical vacuum, the unbroken $(\mathbb{Z}_d)_C\times(\mathbb{Z}_d)_D$ must act on the $N$ joint eigenvalue pairs of $(U_C,U_D)$ by Weyl permutations. 
Since this action is free, the pairs split into orbits of size $d^2$, and hence $d^2$ must divide $N$.
For example, $\mathbb{Z}_8^{[1]}\to\mathbb{Z}_2^{[1]}$ is allowed in this frame, whereas $\mathbb{Z}_8^{[1]}\to\mathbb{Z}_4^{[1]}$ is not.
The latter is, however, the electric--magnetic dual of the former one, and the weakly-coupled description in the magnetic frame is possible for $\mathbb{Z}_N^{[1]}\xrightarrow{\mathrm{SSB}}\mathbb{Z}_d^{[1]}$ if $(N/d)^2$ divides $N$.
For $N=p^n$ with prime $p$, at least one of the two conditions always holds, so every such phase is expected to appear in one of the two frames.
Electric--magnetic duality is thus an essential ingredient for exploring the phase structure, and the modified Villain formulation, in which the duality holds exactly at finite lattice spacing even after the $S_N$ gauging, is well suited for this purpose.

A more uniform description is expected in the mixed frame since $d\cdot (N/d)=N$.
When $L_C\gg L_D$ so that $R_C^2\ll 1\ll R_D^2$, the weakly coupled variables are the dual boson $\vec{\tilde\phi}_C$ and the holonomy $\vec\phi_D$. 
This is the 2d analog of $\mathcal{N}=1^*$ $SU(N)$ Yang--Mills theory on $\mathbb{R}^3\times S^1$, where the dual photons and the Polyakov-loop scalars combine into the complex scalars for the elliptic superpotential~\cite{Dorey:1999sj}.
Its massive vacua correspond to configurations in which the $N$ points form an order-$N$ subgroup of $\mathbb{Z}_N\times\mathbb{Z}_N$, and these exhaust all the possible Lagrangian subgroups of the Wilson--'t~Hooft classification~\cite{Donagi:1995cf, Aharony:2013hda}.
We therefore expect that all gapped phases, including those with nontrivial SPT levels, can be realized in the semi-Abelian Cardy--Rabinovici model with a suitable potential in the mixed frame.

Let us note that a related correspondence was derived in Ref.~\cite{Anber:2011gn} for gauge theories on a small spatial circle at finite temperature.
To describe the deconfinement phase transition, they obtained a two-dimensional electric--magnetic Coulomb gas and related it to an affine XY model, where, in one duality frame, the XY vortices represent thermal $W$ bosons while magnetic bions induce a potential for the compact scalars.
The affine XY model thus provides an interesting example of our semi-Abelian framework, and it would be worthwhile to explore further applications of this framework to four-dimensional gauge theories.

\acknowledgments
To complete this work, the discussion during the long-term workshop at Yukawa Institute for Theoretical Physics, ``New Frontiers in QCD (NFQCD2026)'' (YITP-T-26-01), were quite valuable. 
This work was partially supported by Japan Society for the Promotion of Science (JSPS)
Research Fellowship for Young Scientists Grant No. 23KJ1161 (Y.H.), by JSPS KAKENHI Grant No. 26K07106 (Y.T.), and by Center for Gravitational Physics and Quantum Information (CGPQI) at Yukawa Institute for Theoretical Physics.

For preparation of TikZ figures, corrections of documents, and spell checks, we are helped from large language models (LLMs) (Claude, Anthropic and ChatGPT, OpenAI). 

\appendix

\section{Scaling analysis of the holonomy potential}
\label{app:scaling}

In section~\ref{sec:four}, we identified the Monopole-Higgs phase from the minima of the $N=4$ holonomy potential.
Here we ask under what conditions weak electric perturbations can pin the holonomies at these minima.
We first compute their scaling dimensions at the Gaussian fixed point.
We then examine how these dimensions change when the leading perturbations pin some of the Cartan modes.

\paragraph{Scaling dimensions at the Gaussian fixed point.}

Let $\vec\alpha_{ij}=\vec\nu_i-\vec\nu_j=\vec e_i-\vec e_j$, so that $|\vec\alpha_{ij}|^2=2$. 
The identity
\begin{align}
    |\operatorname{tr}U_I^n|^2
    = N+\sum_{i\ne j}
    \cos\!\left(n\vec\alpha_{ij}\cdot\vec\phi_I\right),
    \qquad I=C,D,
\end{align}
gives the cosine expansion of the holonomy potential. 
Up to an additive constant, the $N=4$ potential reads
\begin{align}
    V_{N=4}
    &=
    \sum_{I=C,D}\sum_{i\ne j}
    \left[
        g_{I,1}\cos(\vec\alpha_{ij}\cdot\vec\phi_I)
        -g_{I,2}\cos(2\vec\alpha_{ij}\cdot\vec\phi_I)
    \right]
    \notag\\
    &\quad
    +g_3\sum_{i\ne j}
    \cos\!\left[\vec\alpha_{ij}\cdot
    (\vec\phi_C-\vec\phi_D)\right],
\end{align}
where all couplings are positive.
For a dimensionless coupling $y_a$ multiplying an operator of scaling dimension $\Delta_a$,
the linearized RG equation is
\begin{align}
    \frac{\diff y_a}{\diff\ell}
    =(2-\Delta_a)y_a+O(y^2),
    \qquad
    \ell=\log(\Lambda_{\mathrm{UV}}/E).
\end{align}
With the kinetic normalization of the main text, a purely electric vertex with charges $(\vec q_C,\vec q_D)$ has dimension
\begin{align}
    \Delta(\vec q_C,\vec q_D)
    =\frac{|\vec q_C|^2}{2R_C^2}
     +\frac{|\vec q_D|^2}{2R_D^2}.
\end{align}
In particular, the theta term does not enter these electric scaling
dimensions. 
The three perturbations have
\begin{align}
    \Delta_{I,1}=\frac{1}{R_I^2},
    \qquad
    \Delta_{I,2}=\frac{4}{R_I^2},
    \qquad
    \Delta_3=\frac{1}{R_C^2}+\frac{1}{R_D^2}.
    \label{eq:scaling-uv-dimensions}
\end{align}
All of them are relevant at the Gaussian fixed point if
$R_C^2>2$ and $R_D^2>2$.

A more interesting regime is
\begin{align}
    \frac12<R_C^2<1,
    \qquad
    \frac12<R_D^2<1 .
    \label{eq:scaling-intermediate-window}
\end{align}
Here only the first harmonics $g_{C,1}$ and $g_{D,1}$ are relevant among the perturbations displayed above.
As the first harmonics grow, they favor configurations with $\operatorname{tr}U_C=\operatorname{tr}U_D=0$.
For $SU(4)$, this condition still leaves one angle free to fluctuate in each holonomy.
We therefore evaluate the remaining perturbations in terms of these two angles to see whether they can pin them at low energies.

\paragraph{Effective theory on the trace-zero locus.}

We estimate the flow in stages.
We assume that the positive first harmonics reach strong coupling and pin the modes transverse to $\operatorname{tr}(U_C)=\operatorname{tr}(U_D)=0$.
We then restrict the kinetic term and the remaining potential to this locus, using the stiffnesses inherited from the Gaussian action. 
This gives a leading estimate of the scaling dimensions below the first pinning scale.

For $SU(4)$, four unit eigenvalues with vanishing sum form two antipodal pairs.
Up to a permutation and an overall discrete phase, we can therefore write either holonomy as
\begin{align}
    U(\varphi)
    =\operatorname{diag}
    \bigl(e^{\im\varphi},e^{-\im\varphi},
         -e^{\im\varphi},-e^{-\im\varphi}\bigr).
\end{align}
We suppress the overall phases below since they drop out of the potential. 
The eigenangle tangent vector is $(1,-1,1,-1)$, so the stiffness of $\varphi_I$ is $4R_I^2$.
On this locus,
\begin{align}
    |\operatorname{tr}(U(\varphi_I)^2)|^2
    =16\cos^2(2\varphi_I)
    =8\bigl[1+\cos(4\varphi_I)\bigr].
\end{align}
The mixed trace depends on the relative ordering of the $C$ and $D$ eigenvalues, since the Weyl group permutes the two holonomies simultaneously.
We examine two relative orderings.

\paragraph{A branch with a pinned relative angle.}

Take $U_C=U(\varphi_C)$ and $U_D=U(\varphi_D)$ in the same ordering.
The mixed trace is
\begin{align}
    \operatorname{tr}(U_C^\dagger U_D)
    =4\cos(\varphi_C-\varphi_D).
\end{align}
Up to constants, the restricted action becomes
\begin{align}
    S_{\mathrm{eff}}^{(1)}
    &=
    \sum_{I=C,D}\frac{4R_I^2}{4\pi}
    \int|\diff\varphi_I|^2
    +\frac{4\im\theta}{4\pi^2}
    \int\diff\varphi_C\wedge\diff\varphi_D
    \notag\\
    &\quad
    +\int\diff^2x\,
    \left[
        -8\sum_{I=C,D}g_{I,2}\cos(4\varphi_I)
        +8g_3\cos\!\bigl(2(\varphi_C-\varphi_D)\bigr)
    \right].
\end{align}
The corresponding electric scaling dimensions are
\begin{align}
    \Delta_{I,2}^{(1)}=\frac{2}{R_I^2},
    \qquad
    \Delta_3^{(1)}
    =\frac{1}{2R_C^2}+\frac{1}{2R_D^2}.
\end{align}
Throughout~\eqref{eq:scaling-intermediate-window}, the mixed harmonic is now relevant, while the individual charge-$4$ harmonics are still irrelevant.
The positive mixed coupling favors
\begin{align}
    \varphi_C-\varphi_D=\frac{\pi}{2}\pmod{\pi},
\end{align}
which sets $\operatorname{tr}(U_C^\dagger U_D)=0$.

Once the relative angle is pinned, the two holonomies fluctuate through a common angle $\varphi=\varphi_C$. 
Their stiffnesses add, and the pullback of the theta term vanishes. The remaining action is
\begin{align}
    S_{\mathrm{eff,common}}^{(1)}
    =
    \frac{4(R_C^2+R_D^2)}{4\pi}\int|\diff\varphi|^2
    -8(g_{C,2}+g_{D,2})\int\diff^2x\,\cos(4\varphi).
\end{align}
The last harmonic has dimension
\begin{align}
    \Delta_{\mathrm{common}}
    =\frac{2}{R_C^2+R_D^2}.
\end{align}
It is relevant for $R_C^2+R_D^2>1$, as holds throughout \eqref{eq:scaling-intermediate-window}. 
Its minima satisfy $\varphi\in(\pi/2)\mathbb Z$. 
At these points, both holonomies obey $|\operatorname{tr}U_I^2|=4$, while their relative angle ensures $\operatorname{tr}(U_C^\dagger U_D)=0$.
Thus the successive pinning of the relative and common angles reaches the Monopole-Higgs vacua of section~\ref{sec:four}.

\paragraph{A branch with orthogonal eigenangle directions.}

Keep $U_C=U(\varphi_C)$ and exchange the third and fourth entries
of $U(\varphi_D)$,
\begin{align}
    U_D=\operatorname{diag}
    \bigl(e^{\im\varphi_D},e^{-\im\varphi_D},
         -e^{-\im\varphi_D},-e^{\im\varphi_D}\bigr).
\end{align}
The two eigenangle tangent vectors are now orthogonal, so the pullback of the theta term vanishes already on this branch.
The individual stiffnesses and fourth harmonics are the same as
above, but the mixed potential becomes
\begin{align}
    g_3|\operatorname{tr}(U_C^\dagger U_D)|^2
    =16g_3\cos^2\varphi_C\cos^2\varphi_D .
    \label{eq:scaling-orthogonal-mixed}
\end{align}
Its classical minimum is attained whenever either cosine vanishes.
For example, fixing $\varphi_D=\pi/2\bmod\pi$ leaves $\varphi_C$ free to fluctuate with stiffness $4R_C^2$.
In this classical restriction, the remaining $\cos(4\varphi_C)$ has dimension $2/R_C^2$ and is irrelevant for $1/2<R_C^2<1$.

Within this one-field approximation, $\cos(4\varphi_C)$ is irrelevant for $1/2<R_C^2<1$, suggesting a gapless compact boson.
Whether this mode survives in the full theory depends on the
fluctuations of $\varphi_D$. 
In particular, the mixed potential contains the term
\begin{align}
    4g_3\bigl[1+\cos(2\varphi_D)\bigr]\cos(2\varphi_C).
\end{align}
Its coefficient vanishes when we set $\varphi_D=\pi/2$.
Before this restriction, however, $\cos(2\varphi_C)$ and $\cos(2\varphi_D)\cos(2\varphi_C)$ have different scaling dimensions, so their coefficients can renormalize differently.
Integrating out fluctuations of $\varphi_D$ can therefore leave a residual $\cos(2\varphi_C)$ perturbation.
Its scaling dimension is $1/(2R_C^2)$ at the stiffness used above, making it relevant throughout the window of interest. 
Establishing a stable Coulomb phase thus requires determining whether this perturbation survives in the low-energy action.

On the first branch, the mixed potential pins the relative angle $\varphi_C-\varphi_D$. 
The two holonomies then fluctuate together, so their stiffnesses add. 
As a result, $\cos(4\varphi)$ becomes relevant and can pin the remaining angle.
This provides a route to the Monopole-Higgs phase in the window~\eqref{eq:scaling-intermediate-window}.

To locate the quantum phase boundary, one must follow how the couplings of the different harmonics and the stiffnesses evolve together under the RG flow. 
One must also account for fluctuations near the points where the classical branches meet.

\section{Lattice conventions and \texorpdfstring{$S_N$}{SN} gauging}
\label{appendix_lattice-notation}

In section~\ref{sec:lattice}, we formulate the semi-Abelian compact boson theory on a two-dimensional Euclidean lattice. 
This appendix gives the lattice conventions used in that construction. 
We first define the usual differential and cup product for the un-gauged theory.
We then introduce Weyl parallel transport to extend these operations to fields that transform under local $S_N$ permutations.

\subsection{Lattice cochains, differential, and cup product}

Let $\Lambda$ be an oriented square lattice with unit lattice spacing and periodic boundary conditions. 
An oriented cell is specified by its base site $x$ and its lattice directions. 
We write $(x,\mu)$ for the link from $x$ to $x+\hat\mu$ and $(x,12)$ for the positively oriented plaquette based at $x$.
A $k$-cochain assigns a value to each oriented $k$-cell. 
Thus a site field $\vec f(x)$, a link field $\vec X_\mu(x)$, and a plaquette field $\vec P_{12}(x)$ are $0$-, $1$-, and $2$-cochains, respectively.

The dual site at the center of $(x,12)$ is
\begin{align}
    \tilde x=x+\tfrac12(\hat 1+\hat 2).
\end{align}
We denote dual-lattice fields by a tilde.
In formulas involving both lattices, we index a dual site field by the corresponding base site, so that $\vec f(x)=\vec{\tilde\phi}(\tilde x)$.

The lattice differential $\diff$ acts componentwise.
On site and link fields it is given by
\begin{align}
    (\diff\vec f)_\mu(x)
    &=\vec f(x+\hat\mu)-\vec f(x),\\
    (\diff\vec X)_{12}(x)
    &=\vec X_1(x)+\vec X_2(x+\hat 1)
      -\vec X_1(x+\hat 2)-\vec X_2(x).
\end{align}
The second expression is the oriented sum around the boundary of the plaquette. 
In particular, $\diff^2\vec f=0$.

For vector-valued cochains, the cup product includes the ordinary inner product of their $N$ components. 
If $\vec X$ is a $k$-cochain with $k=0,1,2$, the products with a site field $\vec f$ are
\begin{align}
    (\vec f\cup\vec X)_{\mu_1\cdots\mu_k}(x)
    &=
    \vec f(x)\cdot\vec X_{\mu_1\cdots\mu_k}(x),\\
    (\vec X\cup\vec f)_{\mu_1\cdots\mu_k}(x)
    &=
    \vec X_{\mu_1\cdots\mu_k}(x)\cdot
    \vec f(x+\hat\mu_1+\cdots+\hat\mu_k).
\end{align}
For two link fields, the cup product on a plaquette is
\begin{align}
    (\vec X\cup\vec Y)_{12}(x)
    =
    \vec X_1(x)\cdot\vec Y_2(x+\hat 1)
    -
    \vec X_2(x)\cdot\vec Y_1(x+\hat 2).
\end{align}

These conventions explain the positions of the dual fields in the two Lagrange multiplier terms of the modified Villain action:
\begin{align}
    (\diff\vec n_C\cup\vec{\tilde\phi}_C)_{12}(x)
    &=
    (\diff\vec n_C)_{12}(x)\cdot
    \vec{\tilde\phi}_C(\tilde x+\hat 1+\hat 2),\\
    (\vec{\tilde\phi}_D\cup\diff\vec n_D)_{12}(x)
    &=
    \vec{\tilde\phi}_D(\tilde x)\cdot
    (\diff\vec n_D)_{12}(x).
\end{align}
Thus the order of the cup product determines which dual site enters
each coupling.

Under a local Weyl transformation, a vector cochain based at $x$ transforms by $G(x)\in S_N$.
Fields based at different sites can therefore undergo different permutations.
To take their difference or contract their color indices, we first transport them to the same site. 
This gives the twisted differential $\diff_S$ and the twisted cup product $\cup_S$ defined in the next subsection.

\subsection{Weyl-covariant cochains on the square lattice}
\label{subsec:{SN gauging on the lattice}}

We give the lattice conventions used in the semi-Abelian action.
A vector-valued cochain carries its color index at the base site of its cell.
Let $S_\mu(x)$ transport vectors from $x+\hat\mu$ to $x$, with $S_\mu^{-1}(x)=S_\mu^{\mathrm T}(x)$.
For the oriented plaquette $p=(x;1,2)$, write $x_1=x+\hat 1$, $x_2=x+\hat 2$, and $x_{12}=x+\hat 1+\hat 2$. 
Define
\begin{align}
    A_p&=S_1(x)S_2(x_1),&
    B_p&=S_2(x)S_1(x_2),&
    W_p&=A_pB_p^{-1}.
\end{align}
The matrices $A_p$ and $B_p$ transport a vector from $x_{12}$ to $x$ along the two sides of the plaquette. 
Their difference detects Weyl curvature.
In particular, $A_p=B_p$ precisely when $W_p=1$.
Under a local Weyl transformation, $W_p\mapsto G(x)W_pG^{-1}(x)$, so its conjugacy class is gauge invariant.

\paragraph{Covariant difference and cup product.}

For a site field $\vec f$ and a link field $\vec n$, define
\begin{align}
    (\diff_S\vec f)_\mu(x)
    &=S_\mu(x)\vec f(x+\hat\mu)-\vec f(x),\\
    (\diff_S\vec n)_{12}(x)
    &=\vec n_1(x)+S_1(x)\vec n_2(x_1)
      -\vec n_2(x)-S_2(x)\vec n_1(x_2).
\end{align}
Each expression transforms by $G(x)$ at its base site. 
Applying the two differences successively gives
\begin{align}
    (\diff_S^2\vec f)_{12}(x)
    &=(A_p-B_p)\vec f(x_{12})
      =(W_p-1)B_p\vec f(x_{12}).
\end{align}
Thus the covariant difference squares to zero on flat configurations. 
For twist-vortex insertions, this equation locates the failure of nilpotency at the plaquettes carrying Weyl flux.

The twisted cup product uses the ordinary cubical cup product with parallel transport inserted before contraction of color indices. 
For two link cochains, its plaquette component is
\begin{align}
    (\vec X\cup_S\vec Y)_{12}(x)
    ={}&
    \vec X_1(x)\cdot S_1(x)\vec Y_2(x_1)
    -\vec X_2(x)\cdot S_2(x)\vec Y_1(x_2).
\end{align}
For a site field $\vec f$ and a plaquette field $\vec P$, we use
\begin{align}
    (\vec f\cup_S\vec P)_{12}(x)
    &=\vec f(x)\cdot\vec P_{12}(x),\\
    (\vec P\cup_S\vec f)_{12}(x)
    &=\vec P_{12}(x)\cdot A_p\vec f(x_{12}).
\end{align}
The second equation fixes the path convention used below. 
The corresponding link product is $(\vec n\cup_S\vec f)_\mu(x) =\vec n_\mu(x)\cdot S_\mu(x)\vec f(x+\hat\mu)$.
All these contracted products are invariant under local Weyl
transformations.

\paragraph{Summation by parts and the primed difference.}

For flat $S$, the twisted product satisfies the usual graded
Leibniz rule,
\begin{align}
    \diff(\vec X^{(r)}\cup_S\vec Y)
    =
    \diff_S\vec X^{(r)}\cup_S\vec Y
    +(-1)^r\vec X^{(r)}\cup_S\diff_S\vec Y .
    \label{eq:twisted par-int}
\end{align}
For nonflat $S$, the ordering of the factors matters. 
The site--link product still obeys
\begin{align}
    \diff(\vec f\cup_S\vec n)
    =\diff_S\vec f\cup_S\vec n+\vec f\cup_S\diff_S\vec n .
\end{align}
For the link--site ordering, define $\diff'_S$ by
\begin{align}
    \diff(\vec n\cup_S\vec f)
    =(\diff'_S\vec n)\cup_S\vec f
      -\vec n\cup_S\diff_S\vec f .
    \label{odd-twisted-differential-1}
\end{align}
With the path convention above, its explicit form is
\begin{align}
    (\diff'_S\vec n)_{12}(x)
    ={}&\vec n_1(x)+S_1(x)\vec n_2(x_1)\notag\\
       &-W_p\bigl[\vec n_2(x)+S_2(x)\vec n_1(x_2)\bigr].
    \label{odd-twisted-differential-2}
\end{align}
The two terms in brackets are transported along the second path.
The factor $W_p$ converts that transport to the path prescribed by the plaquette--site cup product.
It follows directly that
\begin{align}
    (\diff'_S\diff_S\vec f)_{12}(x)
    =(W_p-1)\vec f(x).
\end{align}
This identity and the expression for $\diff_S^2\vec f$ give the two curvature terms in \eqref{eq:gaugevariant-SN}.

For completeness, consider the topological charge on a closed lattice with flat $S$. 
The term $\sum_p[\diff_S\vec\phi_C\cup_S\diff_S\vec\phi_D]_p$ vanishes by \eqref{eq:twisted par-int} and $\diff_S^2=0$.
Summation by parts in the two mixed terms gives
\begin{align}
    Q_{\mathrm{top}}^S
    ={}&\sum_p[\vec n_C\cup_S\vec n_D]_p\notag\\
       &+\frac{1}{2\pi}\sum_p
       \left[
           (\diff'_S\vec n_C)\cup_S\vec\phi_D
           -\vec\phi_C\cup_S(\diff_S\vec n_D)
       \right]_p .
\end{align}
The relative minus sign follows from the degrees of the first factors in $\vec n_C\cup_S\vec\phi_D$ and $\vec\phi_C\cup_S\vec n_D$.
Both mixed terms vanish after the dual fields impose the winding constraints.

\paragraph{Higher cup products in two dimensions.}

The higher cup products used below follow the cubical conventions of Ref.~\cite{Jacobson:2023cmr}. 
Their Weyl-covariant versions are obtained by transporting every vector to the base site of the resulting cell.
For link cochains $\vec X,\vec Y$ and plaquette cochains $\vec P,\vec Q$, the required products are
\begin{align}
    (\vec X\cup_{S,1}\vec Y)_\mu(x)
    &=\vec X_\mu(x)\cdot\vec Y_\mu(x),\\
    (\vec X\cup_{S,1}\vec P)_{12}(x)
    &=-\bigl[\vec X_2(x)+S_2(x)\vec X_1(x_2)\bigr]
       \cdot\vec P_{12}(x),\\
    (\vec P\cup_{S,1}\vec X)_{12}(x)
    &=\vec P_{12}(x)\cdot
       \bigl[\vec X_1(x)+S_1(x)\vec X_2(x_1)\bigr],\\
    (\vec P\cup_{S,2}\vec Q)_{12}(x)
    &=\vec P_{12}(x)\cdot\vec Q_{12}(x).
\end{align}
For two link cochains, direct substitution yields
\begin{align}
    \vec X\cup_S\vec Y+\vec Y\cup_S\vec X
    ={}&
    -\diff(\vec X\cup_{S,1}\vec Y)
    +(\diff_S\vec X)\cup_{S,1}\vec Y
    -\vec X\cup_{S,1}(\diff_S\vec Y).
\end{align}
Here the first differential is the ordinary lattice differential: $\vec X\cup_{S,1}\vec Y$ is already a scalar link cochain.
This identity follows plaquette by plaquette and requires no
flatness assumption in the stated degrees.


\section{Strong--weak duality on the lattice}
\label{appendix_duality-lattice}

We derive the strong--weak duality of the modified Villain lattice theory by Poisson resumming the root-lattice variables on the links.
The Fourier variables take values in the weight lattice and become the winding variables of the dual compact bosons. 
We first carry out the derivation in the ungauged theory and then extend it to each flat $S_N$ gauge sector.

\subsection{Multi-component compact bosons}
\label{subsec:{Multi-component compact bosons theory}}

Let $r=N-1$ be the rank of $SU(N)$, and normalize the inner product so that the roots have length squared two. 
In this normalization, $\Lambda_{\mathrm{root}}^{*}=\Lambda_{\mathrm{weight}}$ and $\operatorname{vol}(\Lambda_{\mathrm{root}})=\sqrt{N}$, where $\operatorname{vol}$ denotes the volume of a fundamental cell in the Cartan subalgebra.
For a single root-lattice variable, Poisson summation gives
\begin{align}
    &\sum_{\vec n\in\Lambda_{\mathrm{root}}}
    \exp\!\left[
        -\frac{R^2}{4\pi}|\vec F+2\pi\vec n|^2
        -\frac{\im}{2\pi}\vec\gamma\cdot(\vec F+2\pi\vec n)
    \right]
    \notag\\
    &\qquad =
    \frac{1}{R^r\operatorname{vol}(\Lambda_{\mathrm{root}})}
    \sum_{\vec m\in\Lambda_{\mathrm{weight}}}
    \exp\!\left[
        -\frac{1}{4\pi R^2}|\vec\gamma+2\pi\vec m|^2
        +\im\vec m\cdot\vec F
    \right].
    \label{eq:PoissonSum}
\end{align}
At nonzero $\theta$, the $C$ and $D$ variables are coupled, so we apply the same Gaussian Fourier transform to their joint quadratic form.

For $I=C,D$, write $F_{I\mu}(x)=\partial_\mu\vec\phi_I(x)$ and $B_I=F_I+2\pi\vec n_I$.
We use $(X,Y)$ for the sum of the Cartan inner products over links and, when present, over $I=C,D$.
The two orderings of the cup product in the Lagrange multiplier terms of~\eqref{eq:latticeAction_free-multi} give two different placements of the dual links. For a dual-link field $v$, define
\begin{align}
    (J_C v)_\mu(x)
    &=\sum_\nu\varepsilon_{\mu\nu}
      v_\nu(\tilde x+\hat\mu),
    &
    (J_D v)_\mu(x)
    &=\sum_\nu\varepsilon_{\mu\nu}
      v_\nu(\tilde x-\hat\nu),
    \qquad \varepsilon_{12}=1 .
    \label{eq:dual-link-maps}
\end{align}
Each map identifies a dual link with an oriented link in the perpendicular direction.
Setting $\Gamma_I=J_I\diff\vec{\tilde\phi}_I$ and summing by parts on the periodic lattice, we obtain
\begin{align}
    S_{\mathrm{free},\theta}
    =\frac{1}{4\pi}(B,MB)
     +\frac{\im}{2\pi}(\Gamma,B).
    \label{eq:free-action-poisson-form}
\end{align}
Here the kernel $M$ acts on the $C,D$ components and on the link indices. 
With $t=\theta/(2\pi)$, it is given by
\begin{align}
    M &=
    \begin{pmatrix}
        R_C^2\mathbf 1 & \im t K\\
        \im t K^{T} & R_D^2\mathbf 1
    \end{pmatrix},
    &
    K_{x\mu,y\nu}
    &=\varepsilon_{\mu\nu}\delta_{y,x+\hat\mu}.
\end{align}
The operator $K$ permutes the links with an orientation sign, so $KK^T=K^TK=\mathbf 1$.
It follows that
\begin{align}
    M^{-1}
    =\frac{1}{\mathcal R}
    \begin{pmatrix}
        R_D^2\mathbf 1 & -\im t K\\
        -\im t K^T & R_C^2\mathbf 1
    \end{pmatrix},
    \qquad
    \mathcal R =R_C^2R_D^2+t^2 .
    \label{eq:inverse-free-duality-kernel}
\end{align}
Thus the inverse kernel has the same form as $M$, with the dual
couplings of~\eqref{new-Coupling},
\begin{align}
    \tilde R_C^2=\frac{R_D^2}{\mathcal R},
    \qquad
    \tilde R_D^2=\frac{R_C^2}{\mathcal R},
    \qquad
    \frac{\tilde\theta}{2\pi}=-\frac{t}{\mathcal R}.
    \label{eq:appendix-dual-couplings}
\end{align}
In particular, at $\theta=0$ each radius is inverted,
$\tilde R_I=1/R_I$.

We can now write the Poisson transformation directly at the level of the partition function. 
Let $\mathcal L$ be the product of one copy of $\Lambda_{\mathrm{root}}$ for each link and each $I=C,D$, and let $\mathcal L^*$ be the corresponding product of weight lattices.
With the same field integration measure on both sides, we have
\begin{align}
    Z_{\mathrm{free},\theta}
    &=
    \int \mathcal D\phi\,\mathcal D\tilde\phi
    \sum_{n\in\mathcal L}
    \exp\!\left[
        -\frac{1}{4\pi}(B,MB)
        -\frac{\im}{2\pi}(\Gamma,B)
    \right]
    \notag\\
    &=
    \mathcal N(M)
    \int \mathcal D\phi\,\mathcal D\tilde\phi
    \sum_{m\in\mathcal L^*}
    \exp\!\left[
        -\frac{1}{4\pi}
        (\Gamma+2\pi m,M^{-1}(\Gamma+2\pi m))
        +\im(m,F)
    \right],
    \label{eq:free-partition-poisson}
\end{align}
where
$\mathcal N(M)=[\operatorname{vol}(\mathcal L)\sqrt{\det M}]^{-1}$ and the determinant is taken over all link, species, and Cartan indices.

To identify the dual fields, set $m_I=J_I\vec{\tilde n}_I$.
Since $J_I$ is a signed permutation of links, this is a bijection onto weight-lattice-valued fields $\vec{\tilde n}_I$ on the dual links.
Writing $J=\operatorname{diag}(J_C,J_D)$ and $\tilde B_I=\diff\vec{\tilde\phi}_I+2\pi\vec{\tilde n}_I$, we obtain the dual action
\begin{align}
    S_{\mathrm{free}}^{\mathrm{dual}}
    =
    \frac{1}{4\pi}(J\tilde B,M^{-1}J\tilde B)
    -\im\sum_{I=C,D}(J_I\vec{\tilde n}_I,\diff\vec\phi_I).
    \label{eq:free-dual-action-explicit}
\end{align}
The dual fields $\vec{\tilde\phi}_I$ now appear in the kinetic and theta terms. 
Summing the last term by parts shows that the original
fields $\vec\phi_I$ impose the closure of the dual winding variables.
This exchanges the roles of the original and dual compact bosons.

\subsection{Semi-Abelian compact bosons}
\label{subsec:{Semi-Abelian compact bosons theory}}

We next fix a flat $S_N$ link field $S$. 
The Poisson transformation can be performed in this sector even when $S$ has nontrivial holonomy around a cycle of the lattice. 
The essential observation is that Weyl parallel transport preserves both the Cartan inner product and the root and weight lattices.

Set $F_I^S=\diff_S\vec\phi_I$ and $B_I^S=F_I^S+2\pi\vec n_I$.
In the quadratic kernel, the cup product now transports the second field to the base point of the first. 
Thus $K$ is replaced by
\begin{align}
    (K_S)_{x\mu,y\nu}
    =\varepsilon_{\mu\nu}\delta_{y,x+\hat\mu}\,S_\mu(x).
\end{align}
The same transport is required when identifying dual and original links. 
The covariant versions of~\eqref{eq:dual-link-maps} are
\begin{align}
    (J_C^S v)_\mu(x)
    &=
    \sum_\nu\varepsilon_{\mu\nu}
    S_\mu(x)\,v_\nu(\tilde x+\hat\mu),
    \notag\\
    (J_D^S v)_\mu(x)
    &=
    \sum_\nu\varepsilon_{\mu\nu}
    S_\nu^T(x-\hat\nu)\,v_\nu(\tilde x-\hat\nu).
    \label{eq:weyl-dual-link-maps}
\end{align}
In both expressions, the result transforms at $x$, the base point of the original link.
With $\Gamma_I^S=J_I^S\diff_S\vec{\tilde\phi}_I$,
twisted summation by parts in the flat sector gives
\begin{align}
    S_{\mathrm{sCR,free}}[S]
    &=
    \frac{1}{4\pi}(B^S,M_S B^S)
    +\frac{\im}{2\pi}(\Gamma^S,B^S),
    &
    M_S&=
    \begin{pmatrix}
        R_C^2\mathbf 1 & \im t K_S\\
        \im t K_S^T & R_D^2\mathbf 1
    \end{pmatrix}.
\end{align}
Since each $S_\mu(x)$ is orthogonal, $K_SK_S^T=K_S^TK_S=\mathbf 1$.
Consequently,
\begin{align}
    M_S^{-1}
    =
    \frac{1}{\Delta}
    \begin{pmatrix}
        R_D^2\mathbf 1 & -\im t K_S\\
        -\im t K_S^T & R_C^2\mathbf 1
    \end{pmatrix}.
\end{align}
In particular, the dual couplings are independent of $S$.

Poisson resummation now gives a weight-lattice variable $m_I$ on each original link.
We identify it with the dual winding variable by $m_I=J_I^S\vec{\tilde n}_I$. 
The two contributions to the resummed Gaussian then combine into a single covariant expression,
\begin{align}
    \Gamma_I^S+2\pi m_I
    =
    J_I^S\bigl(\diff_S\vec{\tilde\phi}_I+2\pi\vec{\tilde n}_I\bigr).
\end{align}
Defining $\tilde B_I^S=\diff_S\vec{\tilde\phi}_I+2\pi\vec{\tilde n}_I$ and $J^S=\operatorname{diag}(J_C^S,J_D^S)$, we arrive at the dual action in the sector $S$,
\begin{align}
    S_{\mathrm{sCR,free}}^{\mathrm{dual}}[S]
    =
    \frac{1}{4\pi}
    (J^S\tilde B^S,M_S^{-1}J^S\tilde B^S)
    -\im\sum_{I=C,D}
    (J_I^S\vec{\tilde n}_I,\diff_S\vec\phi_I).
    \label{eq:semi-dual-action-explicit}
\end{align}
The Gaussian normalization is also independent of $S$, since $\det M_S=\det M$.
We may therefore sum this identity over flat Weyl gauge fields with the original gauge measure.
The resulting duality exchanges root-lattice winding variables with weight-lattice winding variables and transforms the couplings as in
\eqref{eq:appendix-dual-couplings}, while retaining the same sum over flat Weyl sectors.

\paragraph{Twist-vortex insertions.}

Consider the twist vortex $\mathcal V_{[g]}(p)$ defined in~\eqref{eq:dressed-weyl-twist-vortex}. 
At the insertion plaquette $p$, it replaces the flatness constraint by $P_p\in[g]$ and fixes the two dual fields to the origins of their compactification tori,
\begin{align}
    \vec{\tilde\phi}_C(z_C(p))
    =\vec{\tilde\phi}_D(z_D(p))
    =0 \pmod{2\pi\Lambda_{\mathrm{weights}}}.
\end{align}
For a plaquette based at $x$, the two sites are $z_C(p)=\tilde x+\hat 1+\hat 2$ and $z_D(p)=\tilde x$.
The Gaussian kernel still satisfies $K_SK_S^T=\mathbf 1$, since each Weyl link acts orthogonally on the Cartan subalgebra. 
We only need to reconsider how the Lagrange multiplier terms are put in the form used for Poisson resummation.

Substituting $2\pi\vec n_I=B_I^S-\diff_S\vec\phi_I$
into the Lagrange multiplier terms gives
\begin{align}
    S_{\mathrm{LM}}
    &=
    \frac{\im}{2\pi}\sum_p
    \bigl[
        \diff'_S B_C^S\cup_S\vec{\tilde\phi}_C
        +\vec{\tilde\phi}_D\cup_S\diff_S B_D^S
    \bigr]_p
    +S_{\mathrm{curv}},\\
    S_{\mathrm{curv}}
    &=
    -\frac{\im}{2\pi}\sum_p
    \bigl[
        \diff'_S\diff_S\vec\phi_C\cup_S\vec{\tilde\phi}_C
        +\vec{\tilde\phi}_D\cup_S\diff_S^2\vec\phi_D
    \bigr]_p .
\end{align}
The curvature term $S_{\mathrm{curv}}$ is independent of the Villain variables $\vec n_I$ and is therefore unaffected by the Poisson resummation.
Since the Gaussian kernel satisfies $K_S K_S^T=\mathbf{1}$ even for non-flat Weyl gauge fields, the resummation yields the same dual bulk couplings as in the flat sector.

Let us now examine how the curvature term enters the dual action.
Introducing the dual Villain variables $\vec{\tilde n}_I\in\Lambda_{\mathrm{weights}}$ as in the flat case, the Fourier phase gives
\begin{align}
    S_{\mathrm{LM}}^{\mathrm{dual}}
    &=
    -\im\sum_p
    \left[
        \diff_S\vec\phi_C\cup_S\vec{\tilde n}_C
        -
        \vec{\tilde n}_D\cup_S\diff_S\vec\phi_D
    \right]_p
    \notag\\
    &=
    \im\sum_p
    \left[
        \vec\phi_C\cup_S\diff_S\vec{\tilde n}_C
        +
        \diff'_S\vec{\tilde n}_D\cup_S\vec\phi_D
    \right]_p .
\end{align}
Here we have used the twisted summation-by-parts identities in Appendix~\ref{subsec:{SN gauging on the lattice}}, which hold also for non-flat Weyl gauge fields.

Applying the same identities twice, we can rewrite the curvature term as
\begin{align}
    S_{\mathrm{curv}}
    =
    \frac{\im}{2\pi}\sum_p
    \left[
        \vec\phi_C\cup_S\diff_S^2\vec{\tilde\phi}_C
        +
        \diff'_S\diff_S\vec{\tilde\phi}_D
        \cup_S\vec\phi_D
    \right]_p .
\end{align}
The curvature term thus combines naturally with the dual Lagrange multiplier terms.
Defining
\begin{align}
    \vec{\tilde B}_I^S
    :=
    \diff_S\vec{\tilde\phi}_I
    +2\pi\vec{\tilde n}_I ,
\end{align}
we obtain
\begin{align}
    S_{\mathrm{LM}}^{\mathrm{dual}}
    +S_{\mathrm{curv}}
    =
    \frac{\im}{2\pi}\sum_p
    \left[
        \vec\phi_C\cup_S\diff_S\vec{\tilde B}_C^S
        +
        \diff'_S\vec{\tilde B}_D^S\cup_S\vec\phi_D
    \right]_p .
\end{align}
This expression incorporates the Weyl curvature at the vortex insertions and reduces to the usual dual Lagrange multiplier terms on flat plaquettes.

Finally, the twist-vortex insertion $V_{[g]}(p)$ depends only on the Weyl gauge field and the dual compact bosons.
Since it is independent of the Villain variables being resummed, both the conjugacy-class constraint and the periodic delta functions remain unchanged under Poisson resummation.
The effect of the nontrivial Weyl curvature is entirely accounted for by the dual Lagrange multiplier terms derived above.



\bibliographystyle{utphys}
\bibliography{./refs}
\end{document}